\pdfoutput=1
\documentclass[11pt,
       letterpaper,
       onecolumn,
       oneside,
       notitlepage]{article}
\usepackage{sectsty}
\sectionfont{\fontsize{12}{15}\selectfont}
\subsectionfont{\fontsize{11}{15}\selectfont}
\usepackage[utf8]{inputenc}
\usepackage[T1]{fontenc}
\usepackage{lmodern}
\usepackage[british]{babel}
\usepackage[super, sort&compress, comma]{natbib}
\usepackage{natmove}

\expandafter\def\csname b@achemso-control\endcsname{}
\usepackage[resetlabels]{multibib}
\newcites{S}{Supplementary Information References}
\makeatletter
\let\mb@OrigCiteS\citeS
\DeclareRobustCommand{\citeS}{\mb@OrigCiteS}
\let\mb@OrigCitepS\citepS
\DeclareRobustCommand{\citepS}{\mb@OrigCitepS}
\let\mb@OrigCitetS\citetS
\DeclareRobustCommand{\citetS}{\mb@OrigCitetS}
\let\mb@OrigCitealtS\citealtS
\DeclareRobustCommand{\citealtS}{\mb@OrigCitealtS}
\let\mb@OrigCitealpS\citealpS
\DeclareRobustCommand{\citealpS}{\mb@OrigCitealpS}
\makeatother   %
\usepackage{nicefrac}
\usepackage{amsthm}
\usepackage{xparse}
\usepackage{mathtools}
\usepackage{xcolor}
\usepackage{graphicx}
\graphicspath{{figures/}{figures/}}
\usepackage{epstopdf}
\DeclareGraphicsExtensions{.pdf,.eps,.png,.jpg}
\usepackage{caption}
\usepackage{subcaption}
\DeclareCaptionFont{tenpt}{\fontsize{10pt}{12pt}\selectfont}
\usepackage[affil-it]{authblk}
\usepackage{amsmath, amssymb}
\usepackage[adobe-helvetica,scaled]{mathdesign}   %

\usepackage[eulergreek]{sansmath}                 %
\sansmath                                         %
\usepackage{verbatim}                             %
\usepackage{siunitx}                              %
\usepackage[version=3]{mhchem}                    %
\usepackage[letterpaper,left=2cm, top=2cm, right=2cm, bottom=2cm, columnsep=0.5cm]{geometry}
\usepackage[pdftex]{hyperref}

\usepackage[symbol]{footmisc}
\usepackage{booktabs}
\usepackage{tikz}
\usepackage{pgfplots}
\pgfplotsset{compat=1.18}
\usepackage{xspace}

\usepackage{placeins} %
\definecolor{lime}{HTML}{A6CE39}
\DeclareRobustCommand{\orcidicon}{%
	\begin{tikzpicture}
	\draw[lime, fill=lime] (0,0)
	circle [radius=0.16]
	node[white] {{\fontfamily{qag}\selectfont \tiny ID}};
	\draw[white, fill=white] (-0.0625,0.095)
	circle [radius=0.007];
	\end{tikzpicture}
	\hspace{-2mm}
}
\foreach \x in {A, ..., Z}{%
	\expandafter\xdef\csname orcid\x\endcsname{\noexpand\href{https://orcid.org/\csname orcidauthor\x\endcsname}{\noexpand\orcidicon}}
}

\usepackage[normalem]{ulem}
\usepackage[activate={true,nocompatibility},final,
    tracking=true,kerning=true,spacing=true,factor=1100,
    expansion=alltext,stretch=5,shrink=5]{microtype}
\microtypecontext{spacing=nonfrench}
\hypersetup{colorlinks,
    linktocpage=true,
    urlcolor=gray,   %
    citecolor=black, %
    linkcolor=black, %
    pdfauthor={SRG Balestra and Said Hamad},
    pdftitle={Efficient learning for accurate modeling of large-pore zeolites and the response to temperature and pressure}
}
\makeatletter
\newcommand*{\email}[1]{%
    \normalsize\href{mailto:#1}{#1}
}

\newcommand{\SiOSi}{Si--O--Si}
\newcommand{\MACEft}{MACE-SiO\textsubscript{2}}    %
\newcommand{\MACEmp}{MACE-MatPES-r2SCAN}           %
\newcommand{\todo}[1]{\textcolor{red}{\textbf{[TODO: #1]}}}

\newcommand{\pendiente}[1]{\textcolor{red}{#1}}
\renewcommand{\pendiente}[1]{}\renewcommand{\todo}[1]{}
\newcommand{\MPzero}{\texttt{MACE-MP-0}}
\providecommand{\rscan}{r$^2$SCAN}
\usepackage{listings}
\newbox\abstract@box
\renewenvironment{abstract}
  {\global\setbox\abstract@box=\vbox\bgroup
     \hsize=\textwidth\linewidth=\textwidth
    \small
    \begin{center}%
    {\bfseries \abstractname\vspace{-.5em}\vspace{\z@}}%
    \end{center}%
    \quotation}
  {\endquotation\egroup}
  \expandafter\def\expandafter\@maketitle\expandafter{\@maketitle
  \ifvoid\abstract@box\else\unvbox\abstract@box\if@twocolumn\vskip1.5em\fi\fi}
\makeatother
\begin{document}
\nocite{achemso-control}
\title{\textbf{Efficient learning for accurate modeling of large-pore zeolites and the response to temperature and pressure}}
\author[1,2]{Antonio Rivas-Blanco\ \orcidD{}}
\author[2]{Fátima Ruíz-Ceballos\ \orcidE{}}
\author[1,2]{A. Rabdel Ruíz-Salvador\ \orcidB{}}
\author[1,2,*]{Said Hamad\ \orcidC{}}
\author[3,*]{Salvador R.G. Balestra\, \orcidA{}}
\affil[1]{Centro de Nanociencia y Tecnologías Sostenibles (CNATS), Universidad Pablo de Olavide (ROR 02z749649), Avenida Rectora Rosario Valpuesta 1, 41089 Dos Hermanas (Sevilla), Spain}
\affil[2]{Departamento de Sistemas Físicos, Químicos y Naturales, Universidad Pablo de Olavide (ROR 02z749649), Avenida Rectora Rosario Valpuesta 1, 41089 Dos Hermanas (Sevilla), Spain}
\affil[3]{Departamento de Física Atómica, Molecular y Nuclear, Área de Física Teórica,  Universidad de Sevilla (ROR 03yxnpp24), Sevilla ES-41012, Spain}
\affil[*]{E-Mail: (SRGB) \email{srodriguez9@us.es}, (SH) \email{said@upo.es}}
\date{}

\begin{abstract}
\emph{Machine-learning potentials for zeolites are usually trained by enumerating many frameworks near ambient pressure, so that the compressibility of each framework has to be inferred from the differences between frameworks. We instead sample the equation of state of a compact and deliberately diverse set of structures: 27 zeolites, from frameworks with strained three-rings and double four-rings to the extra-large-pore \textbf{HZF} (ZEO-5), and four dense polymorphs, relaxed between $-0.4$ and 1.5~GPa and sampled by molecular dynamics at fixed cell and at constant pressure, with energies, forces and stresses at the r$^2$SCAN+rVV10 level. Fine-tuning \MACEmp{} on these 26,507 configurations, eleven times fewer than the training data of the specialised DeePMD potential, gives \MACEft{}. On a DFT benchmark of 941 relaxed states of 199 frameworks at five pressures, \MACEft{} reproduces the excess energies with respect to $\alpha$-quartz with a mean absolute error of 1.0~meV/atom and the cell volumes within 1.6\%, against 9.2~meV/atom and 2.8\% for DeePMD and 45.8~meV/atom and 6.3\% for the universal PBE potential \MPzero{}, which places half of the zeolites below quartz. \MACEft{} is as accurate on the 173 frameworks absent from its training set as on those it was trained on, and its errors grow only moderately under compression. The pressure sampling also carries over to collective responses: the model follows the internal relaxation that softens \textbf{AFI}, reproduces the enthalpy difference between the open and collapsed forms of \textbf{RHO} (0.3~meV/atom from 0.2 to 1.1~GPa; crossing at 0.20 against 0.28~GPa) and of \textbf{PWN}, the framework of PST-29, absent from training, and predicts, as DFT does, negative linear compressibility along the channels of the 18MR/3MR zeolite \textbf{JU-87} ($+0.56\%$ against $+0.58\%$), for which DeePMD predicts contraction.
}
\end{abstract}
\maketitle
\begin{center}
\includegraphics[width=\textwidth]{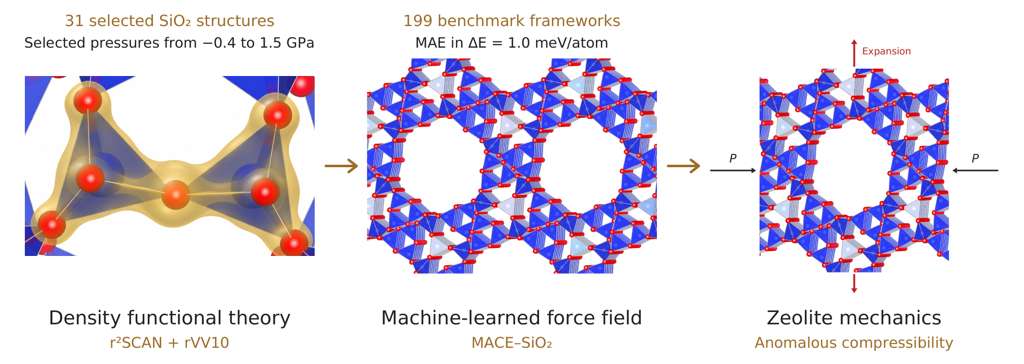}
\end{center}

\newpage
\section{Introduction}
\label{sec:Introduction}

Zeolites are central to chemical technology, with established uses in environmental and industrial catalysis, adsorption and molecular separation, and ion exchange\cite{hijazi2025chemical,perezbotella2022adsorption,moliner2011new,corma1997from}. Their utility stems in large part from crystalline microporosity. Interconnected channels and cages of well-defined dimensions control which molecules enter, how they move and which reactions can take place within the pores. The thermal and chemical stability of many zeolites keeps this molecular selectivity useful under process conditions, while tuning framework composition and pore architecture allows different materials to be designed for different tasks\cite{hijazi2025chemical,perezbotella2022adsorption}.

The confinement that gives zeolites their selectivity can also restrict access and slow diffusion when molecules are large relative to the pore openings\cite{hijazi2025chemical}. Large- and extra-large-pore zeolites widen the range of molecules that can enter and move through a crystalline pore network, opening opportunities for reactions and separations involving bulky molecules\cite{xu2026extralarge}. Since the collective degrees of freedom available to a framework can be largely increased at very high porosity, a noticeable impact is expected on the stability and mechanical response of these zeolites. Depending on how the tetrahedral units are connected, an open network can accommodate changes in temperature or pressure through concerted deformations. Understanding how such open frameworks accommodate thermal and mechanical loading is a step towards mastering their design on two fronts: the host--template synthetic routes and the performance in advanced applications such as chiral and isotopic separations\cite{gomezhortiguela2018introduction,brand2017enantiomerically,perezcarbajo2019molecular}. To this purpose, atomistic models are required that resolve at near chemical accuracy levels both their equilibrium structures and the collective deformations accessible under these conditions. A systematic comparison across topologies requires repeated structural relaxations to follow deformation and possible transformations at multiple pressures, and the study of finite-temperature properties requires large trajectories for sampling the accessible configurations. While density functional theory (DFT) can provide the equilibrium structures and lattice energies of large-pore zeolites, its scope is limited for studying dynamic properties. The cost of the needed calculations limits the number of frameworks and states that can be explored, particularly for large unit cells. Efficient interatomic potentials, beyond classical ones, are therefore requested to fill this gap, under the premise of retaining first-principles accuracy for the structural degrees of freedom governing framework response.

All-silica zeolites  constitute the basic and simplest system in zeolite science, free of the compositional entropy difficulties handling zeolites with heteroatomic composition. At the same time, they offer a way to examine the wealth of degrees of freedom at fixed composition, since different topologies connect the same corner-sharing \ce{SiO4} tetrahedra into networks that can deform in different ways. The tetrahedra are comparatively stiff, while changes in the \SiOSi{} angles at their shared oxygen corners allow neighbouring units to rotate cooperatively. Rigid-unit modes are collective motions that preserve the geometry of the individual tetrahedra in the idealised rigid-unit approximation\cite{hammonds1998rigid}. The flexibility window describes the range of densities over which an ideal framework can accommodate changes in its cell without distorting its tetrahedra\cite{sartbaeva2006flexibility,kapko2010flexibility}. These concepts identify geometrically accessible motions. Their energetic cost depends on the connected framework, so accurate Si--O distances and O--Si--O angles alone give limited information about its stiffness. This distinction matters because collective motions couple to strain in ways that can be measured. Neutron diffraction established negative thermal expansion in siliceous chabazite and ITQ-4, for which changes in inter-tetrahedral angles were proposed to account for the contraction\cite{woodcock1999negative}. Under hydrostatic loading, cooperative tetrahedral tilting can accommodate shear and anisotropic compression and can accompany symmetry-lowering transitions\cite{gatta2014pressure}. Calculations with interatomic potentials reproduced the qualitative behaviour observed in experiments and anticipated its occurrence in several zeolites \cite{tschaufeser1995thermal,gale1998analytical}. Elastic-tensor calculations have also identified hypothetical all-silica zeolites with negative linear compressibility, where one direction expands as pressure increases while the total volume decreases\cite{coudert2013mechanical}. From thermal contraction to changes of symmetry under load, these responses test the energetic cost of collective framework deformations.

The continuous interest in zeolite applications has fostered theoretical studies over the last fifty years, an area in which interatomic potentials have played a relevant role. To explore how these methods can contribute to a better understanding of the properties of these materials, with the ultimate goal of rational design, several approaches have been adopted, including molecular mechanics force fields\cite{demontis1987molecular,nicholas1991molecular,hill1994molecular,sahoo2015potential,boulfelfel2016improved}, shell-model\cite{sanders1984interatomic,schroder1996potential} and rigid-ion potentials\cite{van1990bks,ramsahye2005cation,bushuev2009atomistic}, and the reactive force field ReaxFF\cite{psofogiannakis2015reaxff}. The success of classical interatomic potentials in predicting structural properties and crystallographic-quality modeling of zeolites stimulates the development of Machine-learning interatomic potentials (MLIPs) particularly suited for these materials \cite{tschaufeser1995thermal,gale1998analytical,white2004pressure,balestra2015understanding}. MLIPs can approximate first-principles energies and forces at a fraction of the cost, making structural surveys, pressure scans, and finite-temperature simulations practical\cite{batatia2022mace,batatia2024foundation}. Foundation MLIPs are trained across many materials, providing a common starting point for systems with different chemistries and structures. Specialised silica potentials already reproduce selected responses, including energy-volume trends and vibrational densities of states with DeePMD,\cite{sours2023predicting} and structural, mechanical, and thermal properties with compact datasets assembled by clustering and active learning\cite{ogenyi2026efficient}. Broad benchmarks show that several pretrained potentials give competitive relaxed zeolite structures and energetics\cite{ito2026benchmark,gonzalez2026benchmark}. Comparing universal analytic potentials, pretrained universal MLIPs (CHGNet, ORB-v3, MatterSim, eSEN-30M-OAM and PFP-v7) and potentials made for zeolites, Ito et al.\ concluded that for silica frameworks the Sanders--Leslie--Catlow core--shell potential (SLC)\cite{sanders1984interatomic} remains the most efficient option, with the structures closest to experiment at low cost, while eSEN-30M-OAM reproduced their PBE-D3 relative energies best\cite{ito2026benchmark}. Off-the-shelf MACE models also describe a range of silica structures, although agreement in relative energies varies with framework and model\cite{nasir2025modelling}.

Training data for specialised potentials are often built by enumeration: every known topology is sampled with the same protocol at one thermodynamic state. The Si-ZEO22 data set, for instance, contains about 350\,000 PBE-D3(BJ) configurations of 219 IZA frameworks (the DeePMD potential was trained on the 302\,309 configurations of 187 of them), sampled by molecular dynamics between 298 and 1000~K near ambient pressure and without stresses in the training\cite{sours2023predicting}. Enumeration covers the topologies, but it does not explore the compressed and expanded states that control the response to pressure, and part of it is spent on frameworks that are only known with other compositions. However, despite the massive data used in the fitting, the quality of the results is not at the same level. We, therefore, have chosen to introduce a methodological change to improve the quality of MLIPs specially tailored for porous materials. To this end, we hand-selected 27 zeolite frameworks with a wide variety of building units and IZA framework densities (from 10.8 to 19.0 T/1000~\AA$^3$), including strained units such as three-rings, spiro-5 units, and double four-rings, added the four dense polymorphs, relaxed every structure at $-0.4$, $-0.2$, 0, 1.0, and 1.5 GPa, and sampled it by molecular dynamics at fixed cell (temperature ramp from 300 to 1500 K) and at constant pressure (450 K and 1000 K for the most flexible frameworks), at the \rscan{} + rVV10 level and with stresses.

Equilibrium benchmarks constrain the location and energy of relaxed minima. A previous crystal-chemistry work showed that at relaxed structures minima, there are hidden structural correlations that make it relatively easy to describe the energy, whilst this is no longer the case as one moves away from these relaxed minima  \cite{balestra2024structural}.  We must consider that collective response also depends on curvature along soft directions, anharmonic coupling to strain and the relative enthalpies of basins reached through symmetry-breaking deformations. A model may give small average energy errors and plausible local tetrahedra while misrepresenting the collective coordinate that controls a particular response. Even models with similar harmonic phonon accuracy can differ in their description of dynamical instabilities and phase transitions\cite{grandel2026targeted}.

Targeted fine-tuning, a procedure that adapts a pretrained representation using first-principles data selected for the intended application, has been identified as a profitable strategy to tailor MLIPs to specific applications\cite{radova2025frozen}. For porous silica, we wonder whether this would improve the description of collective framework mechanics, whether that description transfers to different large- and extra-large-pore connectivities outside the target training set, and whether it supports a prediction of anomalous mechanical response. Following this approach, here we develop \MACEft{} by multi-head fine-tuning of \MACEmp{} on silica configurations spanning dense polymorphs and porous frameworks. We compare it with its parent model \MACEmp{}, the universal PBE potential \MPzero{} and the specialised silica potential \texttt{DeePMD}. We assess relaxed structures and framework energetics before probing harmonic, elastic and anharmonic response. We then test transfer to large- and extra-large-pore architectures outside the reported target training set, with foundation-model exposure unknown. The subsequent pressure tests move from collective relaxation in \textbf{AFI} to pressure-induced transition validation in \textbf{RHO} and transfer of this transition behaviour to \textbf{PWN}. Finally, we apply the potential predictively to the recently reported JU-87 framework\cite{Jiao2026JU87}. \MACEft{} and reference DFT both predict negative linear compressibility along its extra-large channel axis.

\section{Results and discussion}
\label{sec:Results}
\subsection{A compact training set sampled under pressure}
\label{sec:dataset}
\begin{figure}[!htbp]
    \centering
    \includegraphics[width=\textwidth]{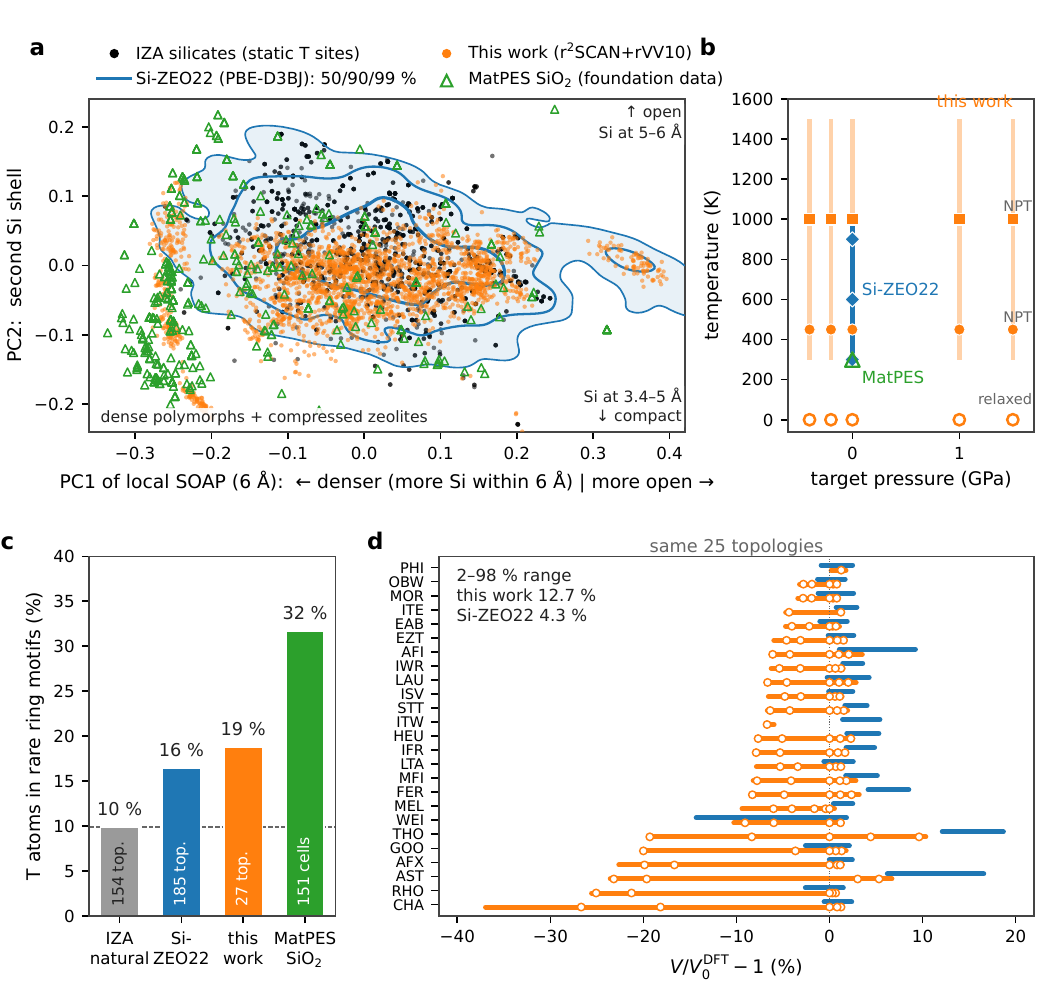}
    \caption{Training data of three silica potentials. (a) First two principal components of the SOAP descriptor of the Si environments (cutoff 6~\AA): IZA silicate frameworks (black, static structures), Si-ZEO22\cite{sours2023predicting} (blue contours enclosing 50, 90 and 99\% of the environments), our data set (orange) and the MatPES SiO$_2$ structures\cite{kaplan2025matpes} of our replay head (green). PC1 follows the number of Si atoms within 6~\AA{}; PC2, the share of the second-neighbour Si atoms that lie at 5--6~\AA{} rather than at 3.4--5~\AA{}. (b) Target pressure and temperature of the DFT runs of each data set. (c) Fraction of the T atoms in rare ring motifs; dashed line: the IZA frameworks (10\% by definition). (d) Volume per T atom (2nd to 98th percentile) for the 25 topologies common to our data set and Si-ZEO22, relative to the r$^2$SCAN+rVV10 volume at 0~GPa; open circles: our relaxed structures at $-0.4$ to 1.5~GPa. Details in Section~\ref{sec:met:data}.}
    \label{fig:dataset}
\end{figure}

Figure~\ref{fig:dataset} compares our training data with those of DeePMD (Si-ZEO22)\cite{sours2023predicting} and of the foundation model (MatPES)\cite{kaplan2025matpes}. In the space of local environments (Figure~\ref{fig:dataset}a), whose first principal component measures the local density and the second, at a given density, how compact the second shell of Si neighbours is (low values: four-membered rings, narrow \SiOSi{} angles or compression), Si-ZEO22 covers almost all the environments of the IZA silicate frameworks, and our configurations extend to denser environments; the MatPES SiO$_2$ cells, which also enter our fine-tuning through the replay head, are mostly dense polymorphs and high-pressure phases outside the zeolite region. The difference comes from the sampling design (Figure~\ref{fig:dataset}b): Si-ZEO22 samples a temperature line at ambient pressure, while our data cover a two-dimensional range of pressure and temperature. Our selection gives rare ring motifs almost twice their natural weight (19\% of the T atoms against 10\%), similar to Si-ZEO22 with seven times fewer topologies, although Si-ZEO22 contains more motif types (Figure~\ref{fig:dataset}c). For the 25 topologies present in both sets, the volume per T atom of our configurations spans on average 12.7\% (2nd to 98th percentile), against 4.3\% in Si-ZEO22, and it reaches the collapsed states of CHA, RHO, AST and AFX, down to 37\% below the DFT volume at 0~GPa in CHA, with the Si--O connectivity intact (Figure~\ref{fig:dataset}d). Our data thus sample the equation of state of each framework, including the collapsed form, with stresses, whereas Si-ZEO22 samples essentially one cell volume per framework, that of the IZA structure (about two thirds of the configurations of each topology), without stresses, so that the compressibility of a given framework has to be inferred from the differences between frameworks. Near ambient pressure almost all our local environments have a close neighbour in Si-ZEO22, but the fraction without one grows with pressure, from 11\% between $-0.3$ and 0.3~GPa to 27\% between 0.3 and 1~GPa, 39\% between 1 and 2~GPa and 50\% above 2~GPa (Methods). The result is a training set eleven times smaller than that of DeePMD that adds the compressed states which control the response to pressure; its accuracy with respect to the reference is assessed in the next section.

\subsection{Performance across silica frameworks}
\label{sec:performance}

We first ask whether silica-specific fine-tuning improves the description of relaxed structures and the underlying potential-energy surface of connected frameworks. We progressively examine relaxed-state accuracy, relative energetic ordering, harmonic, elastic and anharmonic response, and performance at the open-framework limit of the represented training domain.

The global benchmark assesses the locations and energies of relaxed minima and the resulting equilibrium cell dimensions. The benchmark contains 941 relaxed states of 199 frameworks at five hydrostatic pressures, computed at the r$^2$SCAN+rVV10 level, and each potential relaxes every state from the DFT structure (Methods). Energies are compared as excess energies $\Delta E$ and enthalpies $\Delta H$ with respect to $\alpha$-quartz relaxed with the same method at the same pressure, with no fitted offset. \MACEft{} reproduces them with mean absolute errors of 1.0~meV/atom in $\Delta E$ and 1.3~meV/atom in $\Delta H$, and the cell volumes within 1.6\%; the errors in $\Delta H$ of DeePMD, \MPzero{} and the parent model are 7, 35 and 30 times larger, and their volume errors 1.8 to 4 times larger (Figure~\ref{fig:energy_volume_scorecard}; cumulative distributions in Supplementary Figure~\ref{fig:s_benchmark_cdf}). For DeePMD and \MPzero{} the error is almost entirely a systematic shift with respect to quartz. Errors increase under compression (Figure~\ref{fig:energy_volume_scorecard} and Supplementary Table~\ref{tab:s_extended_pressure_summary}). These averages leave open whether the models preserve qualitative differences in framework stability.

The quartz-relative comparison tests the sign of an energy difference with respect to a dense silica reference. At ambient pressure, \MPzero{} places 98 of the 197 evaluated zeolite frameworks below $\alpha$-quartz, and the parent model 16. DFT, \MACEft{} and \texttt{DeePMD} place all 197 above it (Supplementary Note~\ref{sec:note_s8_quartz_inversion}, Supplementary Table~\ref{tab:s_mace_m0_quartz_inversion} and Supplementary Figure~\ref{fig:s_all_silica_quartz}). These inversions change which structures would be judged energetically favourable relative to quartz. The DFT ordering is qualitatively consistent with positive quartz-relative transition enthalpies measured by calorimetry for a smaller set of pure-silica zeolites\cite{piccione2000thermochemistry}. The benchmark compares static energies and leaves the microscopic origin of the inversions open.

The \rscan{}+rVV10 reference reproduces the order of the calorimetric enthalpies of ten pure-silica zeolites ($r=0.94$, MAE of 0.8~kJ/mol after a constant shift), but it places them 2.9~kJ/mol too high with respect to $\alpha$-quartz; cristobalite and tridymite, less dense than quartz, are 2.3 and 1.0~kJ/mol too high and coesite, denser, 2.0 to 4.0~kJ/mol too low (Supplementary Note~\ref{sec:si_calorimetry}). The error thus changes sign with the density difference from quartz, as expected from the slight overbinding of rVV10\cite{ning2022}. Relaxations with \rscan{} alone show where it comes from: without rVV10 the volume of quartz is 0.3\% above experiment\cite{antao2008} instead of 2.5\% below (both about 0.8\% too small because of the Pulay stress of the reference; Methods), and the excess energies of cristobalite, CHA and AFI fall below experiment, so rVV10 overbinds the dense reference with respect to the open frameworks. Without dispersion, however, the error depends strongly on density within the zeolites: CHA (framework density 15.2) is 5.4~kJ/mol and AFI (17.9) 2.5~kJ/mol below experiment, so their energy difference is 1.3~kJ/mol instead of 4.2, against 3.7 with rVV10. With rVV10 the error among the ten zeolites has only a weak trend with density ($0.5\pm0.2$~kJ/mol per T/1000~\AA$^3$, $0.3\pm0.2$ without ISV). Dispersion is therefore needed for the quantities studied here, which depend on energy and volume differences between open frameworks, and the remaining near-constant shift cancels in the energy and stress differences that control transitions and compressibility. The absolute stability of the zeolites with respect to quartz and the energetics of dense phases carry a bias of about 3~kJ/mol.

\begin{figure}[!htbp]
    \centering
    \includegraphics[width=\textwidth]{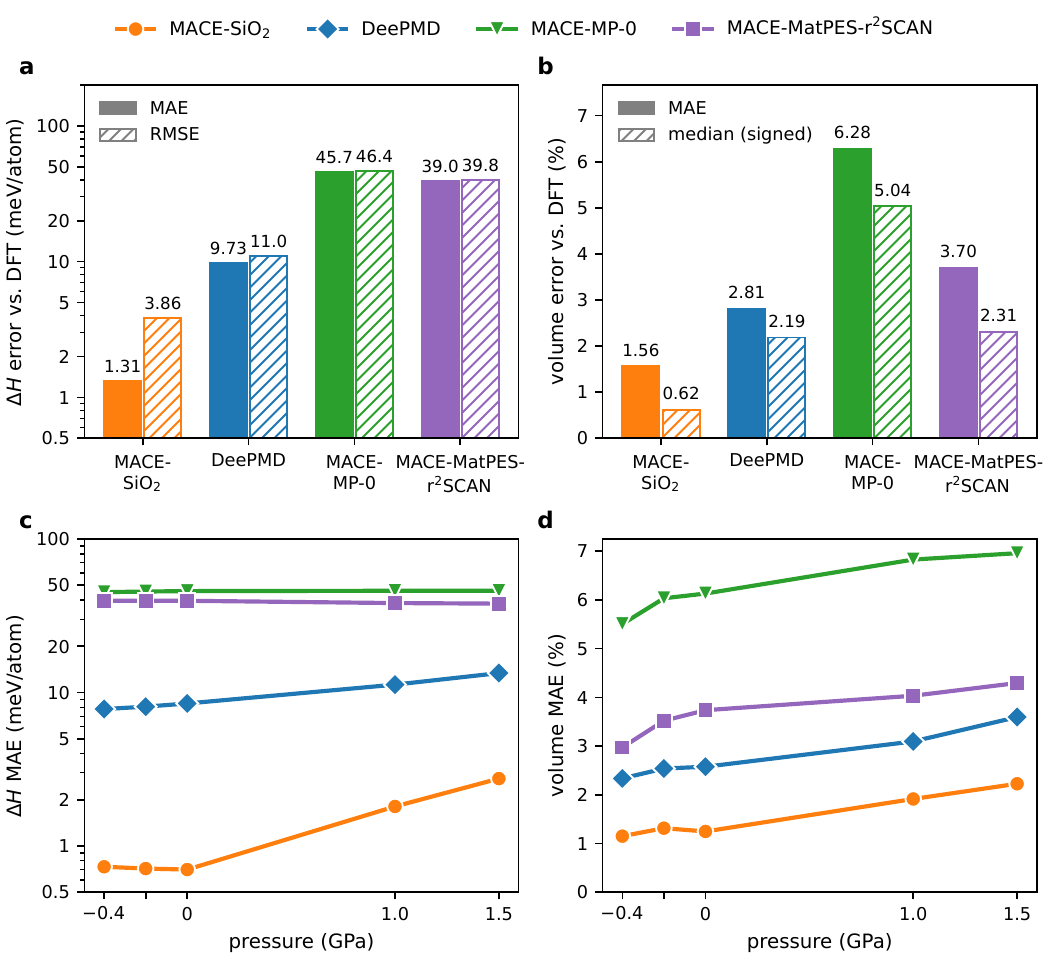}
    \caption{Errors of \MACEft{} (orange), \texttt{DeePMD} (blue), \MPzero{} (green) and the parent \MACEmp{} (purple) with respect to r$^2$SCAN+rVV10 on the 941 relaxed states (199 frameworks at $-0.4$, $-0.2$, 0, 1.0 and 1.5~GPa). Excess enthalpies are referenced to the $\alpha$-quartz of each method at the same pressure, with no fitted offset. (a) MAE and RMSE of the excess enthalpy $\Delta H$ (logarithmic scale); (b) MAE and median signed error of the cell volume; (c,d) MAE of $\Delta H$ and of the volume at each pressure.}
    \label{fig:energy_volume_scorecard}
\end{figure}

Agreement at the relaxed minima leaves the shape of the potential-energy surface around them to be tested. The \textbf{LTA} ring-mode spectrum probes harmonic curvature along network distortions. The calculated total phonon density of states and experimental infrared and Raman bands have different mode weights and selection rules, so the comparison provides a qualitative check on stiffness (Supplementary Note~\ref{sec:si_vdos}). The 300 K \textbf{FAU} pressure--volume relation extends this check to the elastic cost of volumetric strain. The fitted moduli depend on the equation-of-state form and lie within a relatively narrow range across the three models (Supplementary Note~\ref{sec:si_bulk}).

Negative thermal expansion probes anharmonic coupling between thermally populated framework motions and lattice strain. Changes in inter-tetrahedral angles have been proposed to explain the contraction of siliceous \textbf{CHA} measured by neutron diffraction\cite{woodcock1999negative}. \MACEft{} captures the negative sign and order of magnitude for \textbf{CHA}, \textbf{LTA} and \textbf{FAU} (Supplementary Note~\ref{sec:si_nte}). Its absolute cell dimensions are close to experiment for \textbf{CHA} and \textbf{LTA} across the sampled temperatures, with \texttt{DeePMD} showing a larger systematic volume overestimate for CHA. The temperature derivatives give a distinct comparison. \MPzero{} gives a closer experimental slope for \textbf{LTA} (Supplementary Figures~\ref{fig:s_t01_cha} and~\ref{fig:s_t01_lta}). Taken together, the global scorecard (Figure~\ref{fig:energy_volume_scorecard}), the quartz-relative inversions and these finite-temperature checks show why average equilibrium errors can obscure qualitative stability reversals and why equilibrium cell dimensions and response derivatives must be validated separately.

As a final represented-domain test, \textbf{HZF} (ZEO-5) probes the open, low-density extreme of the fine-tuning set; it is not among the 941 benchmark states and is compared with its DFT structure at 0~GPa (Methods). \MACEft{} gives a $+0.14\%$ volume error relative to DFT, preserves $P2_1/c$ symmetry and closely reproduces the quartz-relative energy (error of $-3.1$~meV/atom, with DFT \textbf{HZF} and quartz both at 700~eV; $\Delta E_\mathrm{quartz}=75.3$~meV/atom). \texttt{DeePMD} also preserves $P2_1/c$, with a quartz-relative error of $-6.2$~meV/atom and a $+2.56\%$ volume error. \MPzero{} gives a $+3.99\%$ volume error, substantially underestimates the quartz-relative energy and relaxes to $C2/c$ (Supplementary Note~\ref{sec:note_s10_sod_zeo5}). The combined structural and energetic agreement for \MACEft{} in this open framework motivates asking whether that balance extends to architectures absent from the target training set.

\subsection{Transferability to large- and extra-large-pore zeolites}
\label{sec:transferability}

A useful silica MLFF must retain accuracy across different framework architectures. We therefore test \MACEft{} on the 56 large- and extra-large-pore topologies of the benchmark (largest ring of 12 or more T atoms) that have no frame in its training set, 255 states in all. All frameworks are pure silica, but they differ in ring connectivity, channel topology and density, which affect how rotations of familiar tetrahedra can propagate through the network. Possible exposure during foundation-model pretraining is unknown. Most of these topologies (44 of the 56, for example BEA, IWW, DON and EMT) are in the training set of DeePMD (Si-ZEO22), so for DeePMD this is not a transfer test; on the 34 topologies of the benchmark that neither model has seen, \MACEft{} gives errors of 0.81 and 0.65~meV/atom in $\Delta E$ and $\Delta H$. More generally, 173 of the 199 frameworks of the benchmark have no frame in our training set, and \MACEft{} is as accurate on them as on the 26 zeolites it was trained on (MAE in $\Delta E$ of 1.01 and 1.05~meV/atom).

\begin{figure}[!htbp]
    \centering
    \includegraphics[width=\textwidth]{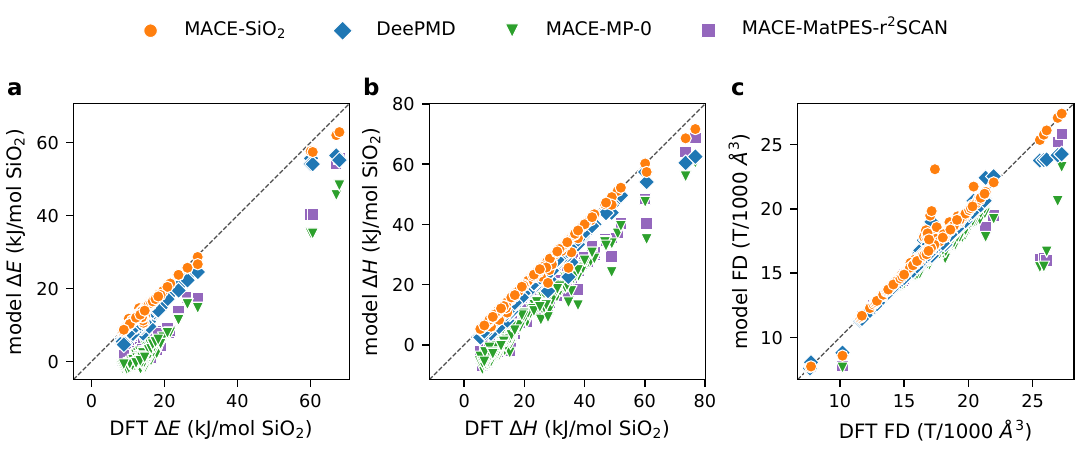}
    \caption{Transfer to the 56 large- and extra-large-pore topologies of the benchmark (largest ring of 12 or more T atoms) without frames in the training set of \MACEft{} (255 states at five pressures). Parity with r$^2$SCAN+rVV10 for \MACEft{} (orange), \texttt{DeePMD} (blue), \MPzero{} (green) and the parent \MACEmp{} (purple): (a) excess energy and (b) excess enthalpy with respect to $\alpha$-quartz, each method with its own quartz at the same pressure; (c) framework density. %
    }
    \label{fig:unseen_large_pore_parity}
\end{figure}

Different connectivities can impose different constraints on the orientations of locally similar tetrahedra and give different framework energies. We therefore assess both quantities. On the 56 large-pore topologies \MACEft{} gives mean absolute errors of 1.4 and 1.5~meV/atom in $\Delta E$ and $\Delta H$ and of 1.1\% in volume, against 10.1, 44.9 and 38.2~meV/atom in $\Delta E$ for \texttt{DeePMD}, \MPzero{} and the parent model (Figure~\ref{fig:unseen_large_pore_parity} and Supplementary Table~\ref{tab:s_unseen_large_pore_benchmark}). Its largest errors are in CFI ($-7$ to $-13$~meV/atom at all pressures) and in SOS at 0~GPa, which it collapses (framework density 23.1 against 17.4 in DFT). The errors of \MACEft{} do not grow with the largest ring of the framework either: over the 941 states, the median error is 0.44 to 0.66~meV/atom in every ring-size bin with four or more topologies except the 14-ring bin (3.1~meV/atom, dominated by CFI), whereas the errors of the other potentials are dominated by their shift with respect to quartz at all ring sizes (Supplementary Figures~\ref{fig:energy_error_ring_size_boxplots} and~\ref{fig:s_energy_error_ring_by_pressure}). For 33 of these topologies, whose relaxed structures were analysed in an earlier version of the benchmark (Supplementary Note~\ref{sec:si_compendium}), the mean bridging \SiOSi{} angle differs from DFT by $0.69^\circ$. This agreement establishes that relaxed-state accuracy transfers across unseen silica frameworks. However, relaxed minima alone do not constrain how much energy is required to deform the network, which we test next in \textbf{AFI}.

\subsection{Framework flexibility in AFI}
\label{sec:t08_t12_afi}

We next ask whether the potential reproduces the soft collective relaxation through which a zeolite accommodates applied strain. Pure-silica \textbf{AFI} (SSZ-24) provides a represented-framework validation case. Its symmetry-fixed and unconstrained fits compare responses with different access to cooperative tetrahedral tilting, \SiOSi{} hinging and in-plane shear.

\begin{figure}[!htbp]
    \centering
    \includegraphics[width=\textwidth]{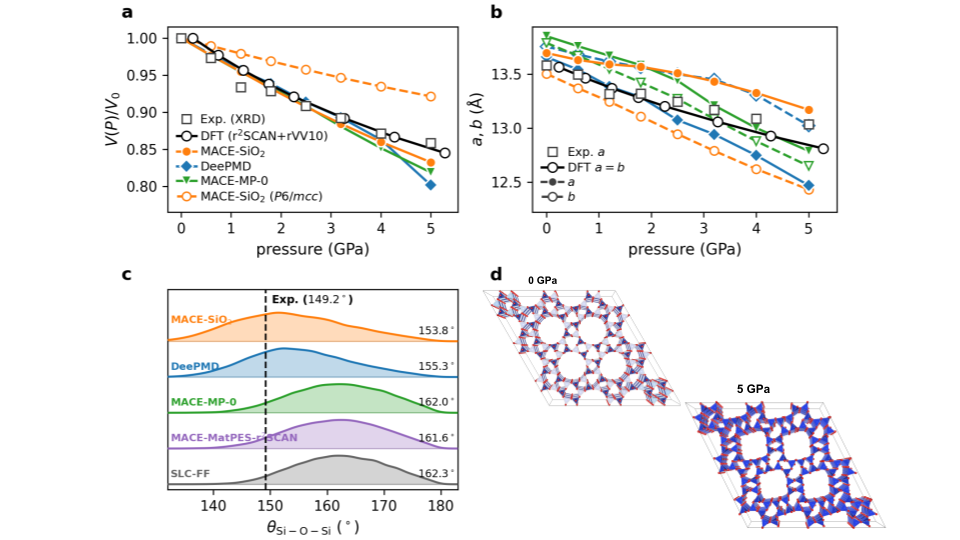}
    \caption{\textbf{AFI} (SSZ-24) under pressure and at 300~K. (a)~Cell volume normalised to the zero-pressure volume of each series: high-pressure XRD (open grey squares)\cite{Kim2013AFI}, \rscan{}+rVV10 (open black circles, at Pulay-corrected pressures) and the lowest-energy states of the unconstrained compression and decompression branches of \MACEft{} (orange), \texttt{DeePMD} (blue) and \MPzero{} (green); dashed orange line with open circles: \MACEft{} with the $P6/mcc$ symmetry imposed. (b)~Lattice parameters $a$ (solid lines, filled symbols) and $b$ (dashed lines, open symbols); DFT ($a=b$) and XRD ($a$) as in (a). (c)~\SiOSi{} angle distributions in 300~K MD (kernel density estimates), also for the parent \MACEmp{} (purple) and the core--shell force field SLC-FF (grey); vertical dashed line: mean \SiOSi{} angle of the Rietveld structure of SSZ-24\cite{bialek1991}.}
    \label{fig:t08_t12_afi_main}
\end{figure}

The highest-symmetry description of \textbf{AFI}, in space group $P6/mcc$, contains a linear \SiOSi{} environment. In the Rietveld structure of SSZ-24 at room temperature\cite{bialek1991}, the oxygen of the nominally linear bridge is split over two half-occupied positions, with Si--O--Si angles of $155^\circ$ and $165^\circ$, and the mean Si--O--Si angle over the four oxygen sites is $149.2^\circ$. Rigid-ion interatomic potentials cannot describe such departures from linear angles, whereas shell-model potentials can, as shown for the isostructural aluminophosphate AlPO$_4$-5\cite{ruizsalvador1996space}. \textbf{AFI} therefore requires a well-balanced potential to describe its structure and provides a simple test for fine benchmarking. At 300 K, \MACEft{} samples a broad distribution of instantaneous bent configurations centred at $153.8^\circ\pm9.6^\circ$ (Figure~\ref{fig:t08_t12_afi_main}c), $4.6^\circ$ above the experimental mean and well within the width of its thermal distribution. \texttt{DeePMD} is centred at $155.3^\circ$, $6.1^\circ$ above experiment, whereas \MPzero{}, the parent \MACEmp{} and the core--shell SLC-FF are centred at $161.6$--$162.3^\circ$, about $13^\circ$ above it.

The symmetry-fixed $P6/mcc$ compression fit gives a BM2 bulk modulus of $51.33$ GPa, more than twice the $18.07$ GPa obtained for the lowest-potential-energy states selected at each pressure from the sampled unconstrained branches, against 21.2~GPa for DFT and $21.7\pm0.3$~GPa measured for SSZ-24\cite{Kim2013AFI} (Figure~\ref{fig:t08_t12_afi_main}a,b, Supplementary Note~\ref{sec:note_s16_afi} and Supplementary Table~\ref{tab:s_afi_eos_summary}). In the softer response, the in-plane lattice parameters separate. This is consistent with strain accommodation by coupled tilting and shear of nearly rigid tetrahedra, as envisaged by rigid-unit and flexibility-window descriptions\cite{hammonds1998rigid,kapko2010flexibility}, and relaxing the internal coordinates at fixed imposed strain also lowers the fitted stiffness in the separate DFT shear benchmark (Supplementary Figure~\ref{fig:s_prove_stiffness_scaling}). Normal-mode analyses of other silica polymorphs illustrate how coupling to internal coordinates can lower the elastic cost of compression\cite{astala2005normal}. The two \textbf{AFI} fits use different optimisation protocols and branch selection, which preclude attributing the modulus difference to individual modes.

While the bulk modulus provides an experimental check on macroscopic stiffness, the experimental deformation pathway remains open, and \textbf{AFI} leaves untested whether the potential can follow a pressure-induced transformation between distinct basins.

\subsection{Pressure-induced phase transitions in \textbf{RHO} and \textbf{PWN}}
\label{sec:t05}

We next test whether \MACEft{} follows pressure-induced instabilities that drive an open framework into a distinct distorted basin. The potential must describe deformation towards instability, collective symmetry lowering and the pressure-dependent enthalpic competition between the states, with the $PV$ term increasingly favouring smaller volumes as pressure rises.

\begin{figure}[!htbp]
    \centering
    \includegraphics[width=\textwidth]{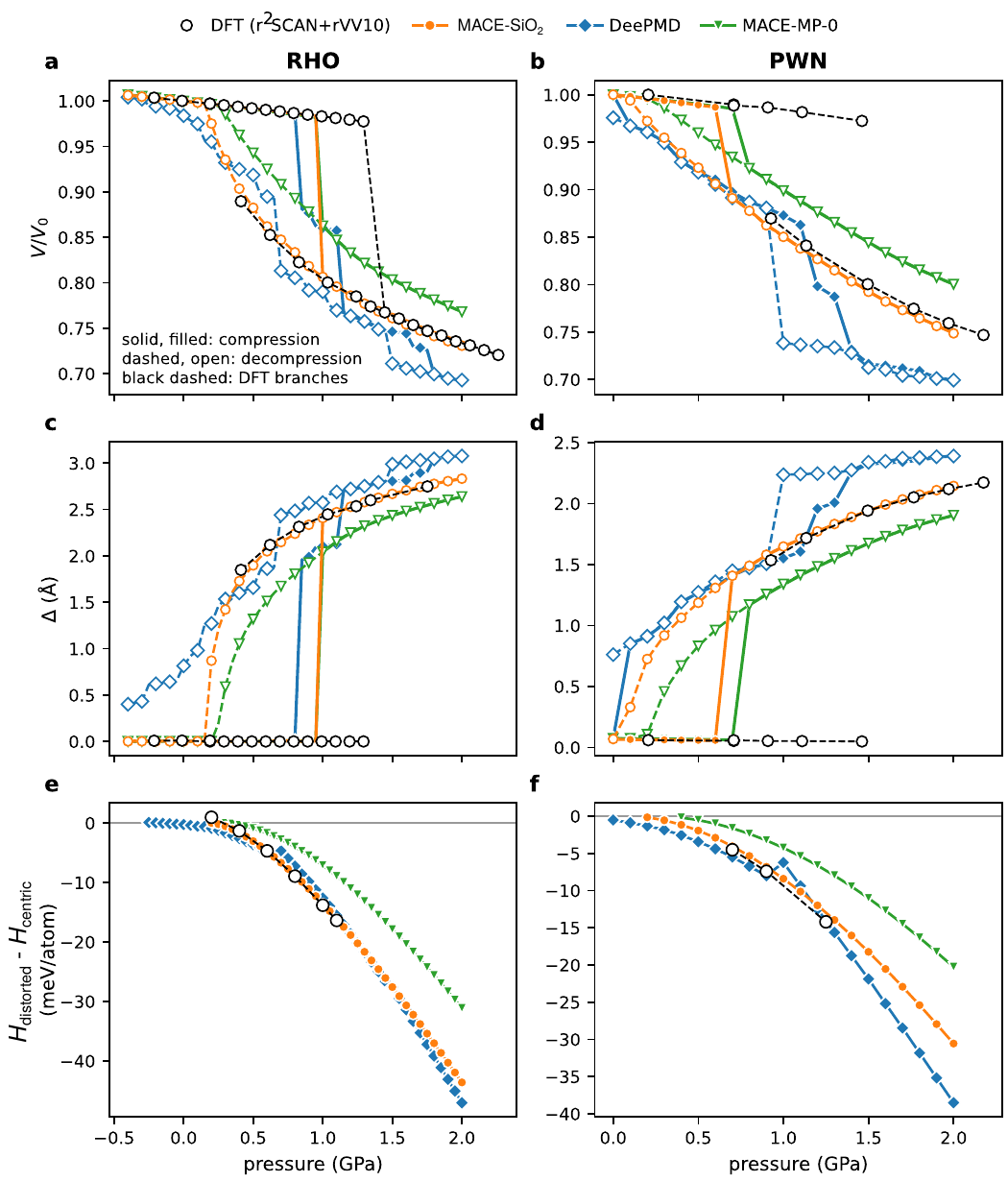}
    \caption{Pressure-induced collapse of all-silica \textbf{RHO} (left) and \textbf{PWN} (right): (a,b) relative volume $V/V_0$; (c,d) mean elliptic distortion $\Delta$ of the eight-membered rings; (e,f) enthalpy of the distorted form minus that of the centric form. Potentials (sequential relaxations, Methods): compression of the centric form (solid lines, filled symbols) and decompression of the collapsed form (dashed lines, open symbols); in (e,f), centric form with its $Im\bar{3}m$ symmetry imposed. DFT (r$^2$SCAN+rVV10; \textbf{RHO}: compression scan and single points, \textbf{PWN}: relaxations): open black circles, joined by black dashed lines within each branch; in (a--d) at the converged pressure (nominal pressure plus the Pulay correction, Methods), in (e,f) at the nominal pressure.}
    \label{fig:t05_transition}
\end{figure}

\textbf{RHO} is represented in fine-tuning and provides phase-transition validation. \textbf{PWN}, the framework of the aluminosilicate PST-29\cite{lee2018pst29}, is studied here as an all-silica framework absent from the target fine-tuning ensemble and tests transfer within the embedded isoreticular \textbf{RHO} family\cite{lee2018pst29}. In both frameworks, elliptic distortion of the double eight-membered rings (D8Rs) marks the collective deformation that accompanies volume contraction (Figure~\ref{fig:t05_transition}). Pressure-dependent symmetry changes and ring distortions observed in cation-containing aluminosilicate \textbf{RHO} give structural context for this marker\cite{nearchou2019pressure}.

In \textbf{RHO}, all three potentials leave the open basin and reach the collapsed $I\bar{4}3m$ form (Figure~\ref{fig:t05_transition}a,c). The comparison that does not depend on the optimisation path is the enthalpy of the two forms (Figure~\ref{fig:t05_transition}e). DFT places the static crossing at 0.28~GPa, with the collapsed form 13.8~meV/atom lower at 1.0~GPa. \MACEft{} places it at 0.20~GPa and reproduces the DFT enthalpy difference at the six DFT pressures between 0.2 and 1.1~GPa with a mean absolute error of 0.3~meV/atom ($-13.5$ against $-13.8$~meV/atom at 1.0~GPa). \texttt{DeePMD} has a mean absolute error of 1.2~meV/atom but puts the collapsed form below the centric one already at 0~GPa (crossing at $-0.18$~GPa), and \MPzero{} recovers only half of the stabilisation of the collapsed form (mean absolute error 4.0~meV/atom; $-7.1$~meV/atom at 1.0~GPa), its distorted branch merging continuously with the centric one near 0.3~GPa. On decompression, the volumes and ring distortions of \MACEft{} follow the DFT single points of the distorted branch once these are placed at their converged pressure (Figure~\ref{fig:t05_transition}a,c), and its collapsed form reopens continuously and returns to the centric form at 0.15~GPa, close to its enthalpy crossing. The pressures at which the centric form collapses under compression are mechanical limits and depend on how the symmetry is broken: with the random displacement, \MACEft{} and \MPzero{} collapse at 1.0~GPa and \texttt{DeePMD} at 0.85~GPa, whereas the DFT scan, which did not break the symmetry, stayed centric up to 1.1~GPa of nominal pressure (1.3~GPa converged), an upper bound of its mechanical limit.

\textbf{PWN} tests whether this collective response transfers when the connectivity changes. Related core--shell work examined pressure-induced distortions in the guest-free \textbf{RHO} family and reported r$^2$SCAN+rVV10 calculations for \textbf{RHO} and PWN\cite{balestra2026pressurevalve}. The DFT relaxations that start from the centric structure stay centric up to 1.25~GPa of nominal pressure, while the distorted form is lower in enthalpy by 4.5, 7.4 and 14.2~meV/atom at 0.7, 0.9 and 1.25~GPa, so the static crossing lies near or below 0.3~GPa. \MACEft{}, which has not seen \textbf{PWN} in training, gives 4.1, 6.8 and 13.0~meV/atom at the same pressures and a crossing near 0.2~GPa; \texttt{DeePMD} gives 5.5, 8.0 and 14.1~meV/atom but again favours the distorted form at all pressures, and \MPzero{} gives 1.6, 3.3 and 7.3~meV/atom (Figure~\ref{fig:t05_transition}f). Under compression, \MACEft{} collapses at 0.7~GPa, \MPzero{} at 0.8~GPa and \texttt{DeePMD} at 0.1~GPa, and the distorted structures of \MACEft{} follow the DFT relaxations of the distorted form in volume and ring distortion (Figure~\ref{fig:t05_transition}b,d).

Thus, while the pressure at which the centric form collapses is a mechanical limit that depends on how the optimiser breaks symmetry, the enthalpy difference between the two forms is path-independent: \MACEft{} reproduces it to 0.3~meV/atom in \textbf{RHO} and 0.8~meV/atom in unseen \textbf{PWN}, whereas \texttt{DeePMD} favours the collapsed basin already at 0~GPa and \MPzero{} recovers only half of its stabilisation. The comparison also highlights an important methodological lesson: a potential trained on both energies and stresses learns the pressure implied by the energy--volume curve when the reference analytic stresses are not fully converged, so most of the apparent stress error of \MACEft{} reflects the Pulay stress of the 700~eV DFT reference (Methods). Note that the compression branches bracket mechanical stability, the decompression branches indicate persistence of the distorted phase, and the enthalpy crossing locates the 0~K preference; none of these static branches gives finite-temperature coexistence, activation barriers or transition kinetics. The spread in model performance next raises the question of whether a simple topological descriptor can account for the remaining errors across frameworks.

\subsection{Predicted negative linear compressibility in JU-87}
\label{sec:ju87_3mr}

The largest ring alone is thus an incomplete predictor of model difficulty. Large channels can coexist with small rings that impose acute \SiOSi{} angles and restrict hinging (Supplementary Figure~\ref{fig:strain_scale_4mr}), and classical force-field analyses assign different strains to the same double four-membered ring in different frameworks, because the surrounding network modulates the energetics of a given ring motif\cite{sastre2006rings}. The benchmarks above isolate neither a single error descriptor nor the contribution of any subset of the training data, so targeted tests of the deformation of interest remain essential alongside equilibrium benchmarks of adapted potentials\cite{radova2025frozen,grandel2026targeted}. We finally ask whether \MACEft{} can predict a non-trivial mechanical response in a recently reported framework that combines both features. Pure-silica JU-87 combines extra-large 18MR channels with three-membered rings (3MRs)\cite{Jiao2026JU87}. The target fine-tuning set includes 3MR environments through OBW and WEI. The combined 18MR/3MR architecture is absent, so the prediction tests the collective response of familiar local motifs coupled through a different network.

\begin{figure}[!htbp]
    \centering
    \includegraphics[width=\textwidth]{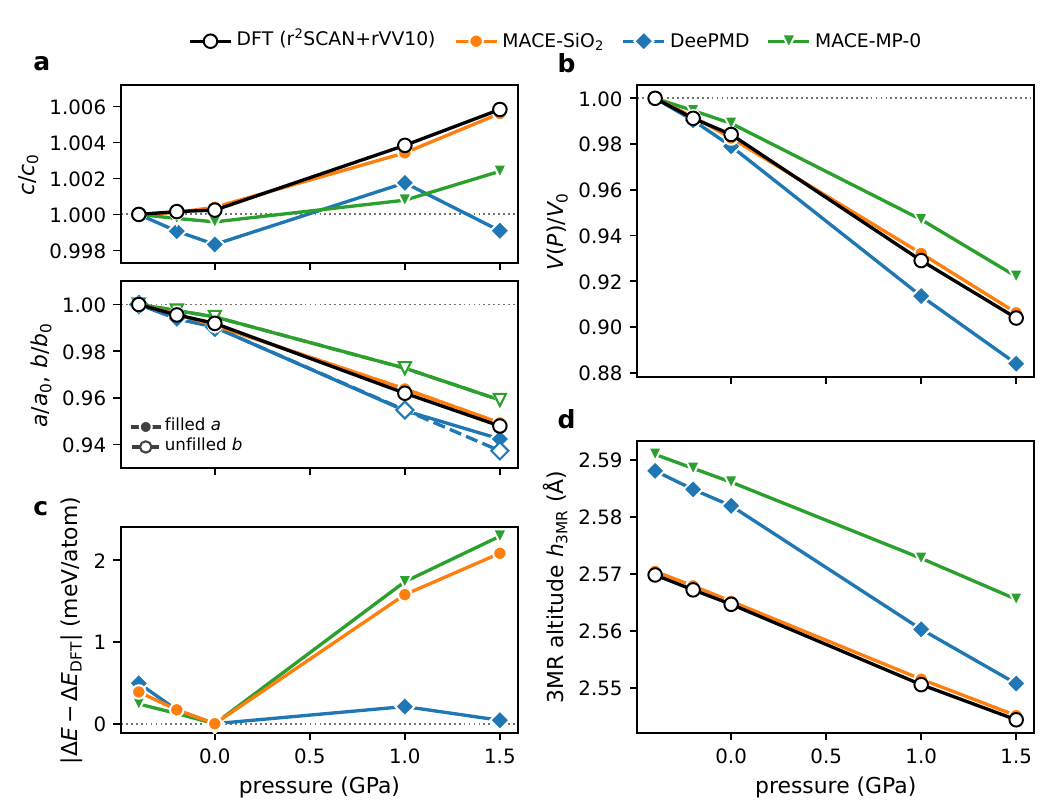}
    \caption{\textbf{JU-87} (18- and 3-membered rings) from $-0.40$ to $+1.50$~GPa: (a)~cell parameters $c/c_0$ (top), $a/a_0$ (bottom, solid lines, filled symbols) and $b/b_0$ (dashed lines, open symbols); (b)~volume $V/V_0$; (c)~absolute error of the strain energy (referenced to 0~GPa) with respect to DFT; (d)~mean altitude $h_{\mathrm{3MR}}$ of the Si triangles of the three-membered rings. In (a,b) each method is normalised to its own value at $-0.40$~GPa (dotted lines: unity). \rscan{}+rVV10 (open black circles), \MACEft{} (orange circles), \texttt{DeePMD} (blue diamonds) and \MPzero{} (green inverted triangles).}
    \label{fig:t10_ju87_benchmark}
\end{figure}

DFT and \MACEft{} both predict axial expansion accompanied by volume contraction while retaining $P6_3/m$ ($a=b$), whereas \texttt{DeePMD}\cite{sours2023predicting} predicts net axial contraction and in-plane $a \neq b$ splitting ($P\bar{1}$) (Figure~\ref{fig:t10_ju87_benchmark}a,b and Table~\ref{tab:ju87_comparison}). From $-0.40$ to $+1.50$~GPa, the net axial expansions along $c$ are $+0.58\%$ for DFT and $+0.56\%$ for \MACEft{}, the signature of negative linear compressibility over the sampled interval (though the endpoint strains leave the differential compressibility at each pressure undetermined; prior elastic-tensor calculations predicted negative linear compressibility in candidate all-silica zeolites\cite{coudert2013mechanical}).

\MACEft{} also tracks the pressure evolution of the mean 3MR geometric altitude $h_{\mathrm{3MR}}$, consistent with coupled framework deformation, while the ring metric alone leaves the individual atomic motions unresolved. With every method, all the three-membered rings stay intact at every pressure. \MPzero{} retains $P6_3/m$ and predicts a smaller axial expansion ($+0.24\%$), whereas \texttt{DeePMD} gives $-0.09\%$ and lowers symmetry to $P\bar{1}$ at $1.50$~GPa despite having a smaller scalar strain-energy MAE than \MACEft{}. This contrast underscores why scalar energy accuracy and local tetrahedral geometry are insufficient on their own to guarantee fidelity along a soft mechanical coordinate, and why relative model performance is inherently observable-dependent.

To the best of our knowledge, negative linear compressibility has not previously been reported for \textbf{JU-87}; the predicted channel-axis expansion under hydrostatic compression can be tested directly by pressure-dependent diffraction.
\begin{table}[!htbp]
    \centering
    \caption{\textbf{JU-87} from $-0.40$ to $+1.50$~GPa: space group, MAE of the volume and of the mean three-membered-ring altitude with respect to DFT, and axial strain $\Delta c/c_0$.}
    \label{tab:ju87_comparison}
    \small
    \begin{tabular}{lcccc}
        \toprule
        \textbf{Model} & \textbf{Space Group} & \textbf{Volume MAE} & \textbf{3MR altitude MAE} & \textbf{$\Delta c/c_0$} \\
        & ($P=0\to1.5$ GPa) & (\%) & (\AA) & (\%) \\
        \midrule
        DFT & $P6_3/m\to P6_3/m$ & --- & --- ($h_0=2.565$) & $+0.58$ \\
        \MACEft{} & $P6_3/m\to P6_3/m$ & 0.28 & 0.0007 & $+0.56$ \\
        \texttt{DeePMD} & $P6_3/m\to P\bar{1}$ & 1.96 & 0.0139 & $-0.09$ \\
        \MPzero{} & $P6_3/m\to P6_3/m$ & 4.68 & 0.0215 & $+0.24$ \\
        \bottomrule
    \end{tabular}
\end{table}

\section{Conclusions}
\label{sec:Conclusions}
Sampling the equation of state of a small, structurally diverse set of frameworks is a data-efficient way to build a potential for silica zeolites. With 26,507 configurations of 31 structures, eleven times fewer than the training set of DeePMD, \MACEft{} reproduces the quartz-referenced energies of 199 frameworks at five pressures within 1.0~meV/atom and their volumes within 1.6\%, with the same accuracy on the 173 frameworks it never saw as on the represented ones, and keeps all of them above $\alpha$-quartz. Its errors rise from about 0.7~meV/atom between $-0.4$ and 0~GPa to 1.8~meV/atom at 1.5~GPa. The general-purpose foundation models are shifted by 39 to 46~meV/atom with respect to quartz, and \MPzero{} inverts the stability of half of the zeolites: most of their error is a systematic shift that fine-tuning on data with dispersion removes.

The analysis of the training data suggests why a few frameworks suffice. Sampling each framework under tension and compression spreads its volume per T atom over 12.7\% instead of the 4.3\% of ambient-pressure sampling, reaches collapsed states with the Si--O connectivity intact, and produces local environments that ambient-pressure sampling does not visit, a fraction that grows from 11\% near 0~GPa to half above 2~GPa. Training on these states with their stresses ties the energy of each framework to its own compressibility, instead of leaving it to be inferred from the differences between frameworks, and the distorted environments of the sampled frameworks appear to cover the environments of the unseen ones.

The same data carry over to collective responses that equilibrium benchmarks do not probe. \MACEft{} follows the internal relaxation that lowers the bulk modulus of \textbf{AFI} from 51 to 18~GPa, close to the experimental 21.7~GPa; it reproduces the enthalpy balance between the open and collapsed forms of \textbf{RHO} (crossing at 0.20 against 0.28~GPa) and of \textbf{PWN}, absent from training; and it reproduces, with DFT, the axial expansion of \textbf{JU-87} under hydrostatic compression ($+0.56\%$ against $+0.58\%$), where \texttt{DeePMD}, despite a smaller strain-energy error, predicts contraction and a symmetry change. Relative performance therefore depends on the observable, and collective responses have to be validated directly; the negative linear compressibility of JU-87 can be tested by pressure-dependent diffraction.

Two limitations remain. The reference level places the zeolites about 3~kJ/mol too high with respect to quartz when compared with calorimetry, and its analytic stresses at 700~eV carry a Pulay stress of 0.2--0.3~GPa, proportional to the atomic density; the model follows the converged pressure given by the energies, so DFT pressures have to be corrected before transition pressures are compared. The finite-temperature transitions of these frameworks, for which the pressure-sampled data were designed, are the subject of a separate study.

\section{Methods}
\label{sec:Methodology}
\subsection{Reference calculations}
\label{sec:met:dft}
The reference energies, forces and stress tensors were computed with density functional theory (DFT), using the r$^2$SCAN meta-GGA functional\cite{furness2020r2scan} together with the rVV10 non-local dispersion correction\cite{Sabatini2013rVV10,ning2022} (r$^2$SCAN+rVV10, $b = 11.95$, $C = 0.0093$). All the calculations were done with VASP (version 6.5)\cite{Kresse1996VASP} and the projector augmented-wave method\cite{blochl1994,Kresse1999PAW}, with a plane-wave cutoff of 700~eV, the \texttt{Accurate} precision setting which represents the augmentation charges on a grid twice as fine as that of the wavefunctions and aspherical contributions inside the PAW spheres. The Brillouin zone was sampled with $\Gamma$-centred meshes with a maximum spacing of 0.5~\AA$^{-1}$, which reduce to the $\Gamma$ point for most zeolite cells. The electronic loop was converged to $10^{-6}$~eV, and the energies extrapolated to zero smearing were used as labels.

\subsection{Training data}
\label{sec:met:data}
The data set contains 26\,507 configurations (from 12 to 384 atoms per cell) taken from 419 DFT trajectories of 31 SiO$_2$ structures: four dense polymorphs ($\alpha$-quartz, cristobalite, tridymite and coesite), and 27 zeolite frameworks, that is, \textbf{AST} (largest ring of six T atoms), ten small-pore (8-ring), eight medium-pore (9- and 10-ring) and seven large-pore (12-ring) frameworks, plus the extra-large-pore \textbf{HZF} (ZEO-5, with intersecting 20- and 16-ring channels)\cite{iza_database,gao2024}. The IZA framework densities of the zeolites go from 10.8 (\textbf{HZF}) to 19.0~T/1000~\AA$^3$ (\textbf{GOO}). We performed four types of calculations:
(i) single points of the structures relaxed at target pressures of $-0.4$, $-0.2$, 0, 1.0 and 1.5~GPa;
(ii) fixed-cell molecular dynamics (MD) at these relaxed geometries, with a linear temperature ramp from 300 to 1500~K;
(iii) NPT MD at 450~K at the same target pressures; and
(iv) NPT MD at 1000~K and the same target pressures for AFX, GOO, HEU, MOR, RHO, WEI, coesite, cristobalite and tridymite. Each MD run had at most 500 steps. In the MD runs (time step of 0.5~fs, Langevin thermostat and, in the NPT runs, Parrinello--Rahman dynamics of the cell\cite{parrinello1981}), we kept one of every five stored DFT steps, with a maximum of 100 configurations per trajectory. The instantaneous pressure of 98\% of the configurations is between $-2.7$ and $+3.2$~GPa.

Two features of the data set are relevant for the transitions studied in this work. First, the relaxed volumes show the pressure-induced collapse of RHO (and also of CHA, AFX and AST) between 0 and 1~GPa, and since NPT trajectories were run at every target pressure, both the open and the collapsed forms of RHO are sampled, although the transformation path between them is not. Second, all the MFI configurations are monoclinic (angle between the 19.7~\AA{} and 13.3~\AA{} axes between 90.13$^\circ$ and 92.25$^\circ$), so the orthorhombic form of MFI is not part of the training data.

To compare the data sets (Figure~\ref{fig:dataset}a and Section~\ref{sec:dataset}), each Si atom was described by its SOAP power spectrum\cite{bartok2013soap} (Si and O neighbours, cutoff 6~\AA, the cutoff of MACE; $n_\mathrm{max}=8$, $l_\mathrm{max}=6$, Gaussian width 0.5~\AA; DScribe 2.1.2\cite{himanen2020dscribe}), normalised to unit length. We took 12 random Si atoms of each of the 154 IZA silicate frameworks, 6 random Si atoms in each of up to 40 random configurations of every structure of our data set (from the 5302 configurations of the validation and test subsets, a random 20\% of the data), 6 Si atoms in each of 40 random configurations of each of the 187 training topologies of Si-ZEO22, and all the Si atoms of the 151 MatPES SiO$_2$ cells, about 54\,000 environments in total. The principal components (scikit-learn\cite{pedregosa2011scikit}) were fitted on the IZA and MatPES environments plus 1800 random environments of each of the other two sets, so that the much larger Si-ZEO22 sample does not dominate the axes; PC1 and PC2 explain 57\% and 15\% of the variance. Their meaning was assigned by correlating them, environment by environment, with the number of Si atoms within 6~\AA{} and in the shells at 3.4--5 and 5--6~\AA{}, the \SiOSi{} angles and rings of the central Si, and the framework density. PC1 correlates with the number of Si atoms within 6~\AA{} ($r=-0.93$ in our data set, $-0.88$ in the IZA structures). PC2 correlates with the fraction of those Si atoms that lie at 5--6~\AA{} ($r=0.57$, 0.65 and 0.59 in our data set, the IZA structures and MatPES) and, in the IZA structures, with the mean \SiOSi{} angle of the central Si ($r=0.68$) and its number of four-membered rings ($r=-0.48$); its correlation with the framework density changes sign between sets ($+0.37$ in the IZA structures, $-0.39$ in our data set). The coverage quoted in Section~\ref{sec:dataset} was computed in the full SOAP space: an environment of our data set counts as covered by Si-ZEO22 when its nearest Si-ZEO22 environment is closer than the 95th percentile of the nearest-neighbour distances within each set (4000 random environments of each). The rare ring motifs of Figure~\ref{fig:dataset}c are the rarest shortest-circuit ring motifs that together make up 10\% of the T atoms of the IZA silicate frameworks; Si-ZEO22 is counted on 185 of its 187 training topologies (BEA and STO have no IZA structure file), weighted by their number of configurations, and including the 151 MatPES SiO$_2$ cells of our replay head does not change the share of our data set (19\%) and adds 2 of the 47 rare motif types. In Figure~\ref{fig:dataset}d the reference volume is the r$^2$SCAN+rVV10 single point of our data set at 0~GPa or, for AST, ITE, ITW and PHI, the benchmark relaxation. The sampling conditions of Figure~\ref{fig:dataset}b are relaxations, fixed-cell MD with a ramp from 300 to 1500~K and NPT MD at 450 and 1000~K for our data set; MD at 0.1--10~bar for Si-ZEO22; and MD at 300~K and 1~atm for MatPES.

\subsection{Model and fine-tuning}
\label{sec:met:finetune}
\MACEft{} is a MACE equivariant message-passing network\cite{batatia2022mace} obtained by fine-tuning the MACE-MATPES-r$^2$SCAN-0 foundation model (file \texttt{MACE-matpes-r2scan-omat-ft}, \MACEmp{} in the following)\cite{batatia2024foundation,macefoundations}, which was trained on the r$^2$SCAN data of MatPES\cite{kaplan2025matpes}. We kept the architecture of the foundation model without changes: two interaction layers with 128 scalar and 128 vector channels ($128\times0\mathrm{e}+128\times1\mathrm{o}$), spherical harmonics up to $l_{\max}=3$, correlation order 3 (body order 4 per layer), a radial cutoff of 6~\AA{} (receptive field of 12~\AA) with 10 Bessel functions and a polynomial envelope ($p=5$), and a Ziegler--Biersack--Littmark short-range repulsion\cite{zbl1985}. After restricting the element embedding to O and Si, the model has 657\,758 parameters. The total energy is written as $E=\sum_i E_0(Z_i)+\sum_i\varepsilon_i$, where $\varepsilon_i$ is the atomic energy given by the network and the isolated-atom energies are fixed to $E_0(\mathrm{O})=-2.95291232$~eV and $E_0(\mathrm{Si})=-3.87883890$~eV. %
Forces and stress are obtained as derivatives of $E$ with respect to the atomic positions and to the cell strain.

In order to keep the generality of the foundation model while reaching DFT accuracy for silica, we used multi-head fine-tuning\cite{batatia2024foundation}: two output heads share the same backbone (embedding, interaction and product layers). The \emph{target head} is trained on the r$^2$SCAN+rVV10 data, and the \emph{replay head} is trained on 399 MatPES r$^2$SCAN configurations of Si--O compounds\cite{kaplan2025matpes} (3 to 36 atoms; 151 of them with SiO$_2$ stoichiometry), with the MatPES labels (energies, forces and stresses) and the atomic energies of the foundation model. The replay configurations were split at random into 360 for training and 39 for validation. Only the target head is used in the simulations.

The DFT data were added in two stages, and at each stage they were split at random into training, validation and test sets (80:10:10). Data set A (epochs 0 to 39) contains 22\,655 configurations of 29 structures, from all the single points, fixed-cell MD and 450~K NPT MD available at that moment. Data set B (epochs 40 and 41) is the complete data set (26\,507 configurations of 31 structures), which adds to set A 3852 configurations: 1319 from the 1000~K NPT runs, 1933 from 450~K NPT runs and 600 from fixed-cell MD, with 900 configurations each of cristobalite and tridymite. Set B was split again at random, giving 21\,205, 2650 and 2652 configurations for training, validation and test. Because the two random partitions differ, 1838 of the 2652 test configurations of set B were training configurations of set A, and 1819 of the 2266 test configurations of set A are training configurations of set B. We therefore also report the errors on the 1033 test configurations (of set A or B) that were not used for training in either stage.

The loss is the ``universal'' loss of MACE, a Huber loss\cite{huber1964} on the energy per atom, the force components and the stress components,
\begin{equation}
  \mathcal{L}=w_E\left\langle h_\delta\!\left(\frac{\hat E-E}{N}\right)\right\rangle
             +w_F\left\langle h_\delta\!\left(\hat F_{i\alpha}-F_{i\alpha}\right)\right\rangle
             +w_\sigma\left\langle h_\delta\!\left(\hat\sigma_{\alpha\beta}-\sigma_{\alpha\beta}\right)\right\rangle ,
  \label{eq:met:loss}
\end{equation}
where the hats denote predictions, $N$ is the number of atoms, the averages run over the configurations, atoms and Cartesian components of each batch, and $\delta=0.01$ (in eV/atom, eV/\AA{} and eV/\AA$^3$). We trained \MACEft{} for 42 epochs, the first 40 (0 to 39) on data set A with the weights $w_E:w_F:w_\sigma=1:10:10$ and the last two (40 and 41) on data set B with the weights $10:1:1$, which give more weight to the energies. We used the Adam optimiser with the AMSGrad correction\cite{kingma2015,reddi2018}, a learning rate of $10^{-4}$, a batch size of 4, an exponential moving average (EMA) of the weights with decay 0.999, a weight decay of $10^{-8}$ and gradient-norm clipping at 10. The model of epoch 41, with the EMA weights, is the one used in this work. The training was done with MACE 0.3.15, PyTorch\cite{paszke2019} and the cuEquivariance kernels\cite{cueq} (CUDA 12.8) on a single NVIDIA GeForce RTX 5090 GPU; the input files are given in the Supporting Information (Section~\ref{sec:esi:mace}). %

Table~\ref{tab:met:errors} gives the errors of \MACEft{} on the validation and test sets of data set B. It is important to note that consecutive stored MD frames are only five ionic steps apart, so a random partition by configuration places strongly correlated frames in the training and test sets (for 96\% of the test configurations, the neighbouring frame of the same trajectory is in the training set). These errors therefore measure the accuracy of the interpolation inside the sampled trajectories, and not the transferability to unseen structures, which is discussed in Section~\ref{sec:transferability}. %

\begin{table}[!htbp]
  \centering
  \small
  \caption{Errors of \MACEft{} (epoch 41) with respect to r$^2$SCAN+rVV10 on data set B (random partition by configuration). Validation: root-mean-square errors (RMSE) reported by MACE at the end of the training; test: computed with the MACE calculator of ASE\cite{Larsen2017ASE} on all the energy, force and stress components; stress errors in GPa in parentheses. The last row uses only test configurations that were not training configurations in either stage of the fine-tuning.}
  \label{tab:met:errors}
  \begin{tabular}{l r cc cc cc}
    \toprule
    & & \multicolumn{2}{c}{Energy (meV/atom)} & \multicolumn{2}{c}{Forces (meV/\AA)} & \multicolumn{2}{c}{Stress (meV/\AA$^3$)} \\
    \cmidrule(lr){3-4}\cmidrule(lr){5-6}\cmidrule(lr){7-8}
    Set & Configurations & MAE & RMSE & MAE & RMSE & MAE & RMSE \\
    \midrule
    Validation & 2650 & --   & 0.54 & --   & 6.14 & --           & 0.87 (0.139) \\
    Test       & 2652 & 0.33 & 0.51 & 4.26 & 6.18 & 0.75 (0.120) & 1.06 (0.170) \\
    Test, not used in either stage & 1033 & 0.38 & 0.62 & 4.43 & 6.28 & 0.51 (0.081) & 0.86 (0.137) \\
    \bottomrule
  \end{tabular}
\end{table}

\subsection{Benchmarks at 0~K}
\label{sec:met:bench}
The benchmark set contains relaxed structures of 205 SiO$_2$ frameworks (IZA zeolite topologies, and the four dense polymorphs) at $-0.4$, $-0.2$, 0, 1.0 and 1.5~GPa. They were computed with the same functional as the training data (r$^2$SCAN+rVV10, $b=11.95$, $C=0.0093$) and the same PAW potentials, but with lower cutoffs: 500~eV for the plane waves, with PREC = Accurate,
and the $\Gamma$ point only (KSPACING = 0.5~\AA$^{-1}$ gives a single $k$-point for all the cells). The cell and the atomic positions were relaxed together (ISIF = 3) at the target pressure (PSTRESS) until the energy changed by less than $10^{-5}$~eV, with VASP 6.5.0 (859 structures) or 6.3.1 (89). In all of them the residual forces are below 0.011~eV/\AA{} and the residual pressures below 0.013~GPa. Of the 951 completed calculations we excluded the four ESV structures, whose POSCAR lists O before Si while the POTCAR lists Si before O, and STT at 0~GPa, whose final energy is 3~eV/atom above the values at the other pressures. This leaves 946 states: 941 framework states and $\alpha$-quartz (288 atoms) at each pressure, the latter with the same settings as the frameworks. The 941 states belong to 199 zeolite topologies: the completed calculations include no \textbf{HZF}, cristobalite, tridymite or coesite structure, so \textbf{HZF} is compared with the DFT structure relaxed at 0~GPa in the training data (700~eV, with quartz at the same cutoff), and cristobalite, tridymite and coesite are compared with calorimetry instead (Supplementary Note~\ref{sec:si_calorimetry}). With the production settings of the training data, a primitive cell of quartz with a $6\times6\times6$ $k$-point mesh gives the same energy as the 288-atom cell at the $\Gamma$ point within 0.03~kJ/mol and the same volume within 0.01\%.

Each state was relaxed with each potential at the same pressure, starting from the DFT structure and optimising atoms and cell together (FrechetCellFilter of ASE\cite{Larsen2017ASE}): FIRE\cite{bitzek2006structural} until the maximum force was below 0.005~eV/\AA, then RFO with a maximum step of 0.04~\AA{} until it was below 0.001~eV/\AA, with at most 3000 steps in each stage. The potentials are \MACEft{} (epoch~41, target head), MACE-MP-0 (medium), the parent model MACE-MATPES-r$^2$SCAN-0 and DeePMD (Si-ZEO22 model); the MACE models were run in double precision. All the 941 relaxations of \MACEft{}, DeePMD, MACE-MP-0 and the parent model reached the final force threshold.

To see where the shift with respect to calorimetry comes from, $\alpha$-quartz (primitive cell, $\Gamma$-centred $6\times6\times6$ mesh), cristobalite ($4\times4\times4$), coesite ($2\times2\times2$), CHA and AFI ($\Gamma$ point) were relaxed with r$^2$SCAN alone (production settings with rVV10 removed), starting from the r$^2$SCAN+rVV10 structures, until the forces were below 0.005~eV/\AA{} (quartz and cristobalite: energy change below $10^{-5}$~eV).

Energies are compared as excess energies with respect to $\alpha$-quartz relaxed with the same method at the same pressure, $\Delta E = E/N - E_\mathrm{qz}/N_\mathrm{qz}$, and, at $P\neq0$, as excess enthalpies $\Delta H = \Delta E + P\,(V/N - V_\mathrm{qz}/N_\mathrm{qz})$, which control the relative stability at a fixed pressure. The error of a potential is $\Delta E_\mathrm{model}-\Delta E_\mathrm{DFT}$ (or the same for $\Delta H$), with no other offset. The confidence intervals of the mean absolute errors come from a bootstrap over topologies, because the five pressures of one topology are not independent.

For the two smallest members of the RHO family we computed additional data with the production settings of the training set (700~eV): single points of RHO at the five pressures of the training set (centric at $-0.4$ to 0~GPa, collapsed at 1.0 and 1.5~GPa) and on the acentric branch at 0.2 to 1.1~GPa (new), and variable-cell relaxations of PWN (the framework of PST-29; 720 atoms, a topology absent from the training set) at 0 to 1.9~GPa, starting from the centric and from a symmetry-broken structure. All their 507 ionic steps are used as test configurations.

At 700~eV the DFT energies are close to convergence with respect to the plane-wave basis, but the analytic stresses are not. For $\alpha$-quartz and CHA strained by $\pm0.5\%$ in volume at fixed fractional coordinates, the pressure obtained from the slope of the energy (central differences) exceeds the analytic pressure by 0.43 and 0.24~GPa at 700~eV, and by 0.05 and 0.03~GPa at 900~eV (PREC = High, ENAUG = 1800~eV); for quartz it is 0.06~GPa at 1200~eV. Taking 1200~eV as converged, at 700~eV the analytic pressure of quartz is 0.31~GPa too low and the pressure from the energies 0.06~GPa too high (for CHA, with respect to 900~eV, 0.19 and 0.02~GPa), so the error lies mostly in the analytic stress, as for a Pulay stress. It is isotropic, the same with and without rVV10 (0.430 and 0.432~GPa for quartz at 700~eV), independent of the augmentation grid (PREC = High with ENAUG = 1400~eV gives the same energies and stresses as PREC = Accurate), and proportional to the atomic density: the difference between the two pressures at 700~eV is 0.016~GPa per T/1000~\AA$^3$ for quartz (framework density 27.2) and CHA (15.3), and 0.015 for the centric and collapsed branches of RHO (0.22 and 0.29~GPa at 14.7 and 19.5; slope of the energy along the relaxed structures). With PREC = Accurate the Pulay stress is not monotonic in the cutoff: at 500~eV, the cutoff of the benchmark, the analytic pressure of quartz is only 0.06~GPa below its value at 1200~eV, so the benchmark relaxations are nearly unaffected. A structure relaxed at 700~eV at a nominal pressure $P$ is therefore the structure at a converged pressure higher by about 0.013~GPa per T/1000~\AA$^3$ (0.2~GPa for centric RHO, 0.3~GPa for quartz), and its volume is slightly too small (0.8\% for quartz). The enthalpy $E+PV$ evaluated at the nominal pressure differs from the converged one only to second order in this volume error, so enthalpy differences and enthalpy crossings are not affected; mechanical limits and volumes are. \MACEft{}, whose stress is the derivative of its energy, follows the pressure given by the energies, within 0.1~GPa of the converged one: its pressure is $0.25\pm0.02$~GPa above the analytic DFT pressure on the 507 RHO and PWN configurations and 0.23~GPa above on the 1033 test frames never used in training (0.25~GPa for framework densities of 15--25 T/1000~\AA$^3$, 0.08~GPa for the dense polymorphs),
which accounts for most of the stress error of Table~\ref{tab:met:errors}. For the dense polymorphs, however, the difference is only 0.08~GPa, whereas the offset between the energy-derived and analytic pressures of the reference at their density is about 0.4~GPa (0.43~GPa measured for quartz).
Unless stated otherwise
DFT pressures in this work are the nominal ones.

\subsection{Molecular dynamics and structural analysis}
Molecular dynamics calculations were performed through the Atomic Simulation Environment (ASE)\cite{Larsen2017ASE} using \MACEft{}, \MPzero{}, and \texttt{DeePMD-kit}\cite{Zhang2018DeePMD}. Unless a benchmark-specific protocol is stated otherwise, constant-pressure finite-temperature simulations used the fully anisotropic Martyna--Tobias--Klein NPT barostat\cite{Martyna1994MTK}, a 1.0 fs time step, thermostat damping time $\tau_T=100$ fs, and barostat damping time $\tau_P=1000$ fs. Benchmark-specific equilibration/production lengths, isotropic constraints, phonon calculations, and porosity analyses are documented in Supplementary Notes~\ref{sec:si_vdos}--\ref{sec:si_protocols}.

For long-time numerical-stability tests, the conventional FAU cell ($1\times1\times1$, 576 atoms) was equilibrated for 100 ps in NPT and thermalised for 400 ps in NVT at 300 K before a 10 ns NVE trajectory ($10^7$ steps at 1 fs). The total energy drifted by $(3.0\pm0.2)\times10^{-7}\,k_BT$ per atom per ns with \MACEft{}, $(2.9\pm2.2)\times10^{-8}\,k_BT$ with \MPzero{} and $(-1.04\pm0.02)\times10^{-5}\,k_BT$ with \texttt{DeePMD}. On this cell \MACEft{} and \MPzero{} run at 1.5~ns/day and \texttt{DeePMD} at 8.7~ns/day; these simulations were run on a single NVIDIA RTX 5090 GPU.

\subsection{Pressure-induced transitions}

For \textbf{RHO} (144 atoms) and \textbf{PWN} (720 atoms), each potential was used to relax atoms and cell (FrechetCellFilter of ASE, scalar pressure) along three sequential branches, each pressure starting from the structure relaxed at the previous one: compression of the centric form from the DFT structure (\textbf{RHO}: single point at $-0.4$~GPa; \textbf{PWN}: relaxation at 0~GPa) and decompression of the collapsed form from the DFT structure at 2.0~GPa (\textbf{RHO}) or 1.9~GPa (\textbf{PWN}), both with a random displacement of 0.01~\AA{} (fixed seed) before each relaxation, so that the structure can leave a form that has become unstable; and compression of the centric form with its $Im\bar{3}m$ symmetry imposed (FixSymmetry of ASE, after symmetrising the starting structure), which gives the enthalpy of the centric form beyond its mechanical limit. The pressures run from $-0.4$ to 2.0~GPa every 0.05~GPa (\textbf{RHO}) and from 0 to 2.0~GPa every 0.1~GPa (\textbf{PWN}). Each relaxation used BFGS until the maximum force was below 0.005~eV/\AA{} and then RFO (maximum step 0.04~\AA{}) until it was below 0.001~eV/\AA{}; all of them converged. For each primitive eight-membered ring, the elliptic distortion is the larger of $|d_{04}-d_{26}|/2$ and $|d_{15}-d_{37}|/2$, where $d_{ij}$ is the distance between its oxygen atoms $i$ and $j$; $\Delta$ is its mean over the rings of the cell, and the centric form has $\Delta<0.5$~\AA{}.

AFI was examined under hydrostatic compression up to 5 GPa with both symmetry-constrained and unconstrained cell relaxations, together with finite-temperature dynamics at 300 K; the detailed protocols and equation-of-state fits are provided in Supplementary Note~\ref{sec:note_s16_afi}. JU-87 was studied using a $1\times1\times2$ supercell (204 atoms) at five pressures from $-0.40$ to $+1.50$ GPa. Crystallographic symmetry was evaluated at $\mathrm{symprec}=0.01$ \AA, and local 3MR geometry was monitored throughout the pressure series.

\subsection*{Author contributions}
\textbf{Conceptualization:} S.R.G.B., S.H.
\textbf{Methodology:} S.R.G.B., A.R.R.-S., A.R.B.
\textbf{Software:} A.R.B., S.R.G.B.
\textbf{Validation:} A.R.B., S.R.G.B.
\textbf{Formal analysis:} A.R.B., S.R.G.B.
\textbf{Investigation:} A.R.B., S.R.G.B., F.R.C.
\textbf{Resources:} S.R.G.B., S.H., A.R.R.-S.
\textbf{Data curation:} A.R.B., S.R.G.B., F.R.C.
\textbf{Writing -- original draft:} A.R.B.
\textbf{Writing -- review \& editing:} A.R.B., F.R.C., A.R.R.-S., S.H., S.R.G.B.
\textbf{Visualization:} A.R.B., S.R.G.B.
\textbf{Supervision:} S.H., A.R.R.-S., S.R.G.B.
\textbf{Project administration:} S.H., S.R.G.B.
\textbf{Funding acquisition:} S.H., A.R.R.-S., S.R.G.B.

\subsection*{Data availability}
The r$^2$SCAN+rVV10 fine-tuning dataset (26,507 configurations), comparator foundation models, raw MLFF trajectories and thermodynamic logs, and DFT benchmark outputs (excluding proprietary VASP \texttt{POTCAR} files) are deposited in Zenodo (\url{https://doi.org/10.5281/zenodo.25330389}). Canonical input structures and pre-processed benchmark tables are also available on GitHub (\url{https://github.com/RivasAntonio/MACE-SiO2}).

\subsection*{Code availability}
The fine-tuned \MACEft{} potential (\texttt{zeolite.model}), training scripts, ASE/LAMMPS simulation protocols, and analysis/plotting scripts used to reproduce all figures and tables are available on GitHub (\url{https://github.com/RivasAntonio/MACE-SiO2}) and archived in Zenodo (\url{https://doi.org/10.5281/zenodo.25330389}).

\subsection*{Competing interests}
The authors declare no competing interests.
\subsection*{Supporting Information}
The Supporting Information contains computational and simulation protocols, training-set composition and benchmark details, structural, vibrational, and thermal-response analyses, pressure-induced transition and equation-of-state analyses, transferability, shear and porosity benchmarks, and supplementary figures and tables.

\subsection*{Acknowledgements}
S.R.G.B.~acknowledges grant \texttt{RYC2022-036070-I} funded by \texttt{MICIU/AEI/10.13039/501100011033} and by ESF+.
A.R.B.~acknowledges FPI grant \texttt{PREP2022-000273} funded by Ministerio de Ciencia, Innovación y Universidades.
A.R.B., S.H. and S.R.G.B. acknowledge project PID2022-140061OB-I00 (DeepMatSolar) funded by MICIU/AEI/10.13039/501100011033 and by ERDF/E.
A.R.R.-S. and S.R.G.B. acknowledge project VALZEO funded by the European Commission HORIZON.1.2 Marie Skłodowska-Curie Actions (grant agreement 101086354).
The authors thank the Centro Informático Científico de Andalucía (CICA) and the Centro de Cálculo Científico of Universidad Pablo de Olavide (C3UPO) for computing resources and technical support. This research utilised Queen Mary's Apocrita HPC facility, supported by QMUL Research-IT (\url{http://doi.org/10.5281/zenodo.438045}).

\bibliographystyle{achemso}
\bibliography{biblio_MACE_SiO2}

\clearpage
\makeatletter
\def\@seccntformat#1{\@ifundefined{#1@cntformat}{\csname the#1\endcsname\quad}{\csname #1@cntformat\endcsname}}
\def\subsection@cntformat{Supplementary Note \thesubsection: }
\makeatother
\nociteS{achemso-control}
\renewcommand\thefigure{S\arabic{figure}}
\renewcommand\thesubsection{S\arabic{subsection}}
\renewcommand\thesubsubsection{S\arabic{subsection}.\arabic{subsubsection}}
\renewcommand\thetable{S\arabic{table}}
\renewcommand\theequation{S\arabic{equation}}
\renewcommand\theHequation{Seq.\arabic{equation}}
\renewcommand\theHfigure{Sfig.\arabic{figure}}
\renewcommand\theHtable{Stab.\arabic{table}}
\renewcommand\theHsubsection{Ssub.\arabic{subsection}}
\setcounter{figure}{0}
\setcounter{table}{0}
\setcounter{subsection}{0}
\setcounter{subsubsection}{0}
\setcounter{equation}{0}
\begin{center}
{\Large\textbf{Supplementary Information for}}\\[0.6ex]
{\large\textbf{Efficient learning for accurate modeling of large-pore zeolites and the response to temperature and pressure}}\\[1.4ex]
{\normalsize \, Antonio Rivas-Blanco$^{1,2}$\,\orcidD{}, F\'atima Ru\'iz-Ceballos$^{2}$\,\orcidE{}, A. Rabdel Ru\'iz-Salvador$^{1,2}$\,\orcidB{}, Said Hamad$^{1,2,*}$\,\orcidC{}, Salvador R.G. Balestra$^{3,*}$\,\orcidA{}} \\[0.6ex]
{\footnotesize $^{1}$Centro de Nanociencia y Tecnolog\'ias Sostenibles (CNATS), Universidad Pablo de Olavide (ROR 02z749649), Avenida Rectora Rosario Valpuesta 1, 41089 Dos Hermanas (Sevilla), Spain}\\
{\footnotesize $^{2}$Departamento de Sistemas F\'isicos, Qu\'imicos y Naturales, Universidad Pablo de Olavide (ROR 02z749649), Avenida Rectora Rosario Valpuesta 1, 41089 Dos Hermanas (Sevilla), Spain}\\
{\footnotesize $^{3}$Departamento de F\'isica At\'omica, Molecular y Nuclear, \'Area de F\'isica Te\'orica, Universidad de Sevilla (ROR 03yxnpp24), Sevilla ES-41012, Spain}\\[0.4ex]
{\footnotesize $^{*}$E-Mail: (SRGB) \texttt{srodriguez9@us.es}, (SH) \texttt{said@upo.es}}
\end{center}
\vspace{1.2em}

\subsection*{Structure of the Supporting Information}
\begin{figure}[!htbp]
    \centering
    \includegraphics[width=\textwidth]{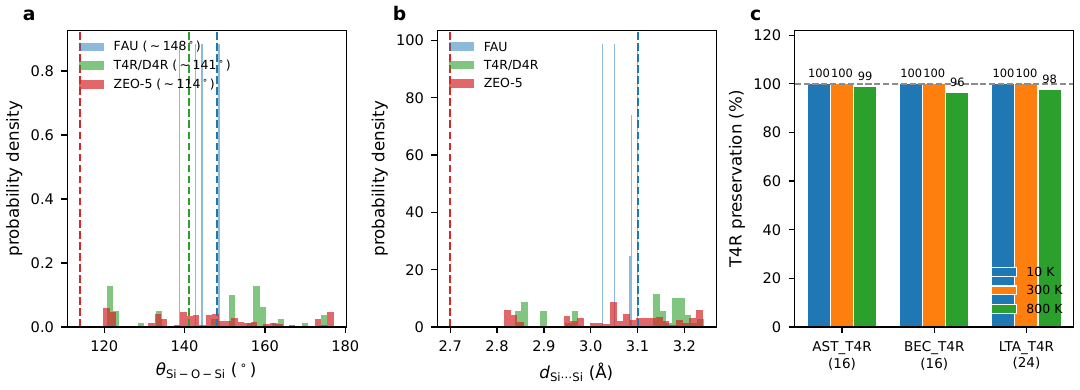}
    \caption{Four-membered rings (4MR): (a) \SiOSi{} angle and (b) trans-annular $\mathrm{Si}\cdots\mathrm{Si}$ distance distributions in \textbf{FAU}, in the prismatic T4R/D4R cages of \textbf{AST}, \textbf{BEC} and \textbf{LTA}, and in \textbf{HZF} (ZEO-5); (c) fraction of the T4R units preserved along $NPT$ trajectories at 10, 300 and 800~K.}
    \label{fig:strain_scale_4mr}
\end{figure}

\begin{figure}[!htbp]
    \centering
    \includegraphics[width=\textwidth]{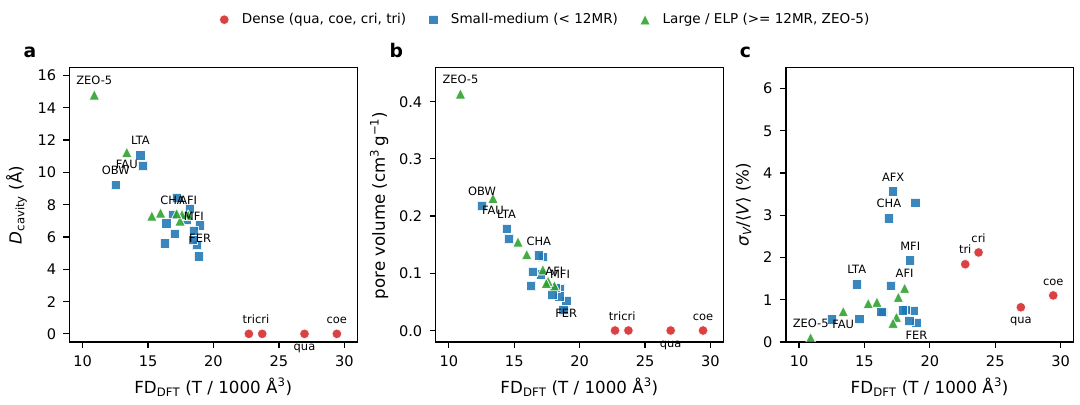}
    \caption{Framework density of the 31 structures of the training set against (a) the largest cavity diameter $D_{\mathrm{cavity}}$, (b) the accessible pore volume and (c) the relative dispersion of the cell volume $\sigma_V/\langle V \rangle$.}
    \label{fig:geometric_classification}
\end{figure}

This Supporting Information contains detailed analyses, harmonic and anharmonic baseline characterization, equations of state, and computational protocols supporting the findings of the main text:
\begin{itemize}
    \item \textbf{Supplementary Note~\ref{sec:si_hinge}}: Local tetrahedral rigidity and Si--O--Si hinge distributions across \textbf{AST}, \textbf{BEC}, and \textbf{LTA} frameworks (Figures~\ref{fig:s_t06_distributions} and~\ref{fig:strain_scale_4mr}).
    \item \textbf{Supplementary Note~\ref{sec:si_vdos}}: Harmonic response: vibrational density of states and ring-mode shifts in \textbf{LTA} zeolite (Figure~\ref{fig:s_t03_phonons} and Table~\ref{tab:s_t03_peaks}).
    \item \textbf{Supplementary Note~\ref{sec:si_bulk}}: Harmonic response: bulk modulus and equation-of-state fits for \textbf{FAU} (Figure~\ref{fig:s_t04_fau} and Table~\ref{tab:s_t04_fau}).
    \item \textbf{Supplementary Note~\ref{sec:si_nte}}: Anharmonic collective response: negative thermal expansion in \textbf{CHA}, \textbf{LTA}, and \textbf{FAU} zeolites (Figures~\ref{fig:s_t01_cha}--\ref{fig:s_t01_fau_950k} and Table~\ref{tab:s_t01_unified}).
    \item \textbf{Supplementary Note~\ref{sec:si_protocols}}: Simulation protocols of each test.
    \item \textbf{Supplementary Note~\ref{sec:si_compendium}}: Compendium dataset curation, consistency checks, and bond and angle benchmarks (Figures~\ref{fig:s_t10_sio_bond} and~\ref{fig:s_t10_osio_angle}).
    \item \textbf{Supplementary Note~\ref{sec:note_s7_splits}}: Training-set composition and three-membered-ring coverage (Table~\ref{tab:s_dataset_splits} and Figure~\ref{fig:geometric_classification}).
    \item \textbf{Supplementary Note~\ref{sec:note_s8_quartz_inversion}}: Unphysical quartz stability inversion in the universal PBE potential \MPzero{} (Table~\ref{tab:s_mace_m0_quartz_inversion} and Figure~\ref{fig:s_all_silica_quartz}).
    \item \textbf{Supplementary Note~\ref{sec:note_s9_unseen}}: Transferability to large- and extra-large-pore zeolite frameworks outside the training set (Table~\ref{tab:s_unseen_large_pore_benchmark}) and error against ring size (Figures~\ref{fig:energy_error_ring_size_boxplots} and~\ref{fig:s_energy_error_ring_by_pressure}).
    \item \textbf{Supplementary Note~\ref{sec:note_s10_sod_zeo5}}: Sodalite-referenced relative energy landscape and \textbf{HZF} minimization benchmark (lower row of Figure~\ref{fig:s_all_silica_quartz}).
    \item \textbf{Supplementary Note~\ref{sec:note_s12_multi_pressure}}: Energy versus framework density across tensile and compressive pressures (Figure~\ref{fig:s_all_silica_multi_pressure} and Table~\ref{tab:s_multi_pressure_fd}).
    \item \textbf{Supplementary Note~\ref{sec:note_s13_prove_min}}: Symmetry retention and shear softening under internal-coordinate relaxation, and quality of the 329 constant-cell DFT minimizations (Figure~\ref{fig:s_prove_stiffness_scaling} and Table~\ref{tab:s_prove_sp_vs_min_summary}).
    \item \textbf{Supplementary Note~\ref{sec:note_s16_afi}}: High-pressure equation of state and symmetry breaking in \textbf{AFI} (Figure~\ref{fig:s_afi_6panel} and Table~\ref{tab:s_afi_eos_summary}).
    \item \textbf{Supplementary Note~\ref{sec:si_extended_benchmark}}: Extended benchmark tables.
    \item \textbf{Supplementary Note~\ref{sec:si_calorimetry}}: Reference level: r$^2$SCAN+rVV10 against calorimetry, with and without rVV10 (Figure~\ref{fig:s_calorimetry}).
    \item \textbf{Supplementary Note~\ref{sec:esi:mace}}: Fine-tuning settings of \MACEft{}.
\end{itemize}

\FloatBarrier
\subsection{Local tetrahedral rigidity and Si--O--Si hinge distributions}
\label{sec:si_hinge}

Before comparing macroscopic thermodynamic observables, we examine which internal coordinate carries the flexibility of a silica framework. The intramolecular tetrahedral O-Si-O angle serves as a metric of local distortion. Across all frameworks and thermodynamic states, the mean O-Si-O angle remains remarkably stable and centered near the ideal tetrahedral angle of $109.47^\circ$ (varying by less than $0.1^\circ$ up to 800 K). However, the standard deviation of the O-Si-O distribution expands systematically from $\sim 2.5^\circ$--$3.0^\circ$ at 0 K to $\sim 6.2^\circ$--$6.3^\circ$ at 800 K. These distributions show that thermal fluctuations broaden bending vibrations while the individual $\text{SiO}_4$ units retain their tetrahedral geometry. This is consistent with framework flexibility being accommodated largely through the softer inter-tetrahedral Si-O-Si degrees of freedom.

\begin{figure}[!htbp]
    \centering
    \begin{subfigure}[b]{\textwidth}
        \centering
        \includegraphics[width=0.48\textwidth]{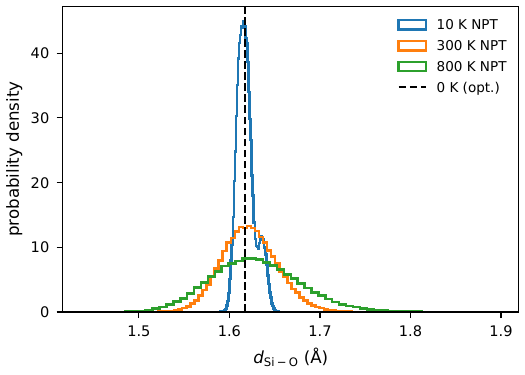}
        \hfill
        \includegraphics[width=0.48\textwidth]{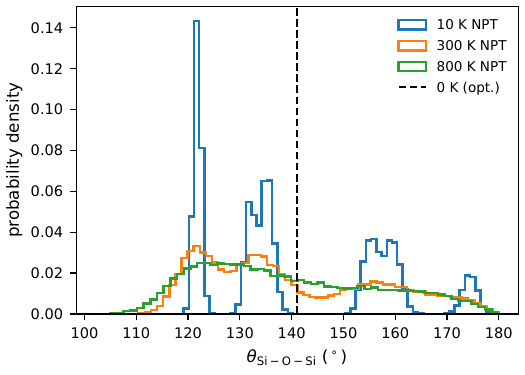}
        \caption{\textbf{AST} topology}
        \label{fig:s_ast_dist}
    \end{subfigure}
    \vskip\baselineskip
    \begin{subfigure}[b]{\textwidth}
        \centering
        \includegraphics[width=0.48\textwidth]{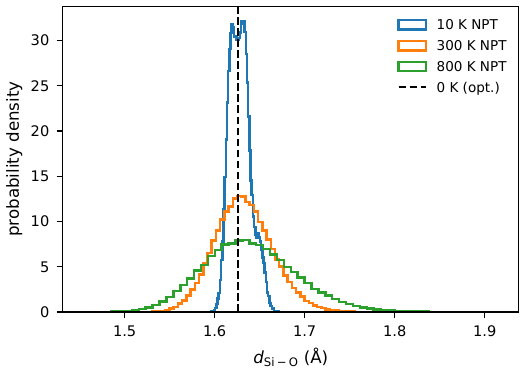}
        \hfill
        \includegraphics[width=0.48\textwidth]{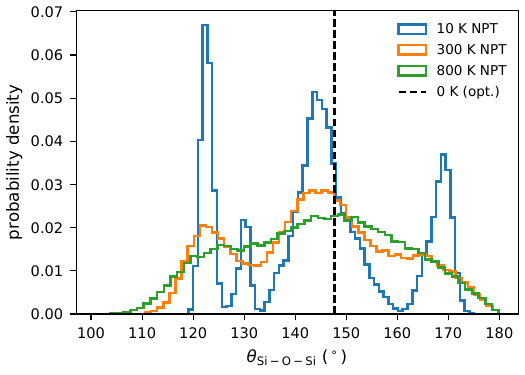}
        \caption{\textbf{BEC} topology}
        \label{fig:s_bec_dist}
    \end{subfigure}
    \vskip\baselineskip
    \begin{subfigure}[b]{\textwidth}
        \centering
        \includegraphics[width=0.48\textwidth]{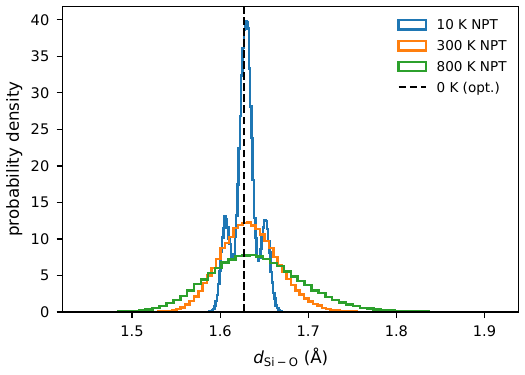}
        \hfill
        \includegraphics[width=0.48\textwidth]{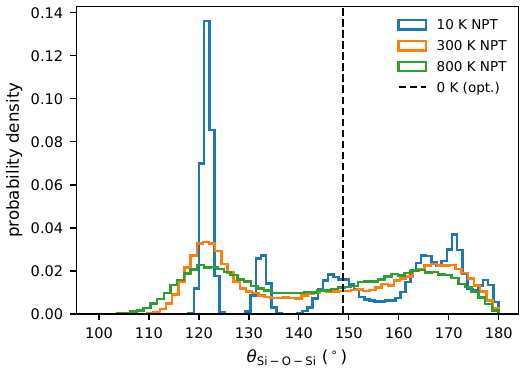}
        \caption{\textbf{LTA} topology}
        \label{fig:s_lta_dist}
    \end{subfigure}
    \caption{Si--O bond length and \SiOSi{} angle distributions of \textbf{AST}, \textbf{BEC} and \textbf{LTA} with \MACEft{}: optimised structure (opt) and $NPT$ MD at 10, 300 and 800~K.}
    \label{fig:s_t06_distributions}
\end{figure}

Furthermore, the standard deviations of the bond-length and angle distributions increase smoothly with temperature (Figure~\ref{fig:s_t06_distributions}), while the cell-volume trajectories remain bounded over the sampled intervals. These simulations therefore provide a finite-temperature stability check for the model over the conditions examined here.

\paragraph{Thermal preservation of D4R/T4R units.}
The same trajectories were analysed with graph-based ring counting to track D4R and T4R building units. At 10 and 300 K all counted units are preserved in the three model structures. At 800 K the mean preservation fractions are 98.8\% for AST\_T4R, 96.3\% for BEC\_T4R, and 97.5\% for LTA\_T4R.

\begin{table}[!htbp]
    \centering
    \small
    \caption{Preservation of the T4R units of \textbf{AST}, \textbf{BEC} and \textbf{LTA} during sequential heating with \MACEft{}.}
    \label{tab:s_sbu_thermal_preservation}
    \begin{tabular}{lcccccc}
        \toprule
        \textbf{Topology} & \textbf{T (K)} & \textbf{Cell Volume (\AA$^3$)} & \textbf{D4R Count} & \textbf{D4R Pres. (\%)} & \textbf{T4R Count} & \textbf{T4R Pres. (\%)} \\
        \midrule
        AST\_T4R & 0 (opt) & 3530.12 & 32 & 100.0 & 16 & 100.0 \\
        & 10 & $3542.80 \pm 12.4$ & $32.0 \pm 0.0$ & 100.0 & $16.0 \pm 0.0$ & 100.0 \\
        & 300 & $3585.15 \pm 24.1$ & $32.0 \pm 0.0$ & 100.0 & $16.0 \pm 0.0$ & 100.0 \\
        & 800 & $3648.90 \pm 38.6$ & $31.6 \pm 0.7$ & 98.8 & $15.8 \pm 0.4$ & 98.8 \\
        BEC\_T4R & 0 (opt) & 3521.84 & 32 & 100.0 & 16 & 100.0 \\
        & 10 & $3535.40 \pm 11.8$ & $32.0 \pm 0.0$ & 100.0 & $16.0 \pm 0.0$ & 100.0 \\
        & 300 & $3578.60 \pm 22.9$ & $32.0 \pm 0.0$ & 100.0 & $16.0 \pm 0.0$ & 100.0 \\
        & 800 & $3641.10 \pm 36.2$ & $30.8 \pm 1.1$ & 96.3 & $15.4 \pm 0.6$ & 96.3 \\
        LTA\_T4R & 0 (opt) & 5288.45 & 48 & 100.0 & 24 & 100.0 \\
        & 10 & $5310.20 \pm 16.5$ & $48.0 \pm 0.0$ & 100.0 & $24.0 \pm 0.0$ & 100.0 \\
        & 300 & $5372.40 \pm 31.0$ & $48.0 \pm 0.0$ & 100.0 & $24.0 \pm 0.0$ & 100.0 \\
        & 800 & $5465.80 \pm 49.3$ & $46.8 \pm 1.4$ & 97.5 & $23.4 \pm 0.7$ & 97.5 \\
        \bottomrule
    \end{tabular}
\end{table}

\begin{table}[!htbp]
    \centering
    \caption{Mean and standard deviation of the Si--O bond lengths and \SiOSi{} angles of \textbf{AST}, \textbf{BEC} and \textbf{LTA} during sequential heating with \MACEft{}.}
    \label{tab:s_t06_geometry}
    \small
    \begin{tabular}{lcccccc}
        \toprule
        & \multicolumn{2}{c}{\textbf{AST}} & \multicolumn{2}{c}{\textbf{BEC}} & \multicolumn{2}{c}{\textbf{LTA}} \\
        \cmidrule(lr){2-3} \cmidrule(lr){4-5} \cmidrule(lr){6-7}
        $T$ (K) & Si--O (\AA) & Si--O--Si ($^\circ$) & Si--O (\AA) & Si--O--Si ($^\circ$) & Si--O (\AA) & Si--O--Si ($^\circ$) \\
        \midrule
        0 & $1.618 \pm 0.011$ & $141 \pm 17$ & $1.613 \pm 0.012$ & $148 \pm 15$ & $1.614 \pm 0.015$ & $149 \pm 21$ \\
        10 & $1.62 \pm 0.01$ & $140 \pm 17$ & $1.616 \pm 0.011$ & $145 \pm 16$ & $1.616 \pm 0.014$ & $147 \pm 21$ \\
        300 & $1.63 \pm 0.04$ & $140 \pm 17$ & $1.62 \pm 0.04$ & $145 \pm 16$ & $1.62 \pm 0.04$ & $146 \pm 21$ \\
        800 & $1.63 \pm 0.05$ & $139 \pm 17$ & $1.63 \pm 0.05$ & $145 \pm 17$ & $1.63 \pm 0.05$ & $144 \pm 20$ \\
        \bottomrule
    \end{tabular}
\end{table}

\FloatBarrier
\subsection{Harmonic response: vibrational density of states in \textbf{LTA} zeolite}
\label{sec:si_vdos}

Vibrational frequencies provide a direct harmonic probe of the potential-energy surface curvature around equilibrium. We compute the harmonic phonon density of states (DOS) and element-projected partial DOS (PDOS) of pure-silica \textbf{LTA} and compare the collective ring-mode region ($200\text{--}600\ \text{cm}^{-1}$) with the experimental Raman bands of calcined all-silica \textbf{LTA} at 333, 403, 432 and $506\ \text{cm}^{-1}$\citeS{wang2019critical}. Because total phonon DOS and experimental IR/Raman spectra carry different mode weights and selection rules, the comparison serves as a qualitative check of ring-mode stiffness rather than a one-to-one spectroscopic assignment.

\paragraph{Methodology and symmetry analysis.}
Starting from a 576-atom $2 \times 2 \times 2$ supercell of pure-silica \textbf{LTA} (192~Si and 384~O atoms), each model (\MACEft{}, \texttt{DeePMD}, and \MPzero{}) was relaxed without symmetry constraints using the ASE \texttt{BFGS} optimizer coupled to \texttt{FrechetCellFilter} until $f_{\max} \le 10^{-6}\ \text{eV\,\AA}^{-1}$ (\texttt{float64} precision for the MACE models). Harmonic second-order force constants were then obtained via finite displacements ($\Delta r = 0.001\ \text{\AA}$) in \texttt{Phonopy} on the relaxed 576-atom cell with automatic primitive-cell identification (\texttt{primitive\_matrix="auto"}, default tolerance $\text{symprec} = 10^{-5}\ \text{\AA}$). Dynamical matrices were evaluated on an unreduced $4 \times 4 \times 4$ $\mathbf{q}$-point mesh. Total DOS and element-projected Si and O PDOS curves were computed on the same mesh with Gaussian smearing ($\sigma = 0.1\ \text{THz} \approx 3.3\ \text{cm}^{-1}$, $0.01\ \text{THz}$ frequency pitch) and normalized per primitive-cell atom ($\int g(\nu)\,\mathrm{d}\nu = 3\ \text{states\,atom}^{-1}$), ensuring exact consistency between the ring-mode zoom, the full vibrational spectrum, and the tabulated band maxima.

Unconstrained relaxation separates the effects of dispersion from those of the underlying exchange--correlation functional. Both dispersion-corrected potentials---\MACEft{} (\rscan{}+rVV10; $a/2 = 11.863\ \text{\AA}$, $\langle d_{\mathrm{Si-O}}\rangle = 1.611\ \text{\AA}$) and \texttt{DeePMD} (PBE-D3(BJ); $a/2 = 11.942\ \text{\AA}$, $\langle d_{\mathrm{Si-O}}\rangle = 1.624\ \text{\AA}$)---converge to the same tilted body-centered orthorhombic distortion ($Ibam$, space group No.~72, preserved across $\text{symprec} = 10^{-5}\text{--}10^{-1}\ \text{\AA}$), yielding a 288-atom primitive cell and requiring 220 symmetry-inequivalent displacements. Whether r$^2$SCAN+rVV10 itself favours this tilt is not tested here: the DFT relaxations of the training set use the 72-atom pseudo-cubic cell of \textbf{LTA}, which cannot accommodate it, and stay $Pm\bar{3}m$ (symprec $\geq 10^{-3}$~\AA; $a = 11.871$~\AA{} at 0~GPa, against $a/2 = 11.863$~\AA{} with \MACEft{}). In contrast, bare-PBE \MPzero{} (without dispersion) over-expands the framework ($a/2 = 12.015\ \text{\AA}$, $\langle d_{\mathrm{Si-O}}\rangle = 1.625\ \text{\AA}$) into an effectively cubic geometry ($Pm\bar{3}m$, No.~221, for $\text{symprec} \ge 10^{-4}\ \text{\AA}$), suppressing the low-temperature cooperative tetrahedral tilting. Sub-$10^{-4}\ \text{\AA}$ numerical residuals ($10^{-5} < \Delta r < 10^{-4}\ \text{\AA}$) break the translational centering at \texttt{Phonopy}'s default tolerance ($\text{symprec} = 10^{-5}\ \text{\AA}$), reducing the detected symmetry to primitive orthorhombic $P222$ (No.~16); \texttt{Phonopy} therefore retains the full 576-atom primitive cell (864 displacements) for \MPzero{}, doubling its unnormalized DOS amplitude relative to \MACEft{} and \texttt{DeePMD}. Normalizing all spectra per primitive-cell atom removes this cell-size factor and places all three models on a common physical scale.

\begin{figure}[!htbp]
    \centering
    \includegraphics[width=\textwidth]{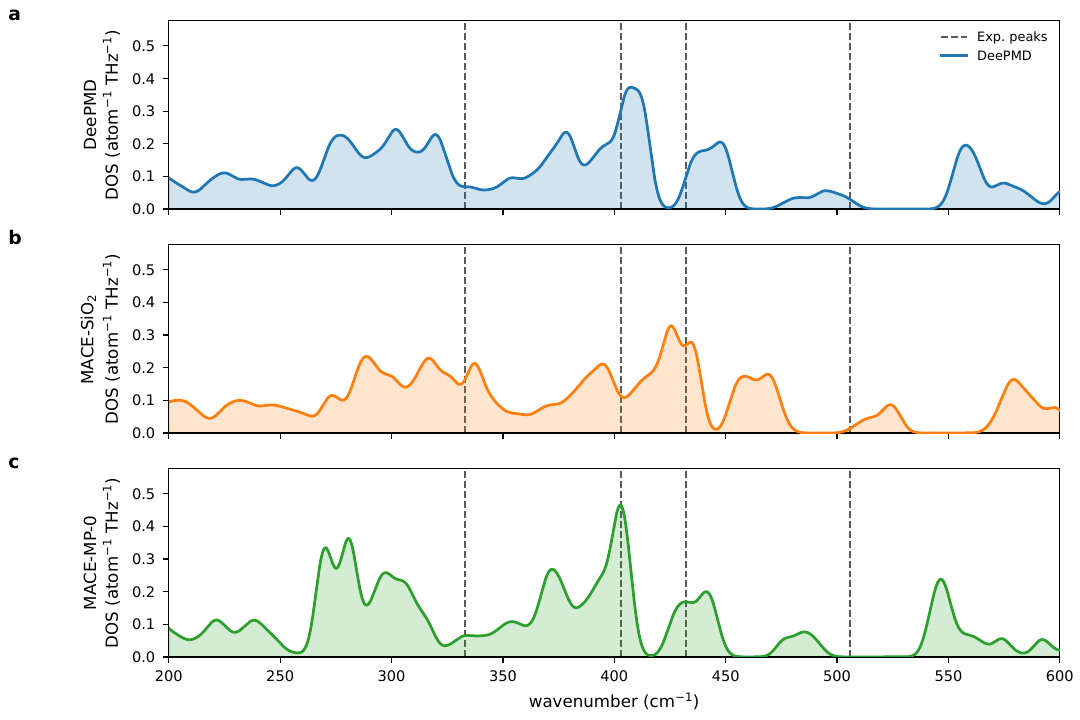}
    \caption{Phonon density of states per atom of \textbf{LTA} in the ring-mode region ($200\text{--}600\ \text{cm}^{-1}$; Gaussian smearing $\sigma = 0.1\ \text{THz} \approx 3.3\ \text{cm}^{-1}$) with \texttt{DeePMD} (a), \MACEft{} (b) and \MPzero{} (c). Vertical dashed lines: Raman bands of calcined all-silica \textbf{LTA} at 333, 403, 432 and $506\ \text{cm}^{-1}$\citeS{wang2019critical}.}
    \label{fig:s_t03_phonons}
\end{figure}

\begin{figure}[!htbp]
    \centering
    \includegraphics[width=\textwidth]{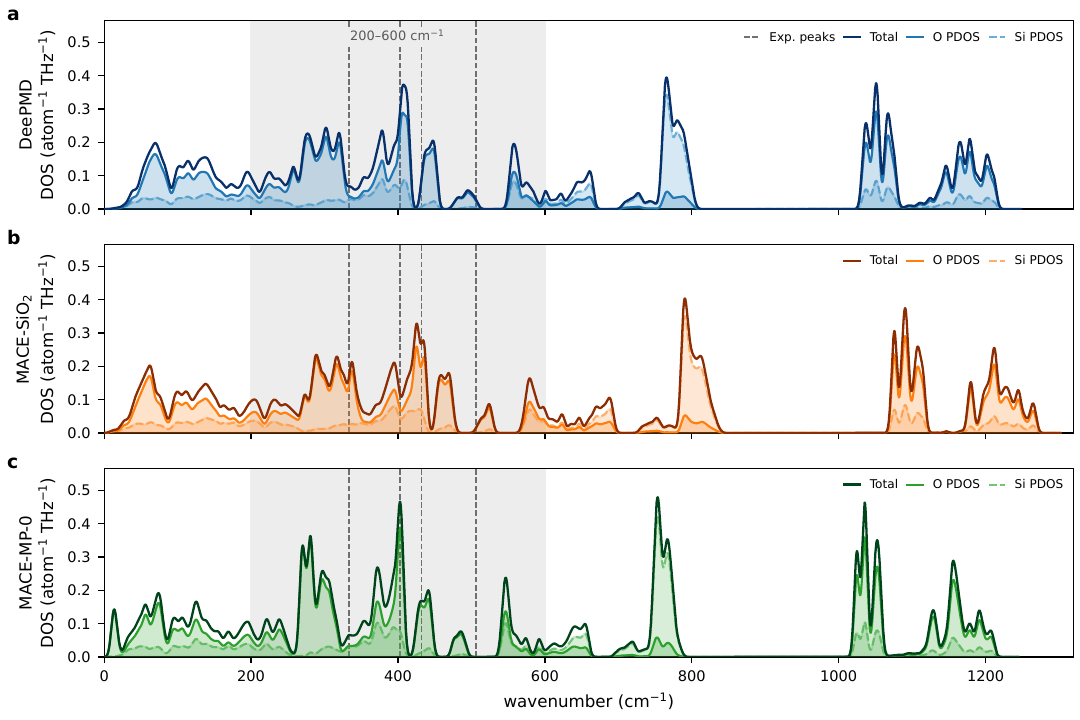}
    \caption{As Figure~\ref{fig:s_t03_phonons}, over the full spectrum ($0\text{--}1320\ \text{cm}^{-1}$) and with the O and Si projections; the shaded region is the window of Figure~\ref{fig:s_t03_phonons}.}
    \label{fig:s_t03_pdos_full}
\end{figure}

As compiled in Table~\ref{tab:s_t03_peaks} and shown in Figures~\ref{fig:s_t03_phonons} and~\ref{fig:s_t03_pdos_full}, the shared PBE base functional in \texttt{DeePMD} and \MPzero{} yields longer Si--O bonds and systematically softer stretching and ring-mode frequencies across the full $0\text{--}1320\ \text{cm}^{-1}$ spectrum than \rscan{}+rVV10-trained \MACEft{}, following the uniform stiffness ordering \MACEft{} $>$ \texttt{DeePMD} $>$ \MPzero{} across every vibrational region. In the ring-mode window ($200\text{--}600\ \text{cm}^{-1}$), \MACEft{} places principal maxima at $316.7$/$337.4$ and $425.4\ \text{cm}^{-1}$ (with sub-bands near $394.7$ and $523.8\ \text{cm}^{-1}$), \texttt{DeePMD} shifts the low-frequency ring band down to $301.8\ \text{cm}^{-1}$, and bare-PBE \MPzero{} softens it further to $280.7\ \text{cm}^{-1}$, with a sharp cubic-$Pm\bar{3}m$ peak at $402.8\ \text{cm}^{-1}$. Against the Raman bands at 333, 403, 432 and $506\ \text{cm}^{-1}$\citeS{wang2019critical}, the \MACEft{} features at 337.4, 394.7, 425.4 and $523.8\ \text{cm}^{-1}$ differ by $+4$, $-8$, $-7$ and $+18\ \text{cm}^{-1}$, whereas the lowest ring band is $31\ \text{cm}^{-1}$ too low with \texttt{DeePMD} and $52\ \text{cm}^{-1}$ with \MPzero{}. The total DOS weights all modes equally, whereas the Raman intensity comes from specific symmetric modes, so this comparison checks the stiffness of the ring modes, not a band assignment. The element-projected PDOS (Figure~\ref{fig:s_t03_pdos_full}) confirms that all three models assign essentially identical atomic character across the $200\text{--}600\ \text{cm}^{-1}$ ring-bending window ($\approx 76\text{--}77\%$ O, $23\text{--}24\%$ Si), while cleanly separating the Si-dominated symmetric stretching band ($753\text{--}791\ \text{cm}^{-1}$) and the O-dominated antisymmetric Si--O stretching bands above $1000\ \text{cm}^{-1}$.

\begin{table}[!htbp]
    \centering
    \caption{Band maxima ($\text{cm}^{-1}$) of the phonon density of states of \textbf{LTA} (Figures~\ref{fig:s_t03_phonons} and~\ref{fig:s_t03_pdos_full}), relaxed symmetry and mean Si--O bond length.}
    \label{tab:s_t03_peaks}
    \small
    \begin{tabular}{lcccccc}
        \toprule
        Model & Symmetry & $\langle d_{\mathrm{Si-O}}\rangle$ (\AA) & Ring modes & Si stretch & \multicolumn{2}{c}{Si--O stretch} \\
        & ($\text{symprec}=10^{-4}\ \text{\AA}$) & & ($200\text{--}600$) & ($700\text{--}850$) & ($1000\text{--}1130$) & ($1130\text{--}1320$) \\
        \midrule
        \texttt{DeePMD} & $Ibam$ (72) & 1.624 & 301.8, 407.5, 557.6 & 765.4 & 1051.0 & 1178.4 \\
        \textbf{\MACEft{}} & $Ibam$ (72) & 1.611 & 316.7 / 337.4, 425.4, 579.2 & 790.7 & 1090.6 & 1211.6 \\
        \MPzero{} & $Pm\bar{3}m$ (221)\textsuperscript{a} & 1.625 & 280.7, 402.8, 546.5 & 753.3 & 1035.5 & 1156.0 \\
        \textbf{Exp.\ (Raman)}\citeS{wang2019critical} & --- & --- & \textbf{333, 403, 432, 506} & --- & --- & --- \\
        \bottomrule
    \end{tabular}
    \vspace{2pt}
    \par\footnotesize\textsuperscript{a}\,Reduced to $P222$ (No.~16) at \texttt{Phonopy}'s default $\text{symprec} = 10^{-5}\ \text{\AA}$ due to sub-$10^{-4}\ \text{\AA}$ numerical residuals.
\end{table}

\FloatBarrier
\subsection{Harmonic response: bulk modulus and equation of state of \textbf{FAU}}
\label{sec:si_bulk}

\begin{figure}[!htbp]
    \centering
    \includegraphics[width=\textwidth]{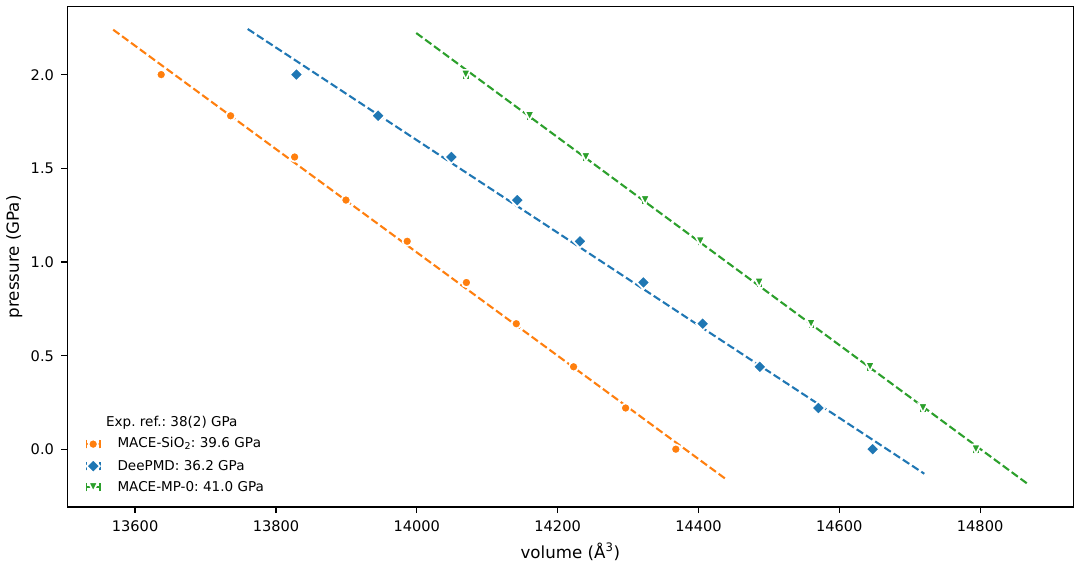}
    \caption{Pressure--volume response of \textbf{FAU} at 300~K with \texttt{DeePMD}, \MACEft{} and \MPzero{}, with linear fits. Points: mean volume over the last 241 of 301 frames; horizontal bars: standard error of the mean. The experimental modulus is a literature value\citeS{colligan2004synchrotron}; no experimental pressure--volume data are plotted. Fitted moduli in Table~\ref{tab:s_t04_fau}.}
    \label{fig:s_t04_fau}
    \label{fig:s_fau_comp}
\end{figure}

The mechanical stiffness of \textbf{FAU} under uniform hydrostatic compression is evaluated by fitting the pressure--volume data with a linear approximation and second- and third-order Birch--Murnaghan equations of state (BM2 and BM3; Figure~\ref{fig:s_t04_fau}).

The FAU equation-of-state parameters are summarized in Table~\ref{tab:s_t04_fau}. \MACEft{} gives $K_0=34.47$ GPa with BM2 and $37.74$ GPa with BM3; the latter is close to the reported experimental value of $38\pm2$ GPa\citeS{colligan2004synchrotron}. The three ML potentials give model-dependent values over a relatively narrow range, so this test is used as a complementary mechanical benchmark rather than as evidence that one model reproduces every aspect of the reference equation of state.

\begin{table}[!htbp]
    \centering
    \caption{Fits of the pressure--volume data of \textbf{FAU} (Figure~\ref{fig:s_t04_fau}): parameters, bulk moduli $K_0$ and regression metrics.}
    \label{tab:s_t04_fau}
    \small
    \begin{tabular}{lllccccc}
        \toprule
        Topology & Dataset & Fit Type & $V_0$ ($\text{\AA}^3$) & $K_0$ (GPa) & $K_0'$ & $R^2$ & RMSE (GPa) \\
        \midrule
        \textbf{FAU} & \texttt{DeePMD} & Linear & $14647.48 \pm 2.59$ & $36.20 \pm 0.73$ & N/A & 0.9968 & 0.0363 \\
        & & BM2 & $14691.36 \pm 19.20$ & $30.96 \pm 1.19$ & 4.0 & 0.9907 & 0.0615 \\
        & & BM3 & $14675.32 \pm 19.17$ & $34.31 \pm 3.33$ & $1.00 \pm 2.75$ & 0.9951 & 0.0448 \\
        \cmidrule{2-8}
        & \textbf{\MACEft{}} & Linear & $14367.84 \pm 2.56$ & $39.62 \pm 0.57$ & N/A & 0.9983 & 0.0261 \\
        & & BM2 & $14398.97 \pm 13.20$ & $34.47 \pm 1.03$ & 4.0 & 0.9943 & 0.0481 \\
        & & BM3 & $14386.93 \pm 12.56$ & $37.74 \pm 2.74$ & $1.00 \pm 2.33$ & 0.9972 & 0.0336 \\
        \cmidrule{2-8}
        & \MPzero{} & Linear & $14794.00 \pm 2.55$ & $41.02 \pm 0.29$ & N/A & 0.9996 & 0.0128 \\
        & & BM2 & $14816.68 \pm 9.28$ & $35.96 \pm 0.76$ & 4.0 & 0.9971 & 0.0343 \\
        & & BM3 & $14805.93 \pm 7.35$ & $39.15 \pm 1.70$ & $1.00 \pm 1.47$ & 0.9990 & 0.0202 \\
        \bottomrule
    \end{tabular}
\end{table}

\FloatBarrier
\subsection{Anharmonic collective response: negative thermal expansion}
\label{sec:si_nte}

Anharmonic low-frequency motions involving transverse displacements of bridging oxygens can contribute to negative thermal expansion (NTE). We evaluate the thermal expansion coefficients of \textbf{CHA}, \textbf{LTA}, and \textbf{FAU} zeolites using two independent methods:
\begin{enumerate}
    \item \textbf{Linear Approximation}: Linear regression of unit cell parameters over the temperature range:
    \begin{equation}
        \alpha_V = \frac{1}{V}\frac{\partial V}{\partial T}
        \label{eq:s_thermal_expansion_linear}
    \end{equation}
    \item \textbf{Fluctuation Method}: Volume-enthalpy covariance in $NPT$ molecular dynamics:
    \begin{equation}
        \alpha_V = \frac{\langle VH \rangle - \langle V \rangle \langle H \rangle}{k_B T^2 \langle V \rangle}
        \label{eq:s_thermal_expansion_fluctuation}
    \end{equation}
\end{enumerate}

\subsubsection{\textbf{CHA} Topology}
\begin{figure}[!htbp]
    \centering
    \includegraphics[width=\textwidth]{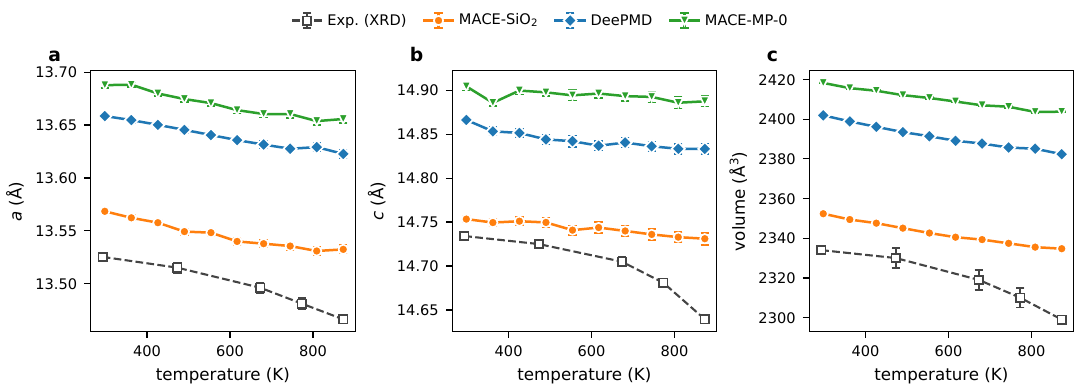}
    \caption{Temperature-dependent unit-cell parameters $a$ and $c$ and volume $V$ for \textbf{CHA} zeolite. Error bars represent SEM.}
    \label{fig:s_t01_cha}
\end{figure}

For \textbf{CHA} (Figure~\ref{fig:s_t01_cha}), all three models capture the negative thermal expansion trend. \MACEft{} yields zero-pressure volumes in tight agreement with experiment ($\sim 2300\text{--}2330\ \text{\AA}^3$), while \texttt{DeePMD} overestimates the cell volume ($\sim 2400\ \text{\AA}^3$). The fluctuation-based coefficients have the correct sign and order of magnitude for the ML potentials; \MACEft{} gives $\alpha_V=-1.46\times10^{-5}\ \text{K}^{-1}$ compared with the experimental value $-2.54\times10^{-5}\ \text{K}^{-1}$. This coefficient is not the closest of the three models to experiment, so the main advantage of \MACEft{} in \textbf{CHA} is the improved absolute framework dimensions rather than a uniformly superior thermal-expansion slope.

\subsubsection{\textbf{LTA} Topology}
\begin{figure}[!htbp]
    \centering
    \includegraphics[width=\textwidth]{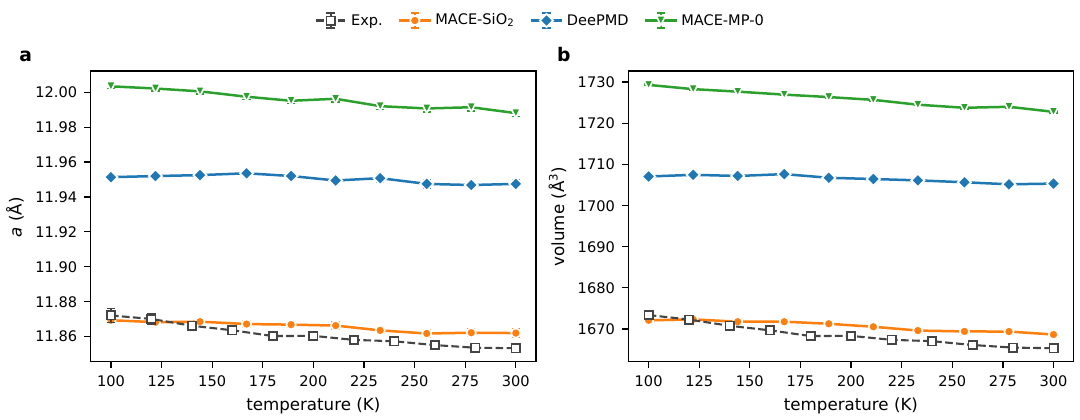}
    \caption{Temperature-dependent unit cell lattice parameter $a$ and volume $V$ for \textbf{LTA} zeolite. Error bars indicate SEM.}
    \label{fig:s_t01_lta}
\end{figure}

For \textbf{LTA} (Figure~\ref{fig:s_t01_lta}), \texttt{DeePMD} predicts an excessively flat temperature dependence ($\alpha_V = -0.70 \times 10^{-5}\ \text{K}^{-1}$), underestimating thermal contraction. In contrast, \MACEft{} predicts a robust linear NTE response ($\alpha_V = (-1.15 \pm 0.10) \times 10^{-5}\ \text{K}^{-1}$) with close structural match to experimental lattice parameters (Table~\ref{tab:s_t01_unified}).

\begin{table}[!htbp]
    \centering
    \caption{Linear thermal expansion coefficients of \textbf{CHA}, \textbf{LTA} and \textbf{FAU} ($T < 950$~K) from the potentials and from experiment.}
    \label{tab:s_t01_unified}
    \begin{tabular}{llcc}
        \toprule
        Topology & Model & $\alpha_a$ (Linear) ($10^{-6}\ \text{K}^{-1}$) & $\alpha_V$ (Linear) ($10^{-5}\ \text{K}^{-1}$) \\
        \midrule
        \textbf{CHA} & \texttt{DeePMD} & $-4.60 \pm 0.24$ & $-1.36 \pm 0.06$ \\
        & \MPzero{} & $-4.69 \pm 0.36$ & $-1.07 \pm 0.05$ \\
        & \textbf{\MACEft{}} & $-4.88 \pm 0.38$ & $-1.32 \pm 0.05$ \\
        & \textbf{Experimental} & $-7.50 \pm 0.50$ & $-2.54 \pm 0.17$ \\
        \midrule
        \textbf{LTA} & \texttt{DeePMD} & $-2.44 \pm 0.60$ & $-0.70 \pm 0.11$ \\
        & \MPzero{} & $-6.30 \pm 0.45$ & $-1.83 \pm 0.08$ \\
        & \textbf{\MACEft{}} & $-3.53 \pm 0.36$ & $-1.15 \pm 0.10$ \\
        & \textbf{Experimental} & $-7.97 \pm 0.57$ & $-2.38 \pm 0.17$ \\
        \midrule
        \textbf{FAU ($105\text{--}475\text{ K}$, Isotropic)} & \texttt{DeePMD} & $-2.10 \pm 0.20$ & $-0.63 \pm 0.06$ \\
        & \MPzero{} & $-2.09 \pm 0.30$ & $-0.62 \pm 0.09$ \\
        & \textbf{\MACEft{}} & $\mathbf{-2.39 \pm 0.21}$ & $\mathbf{-0.72 \pm 0.06}$ \\
        & \textbf{Exp. (Rietveld)} & $-4.01 \pm 0.45$ & $-1.20 \pm 0.14$ \\
        & \textbf{Exp. (Real Space)} & $-3.52 \pm 0.32$ & $-1.05 \pm 0.10$ \\
        \bottomrule
    \end{tabular}
\end{table}

\subsubsection{\textbf{FAU} Topology and Mechanism}
\begin{figure}[!htbp]
    \centering
    \includegraphics[width=\textwidth]{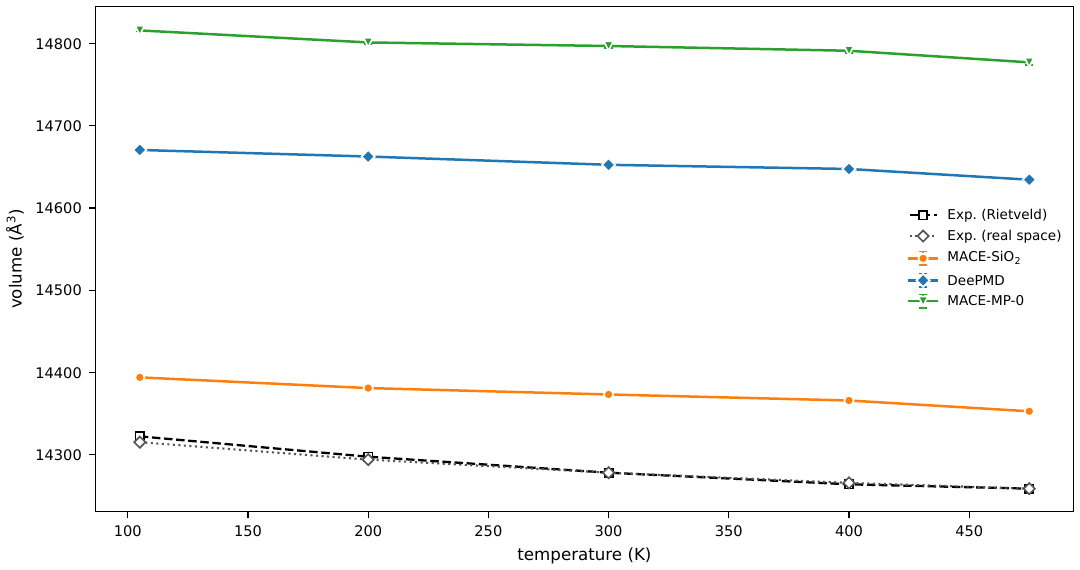}
    \caption{Unit-cell volume of \textbf{FAU} between 105 and 475~K from isotropic MTK $NPT$ MD and from experiment (Rietveld and pair distribution function analyses). Error bars: standard error of the mean.}
    \label{fig:s_t01_fau_950k}
\end{figure}

For \textbf{FAU} ($105\text{--}475\text{ K}$, Figure~\ref{fig:s_t01_fau_950k}), constant-pressure $NPT$ molecular dynamics simulations were conducted with the Martyna--Tobias--Klein isotropic barostat, strictly preserving the cubic $Fd\bar{3}m$ symmetry without shear distortion and ensuring $\alpha_a = \alpha_V / 3$. \MACEft{} reproduces the experimental unit cell parameter within $0.17\%\text{--}0.24\%$ across the temperature range ($a = 24.314\ \text{\AA}$ at $300\text{ K}$ vs $24.260\ \text{\AA}$ experimentally, representing only $+0.67\%$ volume error). In contrast, \texttt{DeePMD} ($a = 24.470\ \text{\AA}$, $+0.87\%$ error in $a$, $+2.62\%$ in volume) and \MPzero{} ($a = 24.550\ \text{\AA}$, $+1.20\%$ error in $a$, $+3.63\%$ in volume) systematically overestimate the framework dimensions. Among the three potentials, \MACEft{} gives the most negative thermal-expansion coefficient for FAU ($\alpha_a = (-2.39 \pm 0.21) \times 10^{-6}\ \text{K}^{-1}$, $\alpha_V = (-0.72 \pm 0.06) \times 10^{-5}\ \text{K}^{-1}$), moving noticeably closer to experimental diffraction measurements ($-1.05\text{--}-1.20 \times 10^{-5}\ \text{K}^{-1}$) than \texttt{DeePMD} ($\alpha_V = -0.63 \times 10^{-5}\ \text{K}^{-1}$) or \MPzero{} ($\alpha_V = -0.62 \times 10^{-5}\ \text{K}^{-1}$).

The observed structural trends are consistent with two competing contributions:
\begin{enumerate}
    \item \textbf{Covalent Si-O Bond Expansion}: The mean Si-O bond distance expands systematically with temperature across all frameworks (from $1.6141$ \AA{} to $1.6261$ \AA{} in \textbf{LTA}), representing normal anharmonic stretching.
    \item \textbf{Bridging Si-O-Si Angle Contraction}: Simultaneously, the inter-tetrahedral Si-O-Si angle decreases as temperature rises (from $140.96^\circ$ to $139.19^\circ$ in \textbf{AST}, and from $149.18^\circ$ to $144.71^\circ$ in \textbf{LTA}). Transverse vibrations of bridging oxygens can bring adjacent tetrahedra closer and contribute to macroscopic negative thermal expansion.
\end{enumerate}

\FloatBarrier
\subsection{Notes on computational simulation protocols}
\label{sec:si_protocols}
\subsubsection{Test 1: Thermal Expansion}
Simulations were initialised from the corresponding IZA structures. Atomic positions and cell parameters were first fully relaxed. The relaxed structures were then equilibrated at the target temperatures reported in the reference studies.
For \textbf{LTA} and \textbf{CHA}, anisotropic NPT molecular dynamics simulations were performed, consisting of 100 ps of equilibration followed by 300 ps of production. Average lattice parameters and cell volumes were obtained from the production trajectories. The following simulation parameters were used: a time step of 1 fs, a thermostat damping constant (tdamp) of 100 fs, and a barostat damping constant (pdamp) of 1 ps. Configurations were saved every 1 ps.
For cubic \textbf{FAU} ($Fd\bar{3}m$), an isotropic Martyna--Tobias--Klein (MTK) barostat was employed at $T \in \{105, 200, 300, 400, 475\}\text{ K}$ (50 ps equilibration, 200 ps production, timestep of 1 fs, thermostat damping constant of 100 fs, barostat damping constant of 1000 fs) to enforce cubic cell symmetry without artificial shear deformation.
The analysed systems and temperature ranges were:
\begin{itemize}
    \item \textbf{LTA} from 100K to 300K \citeS{carey2014chemical}.
    \item \textbf{CHA} from 293K to 573K \citeS{woodcock1999cha}.
    \item \textbf{FAU} from 105K to 475K (isotropic MTK protocol vs Rietveld and real-space diffraction).
\end{itemize}

\subsubsection{Test 2: Phonons}
Phonon calculations were performed starting from structures relaxed using the RFO method, as structures obtained directly from IZA geometries exhibited imaginary frequencies. After full relaxation of atomic positions and cell parameters using the force field, phonon calculations were carried out using the Phonopy package\citeS{Togo2015Phonopy} within the harmonic approximation. Finite displacements were generated to construct the dynamical matrix. From the dynamical matrix, the phonon density of states (DOS) and projected density of states (PDOS) for Si and O atoms were computed.

\subsubsection{Test 3: Bulk modulus}
IZA structures were used as initial configurations, followed by full relaxation of atomic positions and cell parameters. Bulk modulus calculations were performed using NPT molecular dynamics simulations consisting of 100 ps of equilibration and 300 ps of production at 10 different pressures ranging from 0 to 2 GPa. The bulk modulus was obtained using three approaches: linear fitting of the pressure–volume relation, second- and third-order Birch–Murnaghan equation of state.

\subsubsection{Extra-Large-Pore simulations}
The computational workflow consisted of two sequential stages: (i) structural optimization at ambient pressure and (ii) isothermal-isobaric molecular dynamics simulations at different temperatures. First, atomic positions and lattice parameters were relaxed simultaneously by coupling the structure to a cell filter at 1 atm. Geometry optimization was performed using the BFGS algorithm until the maximum residual force on the system was below $10^{-3}$ eV\,\AA$^{-1}$. The resulting optimized structure was considered the equilibrium configuration at 0 K and served as the starting point for all subsequent finite-temperature simulations.

Thermal expansion was then evaluated by means of anisotropic constant-pressure molecular dynamics simulations. The optimized structure was first thermalized using a Langevin thermostat at the lowest temperature of the study. Subsequently, a sequential heating protocol was employed, where the final configuration obtained at a given temperature was used as the initial configuration for the next temperature. For each temperature, molecular dynamics simulations were performed within the isothermal--isobaric ($NPT$) ensemble using the Martyna--Tobias--Klein (MTK) barostat and thermostat. The simulations employed a timestep of 1 fs and were carried out at zero external pressure, allowing both the cell dimensions and shape to evolve freely. Each temperature point consisted of a 100 ps equilibration stage followed by a 300 ps production run. The temperature range extended from 100 to 300 K in ten equally spaced intervals.

\FloatBarrier
\subsection{Compendium dataset curation and consistency checks}
\label{sec:si_compendium}
\begin{figure}[!htbp]
    \centering
    \includegraphics[width=\textwidth]{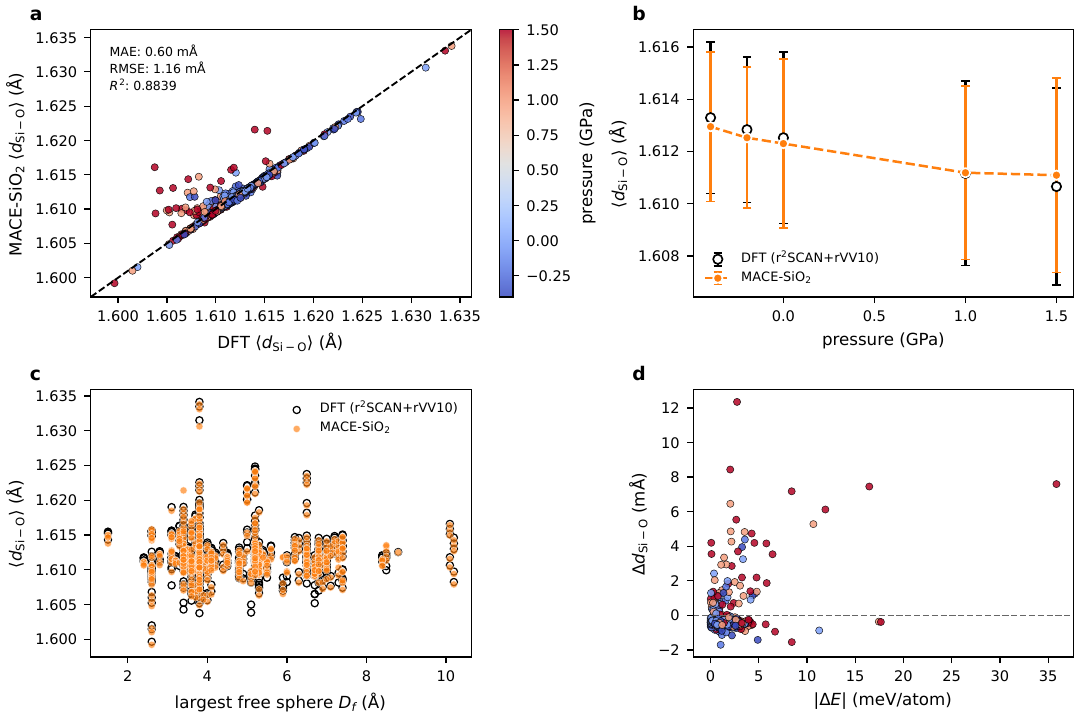}
    \caption{Mean Si--O bond length of 728 relaxed states (Supplementary Note~\ref{sec:si_compendium}): (a) \MACEft{} against DFT; (b) against pressure ($-0.40$ to $+1.50$~GPa); (c) against the largest free sphere diameter $D_f$; (d) bond-length error against the energy error $|\Delta E|$.}
    \label{fig:s_t10_sio_bond}
\end{figure}

\begin{figure}[!htbp]
    \centering
    \includegraphics[width=\textwidth]{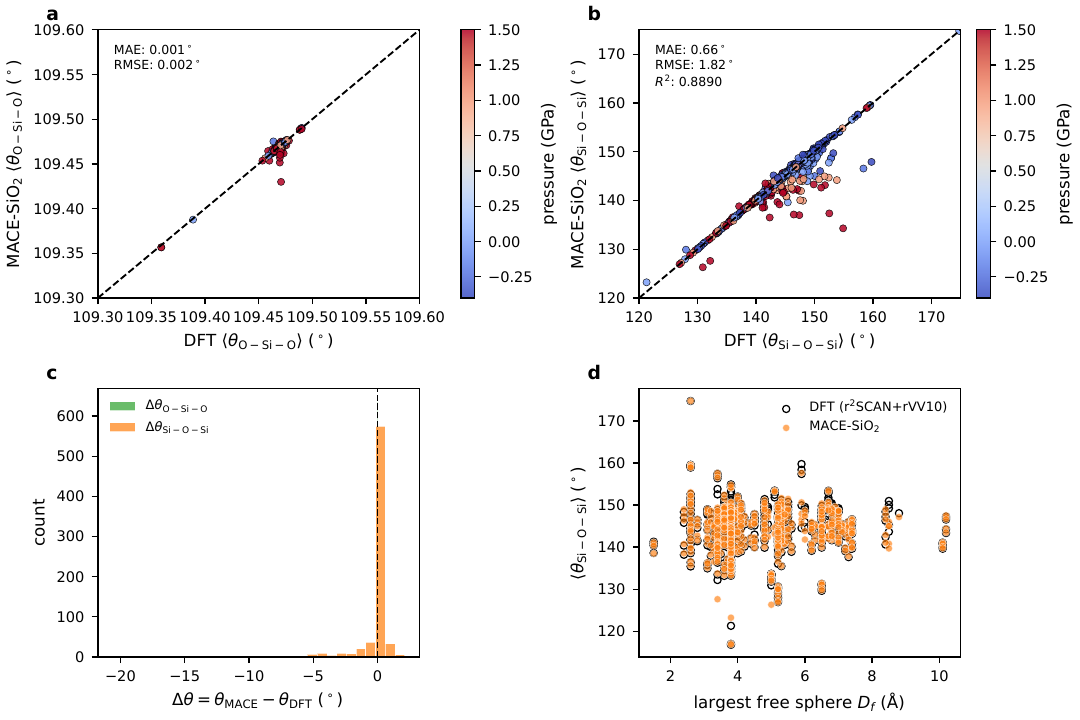}
    \caption{Angles of the same 728 states: (a) O--Si--O and (b) \SiOSi{} angles of \MACEft{} against DFT; (c) error distributions of both angles; (d) mean \SiOSi{} angle against the largest free sphere diameter $D_f$.}
    \label{fig:s_t10_osio_angle}
\end{figure}

Of the 951 completed DFT calculations we excluded the four ESV structures, whose input lists O before Si while the PAW potentials list Si before O, and STT at 0~GPa, whose final energy is not converged. This leaves 941 framework states and $\alpha$-quartz at each pressure, used in Figure~\ref{fig:energy_volume_scorecard}. All model relaxations start from the DFT structures (FIRE and then RFO). The 941 states are used in Figures~\ref{fig:energy_volume_scorecard}, \ref{fig:energy_error_ring_size_boxplots} and~\ref{fig:unseen_large_pore_parity}, and Supplementary Notes~\ref{sec:note_s8_quartz_inversion}--\ref{sec:note_s10_sod_zeo5}, \ref{sec:note_s12_multi_pressure} and~\ref{sec:si_extended_benchmark}. The analysis of the bond lengths and angles of the relaxed structures below (Supplementary Figures~\ref{fig:s_t10_sio_bond} and~\ref{fig:s_t10_osio_angle}) comes from an earlier set of model relaxations that covers 728 of these states (160 topologies). For \MACEft{}, the mean Si--O bond length has an MAE of 3.8~m\AA{} (RMSE 4.2~m\AA{}, $R^2=0.965$) with respect to DFT, the O--Si--O angles stay at the tetrahedral value (MAE below $0.01^\circ$) and the \SiOSi{} angles, between 120 and $175^\circ$, have an MAE of $0.72^\circ$ ($R^2=0.981$). The geometric errors do not depend on the energy reference.

\FloatBarrier
\subsection{Training-set composition and three-membered-ring coverage}
\label{sec:note_s7_splits}

The DFT fine-tuning dataset contains 26,507 configurations partitioned into 21,205 training, 2,650 validation, and 2,652 test structures. As summarized in Supplementary Table~\ref{tab:s_dataset_splits}, these configurations cover 31 distinct frameworks spanning dense silica polymorphs (\textbf{coe}, \textbf{cri}, \textbf{qua}, \textbf{tri}), \textbf{AST} (largest ring of six T atoms), ten small-pore, eight medium-pore and seven large-pore zeolites, and the extra-large-pore framework \textbf{HZF} (ZEO-5).

Crucially, topological ring analysis using the Shortest Strictly Smallest Ring (SSSR) algorithm resolves the exact three-membered ring (3MR) content across all 31 topologies:
\begin{itemize}
    \item Dense silica coesite (\textbf{coe}) contains strictly four-membered (4MR) and eight-membered (8MR) rings; it contains \textbf{zero 3MRs}.
    \item Only two topologies in the dataset possess 3MR subunits: \textbf{OBW} (OSB-1, containing 48 3MRs per unit cell; 695 training frames) and \textbf{WEI} (Weinebeneite, containing 32 3MRs per unit cell; 700 training frames).
    \item All other 29 frameworks contain zero 3MRs.
\end{itemize}
The 1,395 training frames in \textbf{OBW} and \textbf{WEI} provide examples of acute $\angle\mathrm{Si\text{--}O\text{--}Si}$ bond angles within 3MR motifs. Extra-large-pore 18MR frameworks containing 3MR units, such as \textbf{JU-87}, are absent from the target training set.

\begin{table}[!htbp]
    \centering
    \caption{Composition of the training, validation and test subsets, with framework class and three-membered-ring (3MR) content.}
    \label{tab:s_dataset_splits}
    \small
    \begin{tabular}{llccccc}
        \toprule
        \textbf{Topology} & \textbf{Framework Classification} & \textbf{3MR Count} & \textbf{Train} & \textbf{Val} & \textbf{Test} & \textbf{Total} \\
        \midrule
        coe & Dense silica polymorph & --- & 234 & 34 & 33 & 301 \\
        cri & Dense silica polymorph & --- & 752 & 65 & 83 & 900 \\
        qua & Dense silica polymorph & --- & 469 & 68 & 66 & 603 \\
        tri & Dense silica polymorph & --- & 713 & 96 & 91 & 900 \\
        \midrule
        \textbf{AST} & Clathrasil-type zeolite (6MR / D4R) & --- & 646 & 77 & 81 & 804 \\
        \midrule
        \textbf{AFX} & Small-pore zeolite (8MR) & --- & 938 & 112 & 121 & 1171 \\
        \textbf{CHA} & Small-pore zeolite (8MR) & --- & 812 & 101 & 92 & 1005 \\
        \textbf{EAB} & Small-pore zeolite (8MR) & --- & 789 & 108 & 108 & 1005 \\
        \textbf{GOO} & Small-pore zeolite (8MR) & --- & 923 & 104 & 118 & 1145 \\
        \textbf{ITE} & Small-pore zeolite (8MR) & --- & 224 & 26 & 27 & 277 \\
        \textbf{ITW} & Small-pore zeolite (8MR) & --- & 154 & 25 & 22 & 201 \\
        \textbf{LTA} & Small-pore zeolite (8MR / D4R) & --- & 813 & 87 & 105 & 1005 \\
        \textbf{PHI} & Small-pore zeolite (8MR) & --- & 157 & 26 & 18 & 201 \\
        \textbf{RHO} & Small-pore zeolite (8MR / D8R) & --- & 927 & 129 & 101 & 1157 \\
        \textbf{THO} & Small-pore zeolite (8MR) & --- & 802 & 111 & 92 & 1005 \\
        \midrule
        \textbf{STT} & Medium-pore zeolite (9MR) & --- & 786 & 102 & 117 & 1005 \\
        \textbf{FER} & Medium-pore zeolite (10MR) & --- & 803 & 110 & 92 & 1005 \\
        \textbf{HEU} & Medium-pore zeolite (10MR) & --- & 854 & 100 & 128 & 1082 \\
        \textbf{LAU} & Medium-pore zeolite (10MR) & --- & 816 & 100 & 89 & 1005 \\
        \textbf{MEL} & Medium-pore zeolite (10MR) & --- & 772 & 90 & 103 & 965 \\
        \textbf{MFI} & Medium-pore zeolite (10MR) & --- & 743 & 91 & 92 & 926 \\
        \textbf{OBW} & Medium-pore zeolite (10MR / 3MR) & 48 & 695 & 93 & 94 & 882 \\
        \textbf{WEI} & Medium-pore zeolite (10MR / 3MR) & 32 & 700 & 72 & 82 & 854 \\
        \midrule
        \textbf{AFI} & Large-pore zeolite (12MR) & --- & 796 & 106 & 103 & 1005 \\
        \textbf{EZT} & Large-pore zeolite (12MR) & --- & 785 & 115 & 105 & 1005 \\
        \textbf{FAU} & Large-pore zeolite (12MR / D6R) & --- & 801 & 106 & 98 & 1005 \\
        \textbf{IFR} & Large-pore zeolite (12MR) & --- & 820 & 98 & 87 & 1005 \\
        \textbf{ISV} & Large-pore zeolite (12MR) & --- & 816 & 95 & 94 & 1005 \\
        \textbf{IWR} & Large-pore zeolite (12MR) & --- & 810 & 98 & 97 & 1005 \\
        \textbf{MOR} & Large-pore zeolite (12MR) & --- & 809 & 102 & 106 & 1017 \\
        \midrule
        \textbf{HZF} & Extra-large-pore zeolite (20MR / 16MR) & --- & 46 & 3 & 7 & 56 \\
        \midrule
        \textbf{Total} & 31 distinct frameworks & 80 & \textbf{21205} & \textbf{2650} & \textbf{2652} & \textbf{26507} \\
        \bottomrule
    \end{tabular}
\end{table}

\FloatBarrier
\subsection{Unphysical quartz stability inversion in the universal PBE potential MACE-MP-0}
\label{sec:note_s8_quartz_inversion}

At ambient pressure ($0.0\text{ GPa}$), $\alpha$-quartz is used here as the thermodynamic reference state ($\Delta E_{\mathrm{quartz}} = 0$). In DFT ($\mathrm{r}^2\mathrm{SCAN}+\mathrm{rVV10}$), all 197 zeolite frameworks of the benchmark at 0~GPa lie above quartz ($\Delta E_{\mathrm{quartz}} > 0$), and \MACEft{} and \texttt{DeePMD} keep all of them above it.

\begin{figure}[!htbp]
    \centering
    \includegraphics[width=\textwidth]{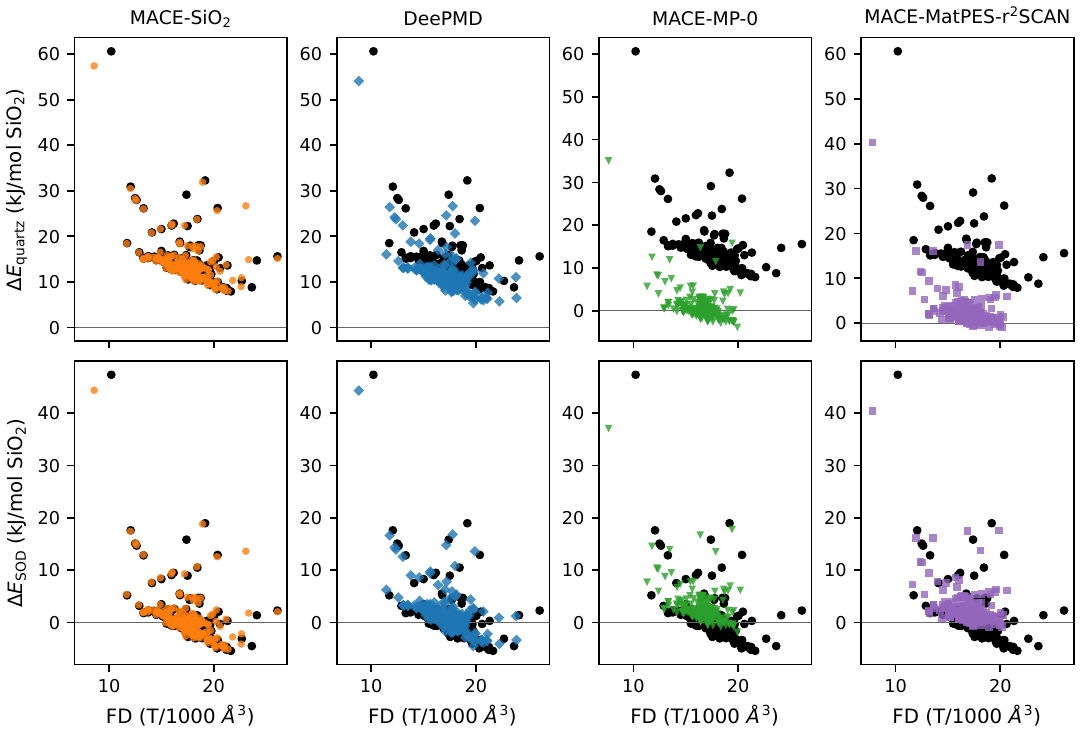}
    \caption{Excess energy against framework density at 0~GPa for the 197 frameworks of the benchmark, with respect to $\alpha$-quartz (top) and to sodalite (bottom), each method with its own reference: DFT (black) and, in each column, \MACEft{}, \texttt{DeePMD}, \MPzero{} and the parent \MACEmp{}. The point at 60~kJ/mol is RWY.}
    \label{fig:s_all_silica_quartz}
\end{figure}

In contrast, the universal PBE potential \MPzero{} places 98 of the 197 below $\alpha$-quartz ($\Delta E_{\mathrm{quartz}} < 0$), and the parent \MACEmp{} 16. Supplementary Table~\ref{tab:s_mace_m0_quartz_inversion} lists the twelve lowest, led by \textbf{BCT} ($-3.9$~kJ/mol SiO$_2$), \textbf{MEP} ($-2.9$) and \textbf{NSI} ($-2.7$), and Supplementary Figure~\ref{fig:s_all_silica_quartz} shows the whole landscape. Placing zeolites below quartz is the known behaviour of potentials trained on PBE data without dispersion\citeS{gonzalez2026benchmark_SI}. This failure is accompanied by systematic structural biases (728 states; Supplementary Note~\ref{sec:si_compendium}): \MPzero{} overestimates the equilibrium $\mathrm{Si\text{--}O}$ bond length by $\sim 14\text{ m\AA}$ and shifts the bridging $\mathrm{Si\text{--}O\text{--}Si}$ angle towards more open geometries. These correlations are consistent with an under-penalisation of low-density frameworks, although the benchmark does not isolate a single causal descriptor.

\begin{table}[!htbp]
    \centering
    \caption{The twelve frameworks placed lowest with respect to $\alpha$-quartz by \MPzero{} at 0~GPa, with the values of the other potentials and of DFT (excess energies in kJ/mol SiO$_2$, each method with its own quartz), and the number of the 197 frameworks placed below quartz by each method.}
    \label{tab:s_mace_m0_quartz_inversion}
    \small
    \setlength{\tabcolsep}{3pt}

\begin{tabular}{lcccccc}\toprule
\textbf{Topology} & \textbf{FD (\MPzero{})} & \multicolumn{5}{c}{$\Delta E_{\mathrm{quartz}}$ (kJ/mol SiO$_2$)} \\ \cmidrule(lr){3-7}
 & (T/1000~\AA$^3$) & \MPzero{} & \MACEft{} & \texttt{DeePMD} & \MACEmp{} & DFT \\ \midrule
\textbf{BCT} & 19.93 & -3.86 & +8.73 & +6.44 & -0.91 & +8.63 \\
\textbf{MEP} & 18.35 & -2.87 & +9.60 & +7.81 & -0.95 & +9.61 \\
\textbf{NSI} & 19.57 & -2.68 & +8.57 & +6.09 & -0.28 & +8.51 \\
\textbf{BIK} & 19.58 & -2.64 & +8.06 & +5.97 & -0.63 & +8.09 \\
\textbf{DOH} & 17.60 & -2.61 & +10.43 & +8.36 & -0.58 & +10.48 \\
\textbf{MRE} & 18.84 & -2.60 & +9.64 & +6.05 & +0.09 & +9.63 \\
\textbf{FRA} & 17.08 & -2.56 & +11.85 & +9.62 & -0.71 & +11.89 \\
\textbf{JBW} & 19.18 & -2.45 & +9.85 & +7.67 & -0.33 & +9.91 \\
\textbf{CAS} & 19.43 & -2.44 & +7.96 & +6.27 & +0.08 & +7.89 \\
\textbf{FAR} & 17.11 & -2.39 & +11.90 & +9.51 & -0.52 & +11.89 \\
\textbf{MAR} & 17.12 & -2.34 & +12.99 & +11.27 & -0.00 & +13.12 \\
\textbf{ATV} & 19.48 & -2.33 & +8.95 & +5.70 & +0.28 & +8.80 \\
\midrule
\textbf{Below quartz} & --- & \textbf{98 / 197} & \textbf{0 / 197} & \textbf{0 / 197} & \textbf{16 / 197} & \textbf{0 / 197} \\
\bottomrule\end{tabular}
\end{table}

\FloatBarrier
\subsection{Transferability of large- and extra-large-pore zeolite frameworks outside the reported target training split}
\label{sec:note_s9_unseen}

Supplementary Table~\ref{tab:s_unseen_large_pore_benchmark} gives the errors on the 56 large- and extra-large-pore topologies of the benchmark (largest ring of 12 or more T atoms in the IZA ring sizes) that have no frame in the training set of \MACEft{}, 255 states at the five pressures: AET, AFR, AFS, AFY, ASV, ATO, ATS, BEA, BEC, BOG, BPH, BSV, CAN, CFI, CON, CTH, CZP, DFO, DON, EMT, EON, ETR, GME, GON, IFO, IRR, ITG, ITT, IWS, IWV, IWW, LTL, MAZ, MEI, MTW, NPO, OFF, OKO, OSI, POS, RWY, SBE, SBS, SBT, SFE, SOF, SOR, SOS, SOV, SSF, SSY, USI, UWY, VET, VFI and YFI. Of these, 44 are in the training set of \texttt{DeePMD}. In the 728-state set of Supplementary Note~\ref{sec:si_compendium} (33 of these topologies, 137 states), the geometric errors were 0.48~m\AA{} for the mean Si--O bond length and $0.69^\circ$ for the mean bridging Si--O--Si angle with \MACEft{}, 12.8~m\AA{} and $1.24^\circ$ with \texttt{DeePMD}, and 14.2~m\AA{} and $1.63^\circ$ with \MPzero{}.

\begin{table}[!htbp]
    \centering
    \caption{Errors on the 56 large- and extra-large-pore topologies without frames in the training set of \MACEft{} (255 states at five pressures), with respect to r$^2$SCAN+rVV10; excess energies and enthalpies with respect to $\alpha$-quartz, each method with its own quartz.}
    \label{tab:s_unseen_large_pore_benchmark}
    \small
\begin{tabular}{lcccc}\toprule
\textbf{Quantity} & \MACEft{} & \texttt{DeePMD} & \MPzero{} & \MACEmp{} \\ & \multicolumn{4}{c}{(MAE / RMSE)} \\ \midrule
$\Delta E_{\mathrm{quartz}}$ (meV/atom) & 1.38 / 2.88 & 10.06 / 10.93 & 44.90 / 45.46 & 38.20 / 38.82 \\
$\Delta H_{\mathrm{quartz}}$ (meV/atom) & 1.49 / 3.90 & 10.12 / 11.36 & 44.56 / 45.22 & 38.13 / 38.88 \\
Cell volume (\%) & 1.13 / 2.69 & 2.62 / 3.17 & 5.97 / 9.30 & 3.35 / 7.60 \\
Framework density (T/1000~\AA$^3$) & 0.20 / 0.51 & 0.45 / 0.58 & 0.97 / 1.51 & 0.56 / 1.22 \\
\bottomrule\end{tabular}
\end{table}

\begin{figure}[!htbp]
    \centering
    \includegraphics[width=\textwidth]{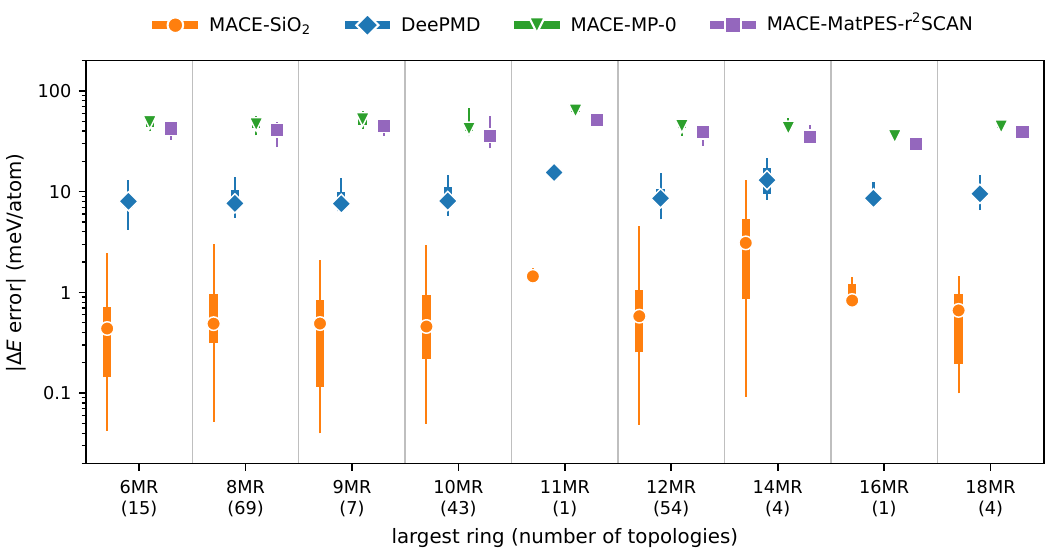}
    \caption{Absolute error of the excess energy with respect to $\alpha$-quartz against the largest ring of each framework (IZA ring sizes; number of topologies in parentheses), for the 941 states at all pressures (PCS, without ring data, is left out): \MACEft{} (orange), \texttt{DeePMD} (blue), \MPzero{} (green) and the parent \MACEmp{} (purple). Markers: medians; thick bars: interquartile range; thin bars: 5th to 95th percentiles. Logarithmic scale; vertical lines separate the ring-size groups.}
    \label{fig:energy_error_ring_size_boxplots}
\end{figure}

\begin{figure}[!htbp]
    \centering
    \includegraphics[width=\textwidth]{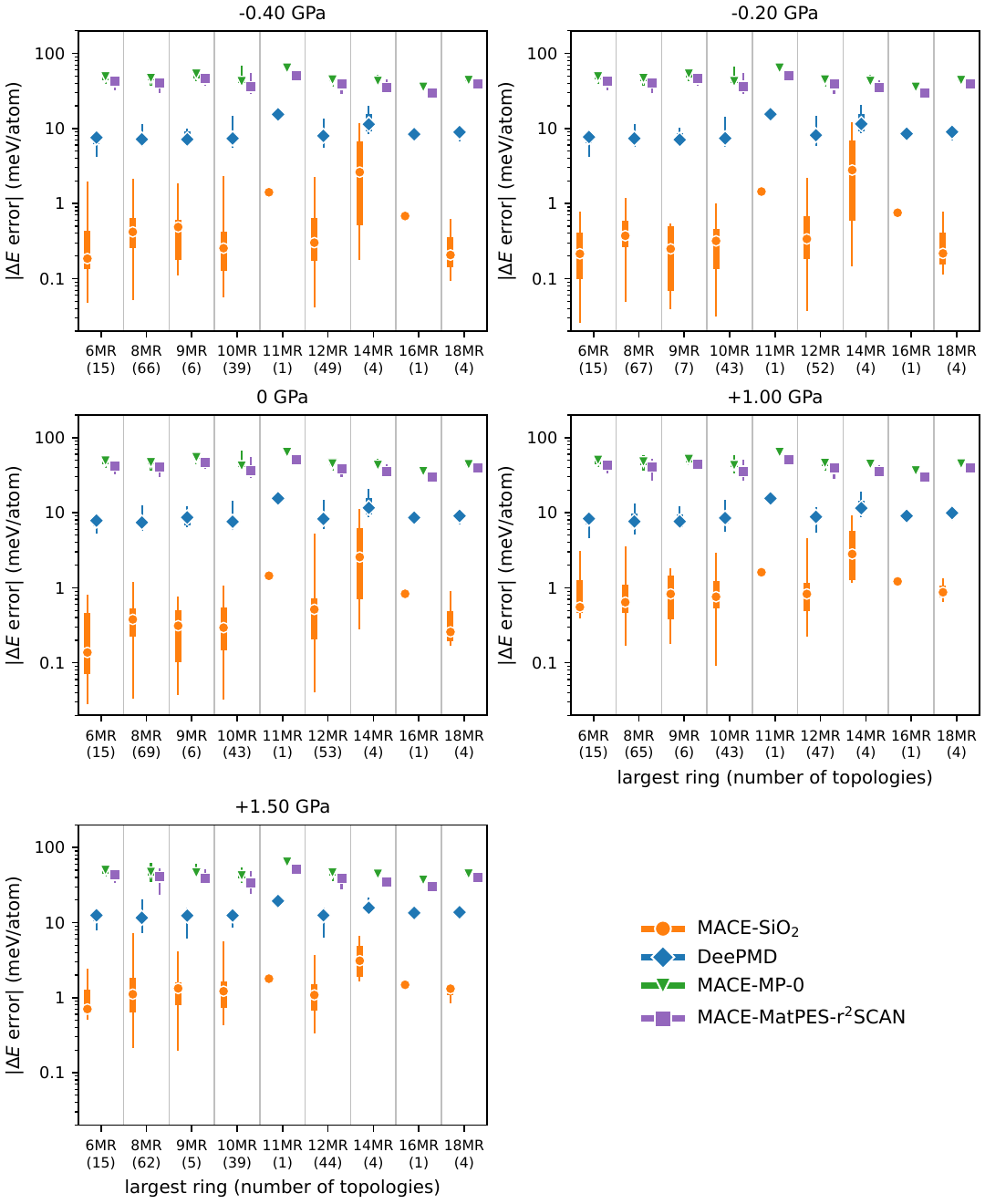}
    \caption{As Figure~\ref{fig:energy_error_ring_size_boxplots}, one panel per pressure ($-0.40$, $-0.20$, 0, $+1.00$ and $+1.50$~GPa).}
    \label{fig:s_energy_error_ring_by_pressure}
\end{figure}

Supplementary Figure~\ref{fig:energy_error_ring_size_boxplots} groups the errors of all 941 states by the largest ring of each framework (IZA ring sizes), a topological measure that can differ from the crystallographic pore window and does not measure its diameter. The errors of \MACEft{} do not grow with ring size: the medians are 0.44 to 0.66~meV/atom in all bins with four or more topologies except the 14-ring bin (3.1~meV/atom, four topologies, dominated by CFI). The errors of the other potentials are dominated by their shift with respect to quartz and hardly depend on ring size (medians of 7.6 to 13~meV/atom for \texttt{DeePMD} and 42 to 52~meV/atom for \MPzero{} in the same bins). Supplementary Figure~\ref{fig:s_energy_error_ring_by_pressure} gives the same distributions at each pressure; sparse bins limit inference at the extremes.

\FloatBarrier
\subsection{Sodalite-referenced relative energy landscape and \textbf{HZF} minimization benchmark}
\label{sec:note_s10_sod_zeo5}

To provide an alternative porous reference that decouples the benchmark from the dense silica ground state, the lower row of Supplementary Figure~\ref{fig:s_all_silica_quartz} evaluates the relative formation energy referenced to the fully 4-connected zeolite sodalite (\textbf{SOD}, $FD = 16.59\text{ Si}/1000\text{ \AA}^3$, $\Delta E_{\mathrm{SOD}} = E_{\mathrm{Si}} - E_{\mathrm{Si}}(\mathrm{SOD})$). At 0~GPa \MACEft{} gives a MAE of 0.24~kJ/mol SiO$_2$ in $\Delta E_{\mathrm{SOD}}$ across the full density range, against 1.23 for \texttt{DeePMD}, 2.47 for \MPzero{} and 2.22 for the parent model: with a porous reference most of the shift of the other potentials cancels.

Regarding the extra-large-pore zeolite \textbf{HZF} (ZEO-5; $20\text{MR}/16\text{MR}$, $FD = 10.90\text{ Si}/1000\text{ \AA}^3$): the reference DFT structure relaxed at $P = 0.0\text{ GPa}$ comprises 288 atoms ($V = 8804.0\text{ \AA}^3$, $E_{\mathrm{DFT}} = -9.7035\text{ eV/atom}$, $\Delta E_{\mathrm{quartz}} = 21.80$~kJ/mol~Si with quartz computed at the same 700~eV cutoff, space group $P2_1/c$). Relaxation with \MACEft{} reproduces the reference DFT extra-large-pore cell with high fidelity ($FD = 10.889\text{ Si}/1000\text{ \AA}^3$, volume expansion error $+0.14\%$, $V = 8816.5\text{ \AA}^3$) and highly accurate relative formation energetics ($\Delta E_{\mathrm{quartz}} = 20.89\text{ kJ/mol Si}$, error $-0.91$$\text{ kJ/mol Si}$), preserving the monoclinic $P2_1/c$ space group. In comparison, \texttt{DeePMD} relaxes to $FD = 10.632\text{ Si}/1000\text{ \AA}^3$ ($+2.56\%$ volume error, $V = 9029.1\text{ \AA}^3$, space group $P2_1/c$) with accurate quartz-relative energy ($\Delta E_{\mathrm{quartz}} = 19.98\text{ kJ/mol Si}$, error $-1.82$$\text{ kJ/mol Si}$). Foundation model \MPzero{} markedly over-expands the framework to $FD = 10.485\text{ Si}/1000\text{ \AA}^3$ ($+3.99\%$ volume error, $V = 9155.6\text{ \AA}^3$) and substantially underestimates the relative formation energy ($\Delta E_{\mathrm{quartz}} = 7.91\text{ kJ/mol Si}$, error $-13.89$ $\text{ kJ/mol Si}$), altering the symmetry to $C2/c$.

\FloatBarrier
\subsection{Multi-pressure energy versus framework density landscapes across tensile and compressive regimes}
\label{sec:note_s12_multi_pressure}

\begin{figure}[!htbp]
    \centering
    \includegraphics[width=\textwidth]{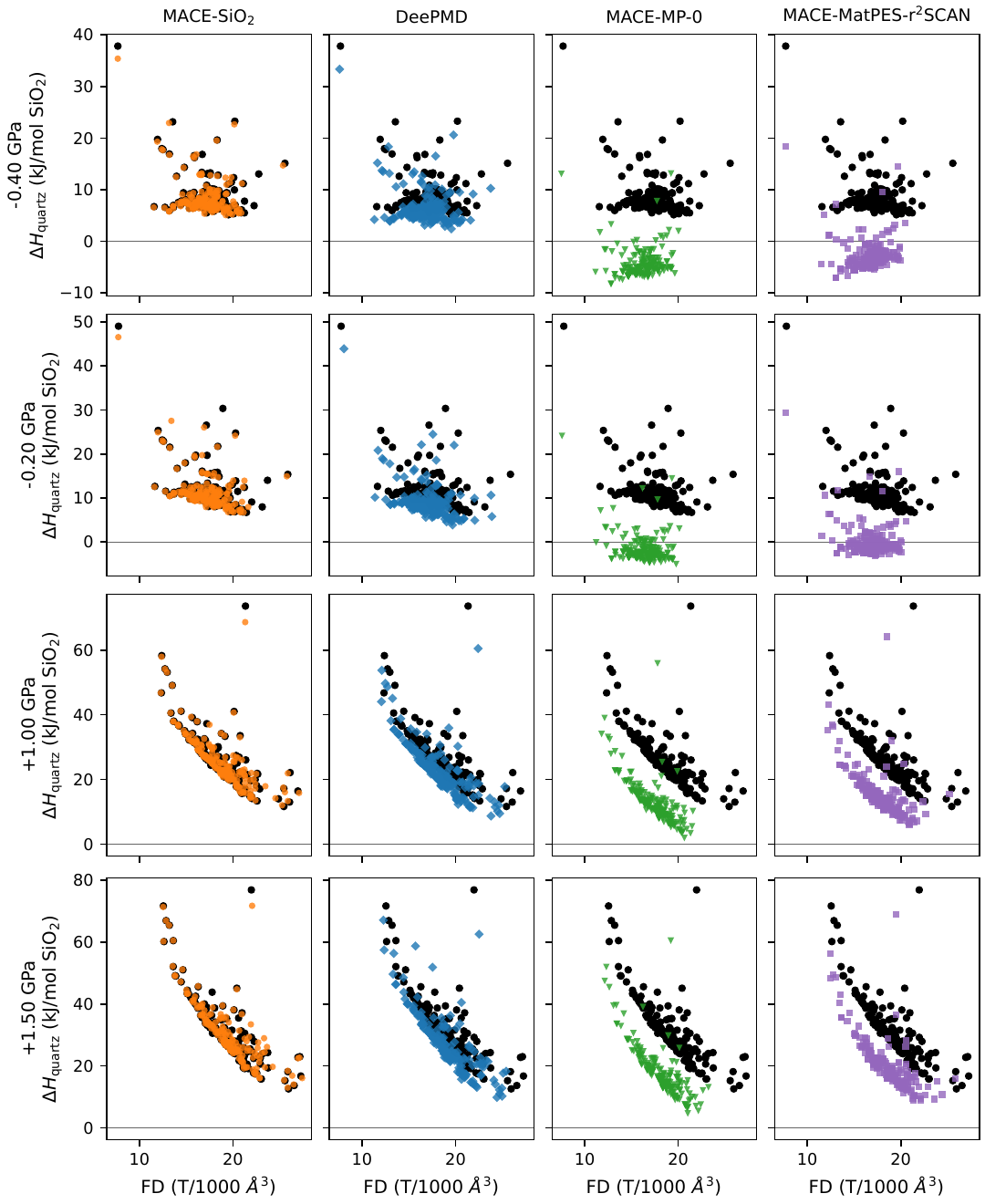}
    \caption{Excess enthalpy with respect to $\alpha$-quartz against framework density at $-0.40$, $-0.20$, $+1.00$ and $+1.50$~GPa (rows; 186, 195, 187 and 176 states), each method with its own quartz at the same pressure: DFT (black) and, in each column, \MACEft{}, \texttt{DeePMD}, \MPzero{} and the parent \MACEmp{}.}
    \label{fig:s_all_silica_multi_pressure}
\end{figure}

While Supplementary Note~\ref{sec:note_s8_quartz_inversion} and Note~\ref{sec:note_s10_sod_zeo5} evaluate the all-silica energy versus framework density landscape at ambient pressure ($P = 0.0\ \mathrm{GPa}$) referenced against $\alpha$-quartz and sodalite, realistic geochemical crystallization, hydrothermal synthesis, and pressure-induced mechanical transitions operate across wide ranges of isotropic stress. To assess whether ML potentials maintain physical fidelity away from ambient conditions, we systematically analyzed the energy versus framework density landscapes across four non-zero hydrostatic pressures spanning tensile ($-0.40$ and $-0.20\ \mathrm{GPa}$) and compressive ($+1.00$ and $+1.50\ \mathrm{GPa}$) regimes, 744 states (Supplementary Figure~\ref{fig:s_all_silica_multi_pressure} and Supplementary Table~\ref{tab:s_multi_pressure_fd}, which also gives 0~GPa).

Under tension the frameworks expand towards lower densities, and under compression they move towards denser packings (Supplementary Figure~\ref{fig:s_all_silica_multi_pressure}). With energies and enthalpies referenced to the quartz of each method at the same pressure, \MACEft{} gives mean absolute errors in $\Delta E$ of 0.71, 0.62 and 0.70~meV/atom at $-0.40$, $-0.20$ and 0~GPa, rising to 1.30 and 1.81~meV/atom at $+1.00$ and $+1.50$~GPa (1.81 and 2.75~meV/atom in $\Delta H$), with volume errors of 1.2 to 2.2\%. \texttt{DeePMD} gives 8.1 to 8.8~meV/atom up to $+1.00$~GPa and 12.5~meV/atom at $+1.50$~GPa, with volume errors of 2.3 to 3.6\%. \MPzero{} and the parent model are shifted by about 46 and 39~meV/atom at every pressure, so that most zeolites lie below quartz at negative pressure, and overestimate the volumes by 5.5 to 7.0\% and 3.0 to 4.3\%. The accuracy of \MACEft{} therefore holds under tension and decreases moderately under compression, as in Figure~\ref{fig:energy_volume_scorecard}c,d.

\begin{table}[!htbp]
    \centering
    \caption{Errors of the four potentials at each pressure on the 941 states (excess energies and enthalpies with respect to the quartz of each method at the same pressure).}
    \label{tab:s_multi_pressure_fd}
    \small
\begin{tabular}{lcccccc}\toprule
\textbf{Pressure} & \textbf{States} & \textbf{Model} & \textbf{MAE $\Delta E$} & \textbf{Median $|\Delta E|$} & \textbf{MAE $\Delta H$} & \textbf{Vol.\ MAE} \\
(GPa) & ($N$) & & (meV/atom) & (meV/atom) & (meV/atom) & (\%) \\ \midrule
$-0.40$ & 186 & \MACEft{} & 0.71 & 0.34 & 0.73 & 1.15 \\
 &  & \texttt{DeePMD} & 8.14 & 7.56 & 7.80 & 2.34 \\
 &  & \MPzero{} & 45.75 & 44.83 & 45.06 & 5.51 \\
 &  & parent & 39.50 & 39.16 & 39.58 & 2.97 \\
\midrule
$-0.20$ & 195 & \MACEft{} & 0.62 & 0.34 & 0.71 & 1.31 \\
 &  & \texttt{DeePMD} & 8.30 & 7.69 & 8.09 & 2.54 \\
 &  & \MPzero{} & 45.68 & 44.86 & 45.50 & 6.03 \\
 &  & parent & 39.45 & 39.12 & 39.63 & 3.52 \\
\midrule
$0.00$ & 197 & \MACEft{} & 0.70 & 0.37 & 0.70 & 1.25 \\
 &  & \texttt{DeePMD} & 8.48 & 7.82 & 8.48 & 2.58 \\
 &  & \MPzero{} & 45.79 & 44.87 & 45.79 & 6.13 \\
 &  & parent & 39.60 & 39.02 & 39.60 & 3.74 \\
\midrule
$+1.00$ & 187 & \MACEft{} & 1.30 & 0.75 & 1.81 & 1.91 \\
 &  & \texttt{DeePMD} & 8.79 & 8.36 & 11.26 & 3.09 \\
 &  & \MPzero{} & 46.24 & 45.45 & 46.01 & 6.83 \\
 &  & parent & 39.23 & 39.51 & 38.27 & 4.03 \\
\midrule
$+1.50$ & 176 & \MACEft{} & 1.81 & 1.13 & 2.75 & 2.23 \\
 &  & \texttt{DeePMD} & 12.47 & 12.21 & 13.38 & 3.60 \\
 &  & \MPzero{} & 45.62 & 45.49 & 45.97 & 6.96 \\
 &  & parent & 38.38 & 38.54 & 37.94 & 4.29 \\
\bottomrule\end{tabular}
\end{table}

\FloatBarrier
\subsection{Sampled symmetry retention and shear softening under internal coordinate relaxation}
\label{sec:note_s13_prove_min}

For high-symmetry zeolite frameworks (hexagonal, tetragonal, and trigonal crystal systems), we examined whether internal-coordinate relaxation under an imposed in-plane shear shifts the local energy minimum away from the equal-lattice condition ($a=b$), and how strongly such relaxation softens the affine shear response.

The initial set contained 89 stoichiometric high-symmetry frameworks (39 hexagonal, 35 tetragonal and 15 trigonal). Of these, 80 have at least one converged constant-cell calculation (329 structures; see the end of this note), and 73 were included in the symmetry check at $\varepsilon=0$. The analysis uses the frameworks whose SP and MIN fits both have at least three points, positive curvature and $R^2>0.98$: 70 frameworks (34 hexagonal, 28 tetragonal and 8 trigonal), used in Supplementary Figure~\ref{fig:s_prove_stiffness_scaling} and Table~\ref{tab:s_prove_sp_vs_min_summary}. Each framework was subjected to volume-preserving orthorhombic shear strain tensors:
\begin{equation}
    D(\varepsilon) = \operatorname{diag}\left(1+\varepsilon,\, \frac{1}{1+\varepsilon},\, 1.0\right), \quad \varepsilon \in \{-0.02, -0.01, 0.00, +0.01, +0.02\}.
\end{equation}
For each framework and strain state, two distinct structural relaxation protocols were performed:
\begin{enumerate}
    \item \textbf{Single-Point Affine Deformation (\texttt{ISIF = 0}):} Atomic coordinates are transformed strictly affinely with the cell deformation without ionic relaxation, directly measuring the unrelaxed bare lattice stiffness ($k_{\mathrm{sp}}$).
    \item \textbf{Constant-Cell Ionic Minimization (\texttt{ISIF = 2}):} Cell dimensions and angles are held strictly fixed while internal atomic coordinates are fully relaxed until residual ionic forces satisfy $f_{\max} < 0.01\ \unit[per-mode=symbol]{\electronvolt\per\angstrom}$ (\texttt{NSW = 75}, \texttt{IBRION = 2}), directly measuring the fully relaxed framework shear stiffness ($k_{\mathrm{min}}$).
\end{enumerate}

Total and relative energies were fitted to harmonic potential wells $E(x) = E_0 + k(x - x_0)^2$, where $x = a - b$ serves as the order parameter for in-plane symmetry breaking. As summarized in Supplementary Figure~\ref{fig:s_prove_stiffness_scaling} and Supplementary Table~\ref{tab:s_prove_sp_vs_min_summary}, two trends emerge from the converged calculations:

\paragraph{Symmetry Audit and Fit Scope.}
All 73 structures of the symmetry check at $\varepsilon=0$ retain their starting high-symmetry classification at $\mathrm{symprec}=0.01\ \text{\AA}$ (see the end of this note). This supports local symmetry retention for these structures, without constituting a global search for lower-symmetry minima. The fits do not include the position of the minimum, so no summary of $x_0$ is given for the 70 frameworks.

\paragraph{Quantified Framework Shear Softening.}
Internal-coordinate relaxation reduces the mean per-atom shear stiffness in each analysed crystal system (Supplementary Figure~\ref{fig:s_prove_stiffness_scaling}; Supplementary Table~\ref{tab:s_prove_sp_vs_min_summary}). All means use the same 70-framework common-fit subset. The mean per-framework ratio $\langle k_{\mathrm{min}}/k_{\mathrm{sp}}\rangle=0.351$ corresponds to a mean fractional reduction of $64.9\%$. The softening factor is defined as $1/\langle k_{\mathrm{min}}/k_{\mathrm{sp}}\rangle$, giving $2.85$ overall; this is neither the mean inverse ratio nor the ratio of mean stiffnesses. The reduction is not universal: 65 of the 70 frameworks have $k_{\mathrm{min}}<k_{\mathrm{sp}}$, while five tetragonal frameworks (ASV, DFT, LOV, OSI and UOZ) have ratios above unity. These data support shear softening on average within the analysed subset, without establishing a unique microscopic mechanism or a universal response across frameworks.

\paragraph{Reseeding Protocol for Non-Equilibrium Cells.}
In four frameworks initialized directly from unrelaxed experimental IZA coordinates (\textbf{BEC} and \textbf{OBW} in tetragonal; \textbf{LIO} and \textbf{MAR} in hexagonal), initial unrelaxed volume mismatches (up to $3.1\%$ relative to DFT equilibrium) induced residual hydrostatic stresses under fixed-cell minimization that yielded apparent inverted parabolas ($k < 0$). Substituting the unrelaxed starting cells with the fully relaxed $0\ \mathrm{GPa}$ DFT structures from the compendium and applying volume-preserving shear distortions completely resolves this artifact, restoring positive curvature ($k > 0$) in the final fits.

\paragraph{Quality of the constant-cell minimizations.} The constant-cell DFT data set contains 329 converged structures: 164 calculations of 36 hexagonal frameworks, 118 of 31 tetragonal and 47 of 13 trigonal frameworks. In all of them the cell was unchanged, the largest residual force was below 0.01~eV/\AA{} (mean 0.0042~eV/\AA{}, largest 0.0098~eV/\AA{}), every Si atom remained four-coordinated and every O atom two-coordinated (cutoff of 2.1~\AA{}), the mean Si--O distance was $1.613\pm0.009$~\AA{} (1.579--1.654~\AA{}) and the mean O--Si--O angle $109.47^\circ\pm1.04^\circ$. The internal relaxation displaced the atoms by 0.086~\AA{} on average (root mean square; largest single displacement 1.028~\AA{}), and the 73 structures audited at $\varepsilon=0$ kept their space group at $\mathrm{symprec}=0.01$~\AA{}.

\begin{figure}[!htbp]
    \centering
    \includegraphics[width=\textwidth]{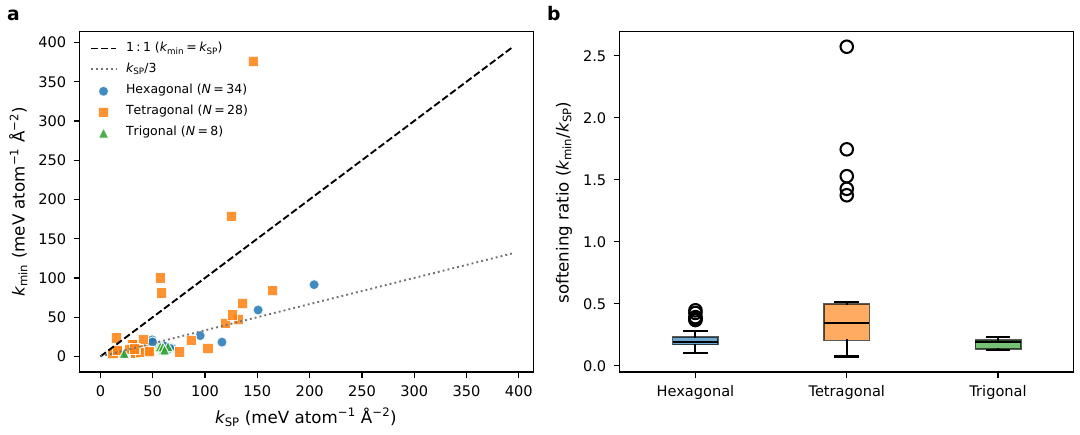}
    \caption{Affine single-point deformation (SP) against constant-cell relaxation of the internal coordinates (MIN) for the 70 frameworks with valid fits in both (34 hexagonal, 28 tetragonal and 8 trigonal; at least three points, positive curvature and $R^2>0.98$): (a) relaxed against affine total-cell stiffness (dotted line: equality); (b) mean stiffness per atom by crystal system; (c) distributions of the ratio $k_{\mathrm{min}}/k_{\mathrm{sp}}$ per framework (triangles: means; bars: medians; red dashed line: overall mean; grey dotted line: unit ratio).}
    \label{fig:s_prove_stiffness_scaling}
\end{figure}

\begin{table}[!htbp]
    \centering
    \caption{Shear stiffness of the 70 frameworks with valid fits in both protocols (Figure~\ref{fig:s_prove_stiffness_scaling}). Means: unweighted means of the per-atom stiffnesses; mean ratio: unweighted mean of $k_{\mathrm{min}}/k_{\mathrm{sp}}$ per framework; softening factor: its reciprocal.}
    \label{tab:s_prove_sp_vs_min_summary}
    \small
    \begin{tabular}{lccccc}
        \toprule
        \textbf{Crystal system} & \textbf{Fitted $N$} & \textbf{Mean $k_{\mathrm{sp}}$} & \textbf{Mean $k_{\mathrm{min}}$} & \textbf{Softening factor} & \textbf{Mean ratio} \\
        & & \multicolumn{2}{c}{$\mathrm{meV/(atom\cdot\text{\AA}^2)}$} & $1/\langle k_{\mathrm{min}}/k_{\mathrm{sp}}\rangle$ & $\langle k_{\mathrm{min}}/k_{\mathrm{sp}}\rangle$ \\
        \midrule
        Hexagonal & 34 & 62.22 & 15.27 & 4.46 & 0.224 \\
        Tetragonal & 28 & 65.51 & 43.58 & 1.80 & 0.555 \\
        Trigonal & 8 & 55.17 & 9.85 & 5.57 & 0.179 \\
        Overall & 70 & 62.73 & 25.98 & 2.85 & 0.351 \\
        \bottomrule
    \end{tabular}
\end{table}

\FloatBarrier
\subsection{High-pressure equation of state, symmetry breaking, and finite-temperature channel dynamics in zeolite \textbf{AFI}}
\label{sec:note_s16_afi}

To characterize pure-silica zeolite \textbf{AFI} (SSZ-24, conventional unit cell comprising 72 atoms, $\mathrm{Si}_{24}\mathrm{O}_{48}$), we performed high-pressure structural minimizations under hydrostatic pressure ($0.0 \leftrightarrow 5.0\ \mathrm{GPa}$, step $0.6\text{--}1.0\ \mathrm{GPa}$) and finite-temperature molecular dynamics simulations at $300\ \mathrm{K}$ with \MACEft{}, \texttt{DeePMD}, and \MPzero{}, together with reference meta-GGA DFT ($\mathrm{r}^2\mathrm{SCAN}+\mathrm{rVV10}$). The equation of state uses the unconstrained FIRE+RFO compression and decompression branches and the DFT compression data. The symmetry-fixed entries in Supplementary Table~\ref{tab:s_afi_eos_summary} are fitted to eight BFGS+RFO $P6/mcc$ compression states per model. The bulk modulus of SSZ-24 measured by Kim et al., $21.7\pm0.3$ GPa\citeS{Kim2013AFI_SI}, is given as the experimental reference in Supplementary Table~\ref{tab:s_afi_eos_summary}. Agreement in compressibility does not establish identical microscopic deformation pathways.

\paragraph{Symmetry-Constrained vs Unconstrained Relaxation and Elastic Stiffening.}
As shown in Figure~\ref{fig:t08_t12_afi_main} and Supplementary Table~\ref{tab:s_afi_eos_summary}, the mechanical response of \textbf{AFI} is strongly affected by whether the framework is allowed to break pristine hexagonal symmetry ($P6/mcc$):
\begin{enumerate}
    \item \textbf{Symmetry-Constrained ($P6/mcc$):} Holding hexagonal symmetry strictly fixed enforces identical in-plane lattice parameters ($a = b$) and suppresses symmetry-breaking collective tilt and shear degrees of freedom accessible in the unconstrained relaxation. The resulting much stiffer response supports a role for collective framework relaxation: Birch-Murnaghan 2nd-order (BM2, $K_0' = 4.0$) fitting yields bulk moduli of $K_0 = 51.33 \pm 0.27\ \mathrm{GPa}$ for \MACEft{}, $45.43 \pm 1.50\ \mathrm{GPa}$ for \texttt{DeePMD}, and $48.35 \pm 1.89\ \mathrm{GPa}$ for \MPzero{}, more than twice the published experimental bulk modulus.
    \item \textbf{Unconstrained Minimization ($P1 \to Pm / Ama2$):} Removing symmetry constraints allows the framework to engage in cooperative tilting of the secondary building units. At pressures above $P \ge 0.6\ \mathrm{GPa}$, the framework undergoes an in-plane displacive shear transition where the $a$ and $b$ lattice vectors split ($|a - b|$ reaches $0.74\ \text{\AA}$ at $5.0\ \mathrm{GPa}$ in \MACEft{}). This distortion permits significant elastic softening, yielding a bulk modulus of $K_0=18.07\pm0.70\ \mathrm{GPa}$ for \MACEft{}, compared with $21.24\pm0.16\ \mathrm{GPa}$ from reference meta-GGA DFT and the published experimental value $21.7\pm0.3\ \mathrm{GPa}$ for SSZ-24\citeS{Kim2013AFI_SI}.
\end{enumerate}

\begin{figure}[!htbp]
    \centering
    \includegraphics[width=\textwidth]{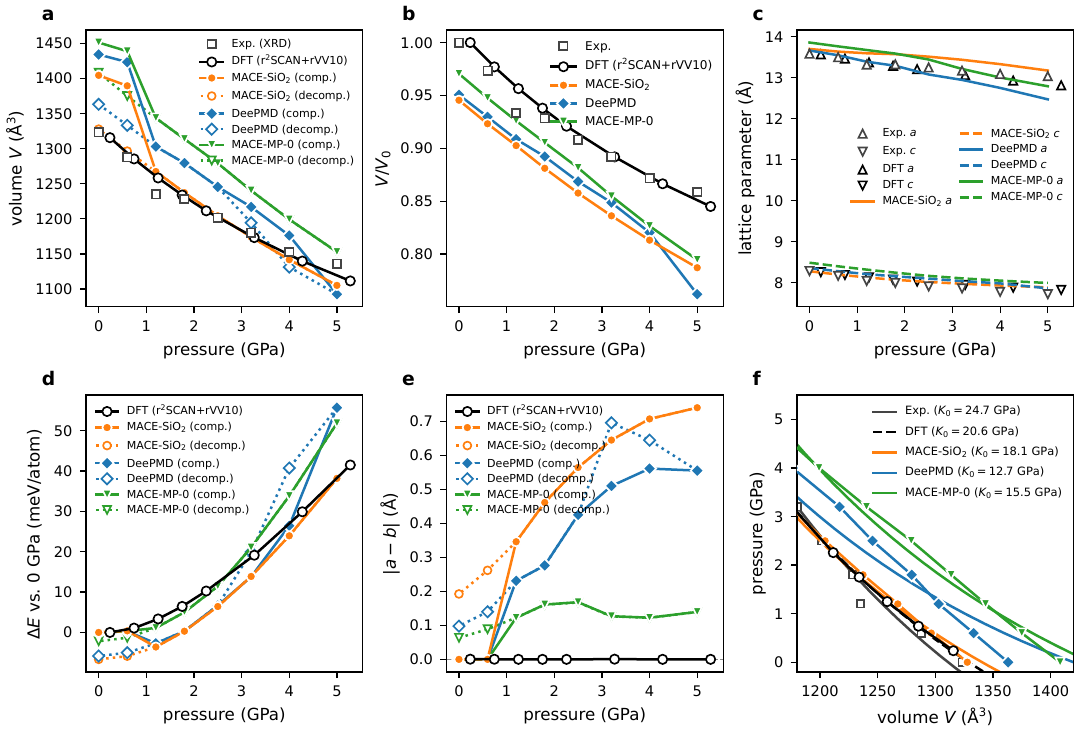}
    \caption{Compression to 5.0~GPa and decompression of \textbf{AFI} with the unconstrained potentials (FIRE+RFO; solid lines: compression, dashed lines: decompression) and DFT compression (dotted black lines): (a) cell volume; (b) volume normalised to the first compression state of each method; (c) lattice parameters $a$ and $c$ ($c$ faint); (d) potential energy per atom relative to the first compression state; (e) in-plane distortion $|a-b|$; (f) BM2 fits ($K_0'=4$) to the lowest-energy state at each pressure and to the DFT data. Fitted moduli in Table~\ref{tab:s_afi_eos_summary}.}
    \label{fig:s_afi_6panel}
\end{figure}

\paragraph{Mechanical Hysteresis and Distorted-Basin Trapping.}
Sequential decompression from $5.0\ \mathrm{GPa}$ back to ambient pressure ($0.0\ \mathrm{GPa}$) reveals compression--decompression hysteresis (Supplementary Figure~\ref{fig:s_afi_6panel}a). For \MACEft{}, the framework does not return to the high-symmetry $P6/mcc$ state ($V = 1404.3\ \text{\AA}^3$); instead, it remains trapped in the distorted monoclinic basin ($V = 1327.7\ \text{\AA}^3$, $a = 13.698\ \text{\AA}$, $b = 13.506\ \text{\AA}$, $|a - b| = 0.192\ \text{\AA}$). Within the \MACEft{} landscape sampled by this pressure cycle, the distorted basin is $6.68\ \mathrm{meV/atom}$ lower in potential energy than the pristine unperturbed $P6/mcc$ parent configuration. We therefore describe it as a lower-energy sampled basin rather than as a globally established ground state.

\paragraph{Microscopic Chemical Bonding Evolution.}
Along hydrostatic compression, the internal coordinates of DFT and \MACEft{} evolve as follows (for reference, the mean \SiOSi{} angle of the Rietveld structure of SSZ-24 is $149.2^\circ$\citeS{bialek1991_SI}).
\begin{itemize}
    \item \textbf{Tetrahedral Rigidity:} The mean $\mathrm{Si\text{--}O}$ bond length contracts only slightly, from $1.613\ \text{\AA}$ at $0\ \mathrm{GPa}$ to $1.609\ \text{\AA}$ at $5\ \mathrm{GPa}$ in DFT and \MACEft{} (approximately $0.25\%$), and the intra-tetrahedral angle spread $\sigma(\theta_{\mathrm{O\text{--}Si\text{--}O}})$ increases only modestly from $0.51^\circ$ to $1.14^\circ$, consistent with comparatively stiff $\mathrm{SiO_4}$ units.
    \item \textbf{Flexible Inter-Tetrahedral Hinging:} In stark contrast, the bridging $\mathrm{Si\text{--}O\text{--}Si}$ angle closes by $13.8^\circ$ under pressure (from $143.7^\circ$ at $0\ \mathrm{GPa}$ down to $129.9^\circ$ at $5\ \mathrm{GPa}$ in DFT). Concurrently, the angle spread $\sigma(\theta_{\mathrm{Si\text{--}O\text{--}Si}})$ broadens from $2.39^\circ$ to $3.44^\circ$, resolving the clear peak splitting of the hinges as the framework distorts to accommodate strain.
\end{itemize}

\paragraph{Finite-Temperature Molecular Dynamics and Bridging Hinge Dynamics at 300 K.}
In static crystallographic databases, \textbf{AFI} is reported with an apparent $180^\circ$ linear $\mathrm{Si\text{--}O\text{--}Si}$ bridging angle. Constant-pressure molecular dynamics simulations at $300\ \mathrm{K}$ (10 ps NPT equilibration followed by 100 ps NVT production with a 1.0 fs timestep, Figure~\ref{fig:t08_t12_afi_main}c of the main text) indicate that the crystallographic $180^\circ$ value should not be interpreted as a rigid instantaneous local geometry. Under thermal motion at 300 K, \MACEft{} samples a broad distribution of bent angles centered at $\langle \theta \rangle = 153.8^\circ \pm 9.6^\circ$ ($5\%\text{--}95\%$ interval $139.0^\circ\text{--}170.6^\circ$), in close agreement with \texttt{DeePMD} ($155.3^\circ \pm 8.7^\circ$) and empirical core-shell models ($162.3^\circ \pm 7.6^\circ$). The pretrained \MPzero{} baseline samples a distribution centred at the more open angle of $162.0^\circ \pm 7.9^\circ$.

\begin{table}[!htbp]
    \centering
    \caption{BM2 parameters ($K_0'=4.0$) of \textbf{AFI}: synchrotron XRD of SSZ-24\citeS{Kim2013AFI_SI}, r$^2$SCAN+rVV10 and the potentials, unconstrained and with the $P6/mcc$ symmetry imposed (eight-point BFGS+RFO compression series).}
    \label{tab:s_afi_eos_summary}
    \small
    \setlength{\tabcolsep}{1.5pt}
    \begin{tabular}{lccccc}
        \toprule
        \textbf{Model / Source} & \textbf{Optimization Protocol} & \textbf{$V_0$} (\AA$^3$) & \textbf{$K_0$} (GPa) & \textbf{$R^2$} & \textbf{RMSE} (GPa) \\
        \midrule
        \textbf{Synchrotron XRD (Exp.)} & SSZ-24, published value\citeS{Kim2013AFI_SI} & --- & $21.7 \pm 0.3$ & --- & --- \\
        \textbf{DFT ($\mathrm{r}^2\mathrm{SCAN}+\mathrm{rVV10}$)} & Unconstrained relaxed branch ($P6/m$) & $1313.9 \pm 0.9$ & $21.24 \pm 0.16$ & 0.9998 & 0.021 \\
        \midrule
        \MACEft{} & Unconstrained sampled branch & $1340.5 \pm 5.3$ & $18.07 \pm 0.70$ & 0.9960 & 0.101 \\
        \MACEft{} (Constrained) & Symmetry-Fixed ($P6/mcc$) & $1405.3 \pm 0.3$ & $51.33 \pm 0.27$ & 0.9999 & 0.018 \\
        \midrule
        \texttt{DeePMD} & Unconstrained sampled branch & $1419.8 \pm 34.3$ & $12.70 \pm 2.43$ & 0.9274 & 0.433 \\
        \texttt{DeePMD} (Constrained) & Symmetry-Fixed ($P6/mcc$) & $1440.9 \pm 2.4$ & $45.43 \pm 1.50$ & 0.9955 & 0.108 \\
        \midrule
        \MPzero{} & Unconstrained sampled branch & $1434.8 \pm 12.6$ & $15.49 \pm 1.20$ & 0.9855 & 0.193 \\
        \MPzero{} (Constrained) & Symmetry-Fixed ($P6/mcc$) & $1457.9 \pm 2.8$ & $48.35 \pm 1.89$ & 0.9935 & 0.129 \\
        \bottomrule
    \end{tabular}
\end{table}

\FloatBarrier
\subsection{Extended global benchmark}
\label{sec:si_extended_benchmark}

\begin{figure}[!htbp]
    \centering
    \includegraphics[width=\textwidth]{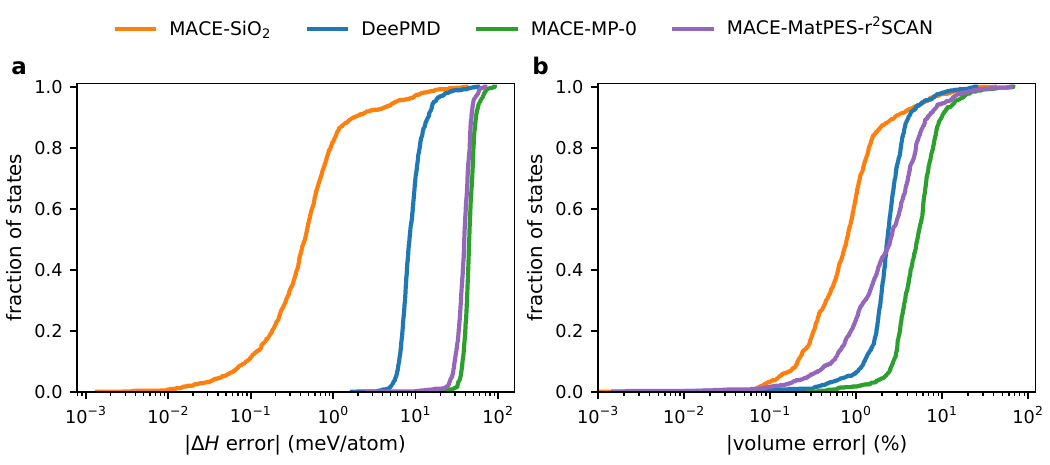}
    \caption{Cumulative distributions of (a) the absolute error of the excess enthalpy $\Delta H$ with respect to $\alpha$-quartz and (b) the absolute error of the cell volume on the 941 relaxed states, for \MACEft{} (orange), \texttt{DeePMD} (blue), \MPzero{} (green) and the parent \MACEmp{} (purple), with respect to r$^2$SCAN+rVV10.}
    \label{fig:s_benchmark_cdf}
\end{figure}

The main text reports the compact multi-model scorecard. The structural range of the benchmark and the pressure-resolved statistics of \MACEft{} on the 941 states are given here; the cumulative distributions of the errors of the four potentials are in Figure~\ref{fig:s_benchmark_cdf}.

\begin{table}[!htbp]
    \centering
    \caption{Structural descriptors of representative frameworks at ambient pressure: DFT framework density (T/1000~\AA$^3$), largest ring, largest cavity diameter, pore volume and accessible surface area.}
    \label{tab:s_extended_framework_classification}
    \small
    \begin{tabular}{lcccccc}
        \toprule
        \textbf{Category} & \textbf{Framework} & \textbf{FD}$_{\mathrm{DFT}}$ & \textbf{Max Ring} & $D_{\mathrm{cavity}}$ (\AA) & \textbf{Pore Vol.} (cm$^3$/g) & \textbf{ASA} (m$^2$/g) \\
        \midrule
        Dense & coe & 29.43 & 4MR/6MR & 0.00 & 0.000 & 0.0 \\
        & qua & 26.96 & 6MR & 0.00 & 0.000 & 0.0 \\
        & cri & 23.73 & 6MR & 0.00 & 0.000 & 0.0 \\
        & tri & 22.70 & 6MR & 0.00 & 0.000 & 0.0 \\
        Small/medium & \textbf{FER} & 18.98 & 10MR & 6.71 & 0.052 & 1514.1 \\
        & \textbf{MFI} & 18.50 & 10MR & 6.36 & 0.073 & 1797.4 \\
        & \textbf{CHA} & 16.88 & 8MR & 7.37 & 0.131 & 3186.8 \\
        & \textbf{RHO} & 14.60 & 8MR & 10.40 & 0.160 & 3025.2 \\
        & \textbf{LTA} & 14.42 & 8MR & 11.05 & 0.178 & 3339.3 \\
        & \textbf{OBW} & 12.53 & 10MR & 9.20 & 0.218 & 4686.2 \\
        Large/extra-large & \textbf{AFI} & 18.07 & 12MR & 7.35 & 0.078 & 1465.4 \\
        & \textbf{MOR} & 17.45 & 12MR & 7.00 & 0.083 & 1750.1 \\
        & \textbf{FAU} & 13.37 & 12MR & 11.24 & 0.231 & 3289.3 \\
        & \textbf{HZF} & 10.89 & 20MR/16MR & 14.80 & 0.414 & 4289.1 \\
        \bottomrule
    \end{tabular}
\end{table}

\begin{table}[!htbp]
    \centering
    \caption{Errors of \MACEft{} at each pressure on the 941 states: excess energy with respect to $\alpha$-quartz (each method with its own quartz at the same pressure), cell volume, and $R^2$ against the DFT excess energies.}
    \label{tab:s_extended_pressure_summary}
    \small
\begin{tabular}{lccccccc}\toprule
\textbf{Pressure} & \textbf{States} & \textbf{Median $|\Delta E|$} & \textbf{90th \% $|\Delta E|$} & \textbf{MAE} & \textbf{RMSE} & \textbf{Vol.\ MAE} & $R^2$ \\
(GPa) & ($N$) & (meV/atom) & (meV/atom) & (meV/atom) & (meV/atom) & (\%) & \\ \midrule
$-0.40$ & 186 & 0.34 & 1.42 & 0.71 & 1.53 & 1.15 & 0.9925 \\
$-0.20$ & 195 & 0.34 & 1.04 & 0.62 & 1.41 & 1.31 & 0.9937 \\
$0.00$ & 197 & 0.37 & 1.05 & 0.70 & 1.64 & 1.25 & 0.9914 \\
$+1.00$ & 187 & 0.75 & 2.58 & 1.30 & 2.35 & 1.91 & 0.9846 \\
$+1.50$ & 176 & 1.13 & 3.22 & 1.81 & 3.15 & 2.23 & 0.9746 \\
\textbf{Overall} & 941 & 0.51 & 1.99 & 1.01 & 2.10 & 1.56 & 0.9872 \\
\bottomrule\end{tabular}
\end{table}

\FloatBarrier
\FloatBarrier
\subsection{Reference level: r$^2$SCAN+rVV10 against calorimetry}
\label{sec:si_calorimetry}

\begin{figure}[!htbp]
    \centering
    \includegraphics[width=\textwidth]{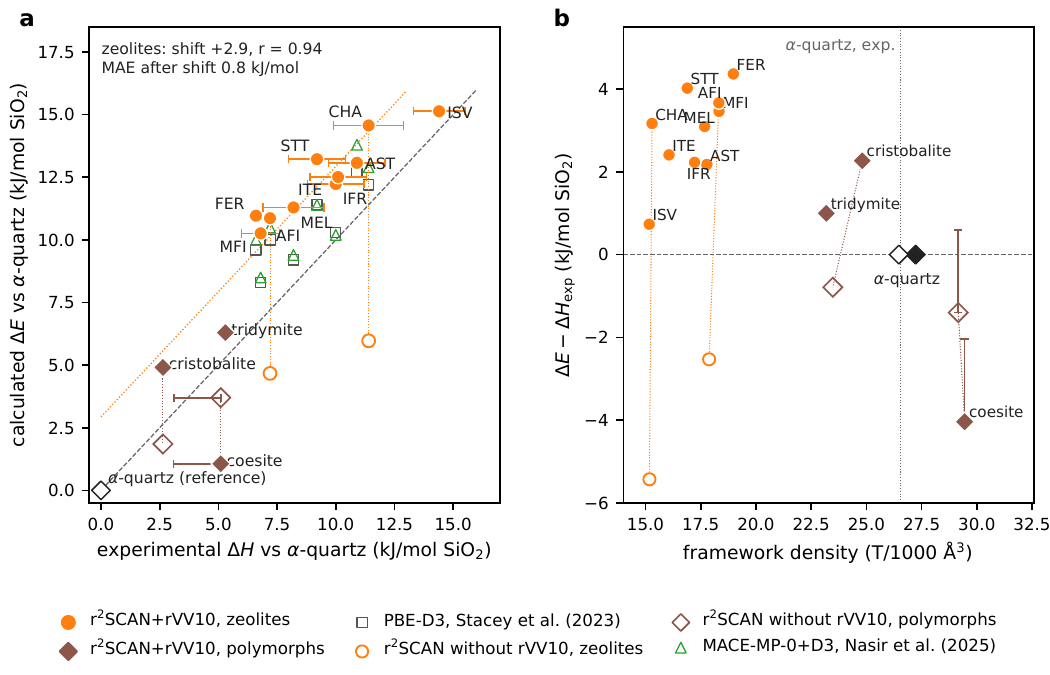}
    \caption{(a) Excess energies with respect to $\alpha$-quartz from r$^2$SCAN+rVV10 (structures relaxed at 0~GPa; cristobalite relaxed with the same settings) against the calorimetric enthalpies of transition of ten pure-silica zeolites\citeS{piccione2000thermochemistry_SI,navrotsky2009} (error bars from Ref.~\citeS{piccione2000thermochemistry_SI}; none for AFI and FER) and of cristobalite, tridymite and coesite (as tabulated in Ref.~\citeS{nasir2025modelling_SI}; the bar of coesite extends to 3.1~kJ/mol\citeS{hemingway1998,cox1989}). Open symbols: r$^2$SCAN without rVV10 (diamonds: dense polymorphs; circles: CHA and AFI), joined by dotted lines to the r$^2$SCAN+rVV10 values; open black diamond: $\alpha$-quartz. Squares: PBE-D3\citeS{stacey2023} (VASP, 520~eV); triangles: MACE-MP-0 with D3; both as tabulated in Ref.~\citeS{nasir2025modelling_SI}. Dashed line: identity; dotted line: identity shifted by the mean error of r$^2$SCAN+rVV10 for the zeolites. (b) Error against the framework density of each structure relaxed at 0~GPa (filled symbols: r$^2$SCAN+rVV10; open symbols: without rVV10); black diamonds: $\alpha$-quartz, the reference of each set; dotted vertical line: experimental $\alpha$-quartz at room temperature (37.67~\AA$^3$ per SiO$_2$\citeS{antao2008_SI}).}
    \label{fig:s_calorimetry}
\end{figure}

The excess energies of the relaxed r$^2$SCAN+rVV10 structures at 0~GPa with respect to $\alpha$-quartz are compared with the enthalpies of transition measured by calorimetry for ten pure-silica zeolites and three dense polymorphs (Figure~\ref{fig:s_calorimetry}). AST and ITE have no single point at 0~GPa; their energy at 0~GPa was obtained from the single point closest to 0~GPa ($-0.2$ and $-0.4$~GPa) by integrating $\mathrm{d}U=-P\,\mathrm{d}V$, a correction below 0.15~kJ/mol. Relaxations with r$^2$SCAN alone (production settings without rVV10) of quartz, cristobalite, coesite, CHA and AFI show the contribution of rVV10: it shifts each structure with respect to quartz by an amount that grows with the density difference, by 1.2 to 1.3~kJ/mol per T/1000~\AA$^3$ for the polymorphs and 0.7 for CHA and AFI.

\FloatBarrier
\subsection{Fine-tuning settings of \MACEft{}}
\label{sec:esi:mace}

\MACEft{} was obtained with MACE 0.3.15 in two stages, which differ in the data set and in the weights of the loss (Methods, Section~\ref{sec:met:finetune}): epochs 0 to 39 on data set A with the weights $w_E:w_F:w_\sigma=1:10:10$, and epochs 40 and 41 on data set B with the weights $10:1:1$. The isolated-atom energies of the target head are $-2.95291232$~eV for O and $-3.87883890$~eV for Si. The options that are not given in Methods take the default values of MACE 0.3.15. In fine-tuning, the architecture is the one of the foundation model, so the option \texttt{-{}-r\_max=7.0} only sets the cutoff of the neighbour lists of the pre-processed files: the model keeps the cutoff of 6~\AA{} of the foundation model. The scripts of both stages, the isolated-atom energies and the export of the target head to the ML-IAP interface of LAMMPS are deposited with the model in the Zenodo repository (\url{https://doi.org/10.5281/zenodo.25330389}) and on GitHub (\url{https://github.com/RivasAntonio/MACE-SiO2}).

\bibliographystyleS{achemso}
\begingroup
\makeatletter
\let\SIOriginalWriteLabel\NAT@wrout
\def\NAT@wrout#1#2#3#4#5{\SIOriginalWriteLabel{S#1}{#2}{#3}{#4}{#5}}
\makeatother
\bibliographyS{biblio_MACE_SiO2}
\endgroup
\end{document}